\pdfoutput=1
\newif\ifshortpaper
\shortpaperfalse
\ifdefined\CoreVersion\shortpapertrue\fi
\newif\ifjournalreview
\newif\ifcompact
\ifdefined\TwoColumns\compacttrue\fi
\ifdefined\ReviewVersion\journalreviewtrue\fi
\ifjournalreview
\RequirePackage[T1]{fontenc}
\ifcompact
\documentclass[10pt,journal,twocolumn]{IEEEtran}
\else
\documentclass[11pt,journal,onecolumn,draftclsnofoot]{IEEEtran}
\fi
\else
\documentclass[11pt,a4paper]{article}
\usepackage[margin=25mm,headheight=14pt,headsep=7mm,footskip=12mm]{geometry}
\usepackage[T1]{fontenc}
\usepackage{lmodern}
\fi
\usepackage{amsmath,amssymb,amsthm,mathtools,booktabs,array}
\usepackage[dvipsnames]{xcolor}
\usepackage{microtype}
\usepackage{hyperref}
\definecolor{ink}{RGB}{23,50,76}
\definecolor{sea}{RGB}{0,91,99}
\hypersetup{colorlinks=true,linkcolor=ink,citecolor=sea,urlcolor=sea,
pdftitle={Fixed-Length Feedback Reliability of Finite Discrete Memoryless Channels},
pdfauthor={Yi Zong}}
\ifjournalreview\else
\fi

\allowdisplaybreaks[2]
\newtheorem{theorem}{Theorem}
\newtheorem{lemma}{Lemma}[section]
\newtheorem{proposition}[lemma]{Proposition}
\newtheorem{corollary}[lemma]{Corollary}
\theoremstyle{definition}

\theoremstyle{remark}

\newcommand{\X}{\mathcal X}
\newcommand{\Y}{\mathcal Y}

\newcommand{\Q}{\mathcal Q}
\newcommand{\Ps}{\Pi_*}

\newcommand{\Ee}{\mathbb E}
\newcommand{\R}{\mathbb R}

\newcommand{\Rs}{R_{\mathrm{s}}}
\newcommand{\av}{\mathrm{av}}
\newcommand{\ex}{\mathrm{ex}}
\newcommand{\Eex}{E_{\ex}}
\newcommand{\Ert}{E_{\mathrm{rate}}}
\newcommand{\Esm}{E^{+}}
\newcommand{\Esp}{E_{\mathrm{sp}}}
\newcommand{\Eg}{E_{\mathrm{g}}}
\newcommand{\Ec}{E_{\mathrm{c}}}
\newcommand{\Ea}{E_n^{\av}}
\newcommand{\Em}{E_n^{\max}}
\newcommand{\pa}{P_{\av}^{*}}
\newcommand{\pmx}{P_{\max}^{*}}

\newcommand{\unif}{\mathrm{Unif}}
\newcommand{\ind}{\mathbf 1}
\newcommand{\supp}{\operatorname{supp}}
\newcommand{\eps}{\varepsilon}
\newcommand{\ceil}[1]{\lceil #1\rceil}
\newcommand{\floor}[1]{\lfloor #1\rfloor}
\newcommand{\norm}[1]{\lVert #1\rVert}

\newcommand{\KL}[2]{D\bigl(#1\Vert #2\bigr)}

\newcommand{\code}[1]{{\small\texttt{#1}}}
\newcommand{\secref}[1]{Section~\ref{#1}}
\newcommand{\thmref}[1]{Theorem~\ref{#1}}
\newcommand{\lemref}[1]{Lemma~\ref{#1}}
\newcommand{\propref}[1]{Proposition~\ref{#1}}
\newcommand{\appref}[1]{Appendix~\ref{#1}}
\newcommand{\topic}[1]{\par\smallskip\noindent\textbf{#1.}\enspace}

\ifjournalreview\else
\fi
\begin{document}
\ifjournalreview
\title{Fixed-Length Feedback Reliability of Finite Discrete Memoryless Channels}
\author{Yi Zong}
\maketitle
\else
\thispagestyle{plain}
\fi
\ifjournalreview\else
\begin{center}
{\LARGE\bfseries\color{ink} Fixed-Length Feedback Reliability of\\[3pt]
Finite Discrete Memoryless Channels\par}
\vspace{6pt}
{\large Yi Zong}\\[2pt]
{\small City University of Hong Kong\enspace $\cdot$\enspace \texttt{yizong4-c@my.cityu.edu.hk}}\\[3pt]
{\small\color{sea}17 December 2026\enspace $\cdot$\enspace \ifshortpaper Core article\else Full preprint\fi}
\end{center}
\fi
\begin{abstract}
We determine the reliability function of every finite discrete memoryless
channel with fixed blocklength and noiseless causal output feedback.
At each positive rate we prescribe the smallest integer message count
meeting that rate at each length. The optimal uniform average and maximal
conditional error exponents converge to the same limit. For positive channels a deterministic
game tracks individual competitors and groups of messages. We bound the
error of truncating this game and extend its formula by smoothing to
all channels whose row supports intersect pairwise, even if no output
is common to all rows. When two supports are disjoint, the exponent
is infinite below the
zero-error feedback capacity and equals the sphere-packing exponent
above it. At capacity, zero error persists if the maximum number of
disjoint rows equals the fractional packing number. Otherwise a sequence
of finite rational linear feasibility tests determines the exponent
with a vanishing error bound. The distinction is visible on a five-cycle
channel. At the same limiting rate $\log(5/2)$, the largest zero-error count, the
prescribed count and that count multiplied by the blocklength give
exponents $+\infty$, $\log 32$ and $\log 4$, respectively.
The main results have been formalized in Lean.
\end{abstract}
\ifjournalreview
\else
\fi

\section{Introduction}\label{sec:intro}
How much does the number of messages matter once the limiting rate is
fixed? Consider a channel with five vertices on a cycle. Each vertex
supplies two inputs. An ordinary input outputs either incident edge with
equal probability. Its copy does the same with probability $1/32$ and
otherwise emits $z$ (dotted spokes below). The encoder sees past outputs
without noise. After exactly $n$ uses the receiver makes one decision.

Let $A_n$ be the largest count transmissible without error and put
$b=5/2$. In each row below $n^{-1}\log M_n\to\log b$. The last column
holds for either uniform average or maximal conditional error, optimized
separately.
\begin{center}
\begin{minipage}[c]{\ifcompact\linewidth\else.27\linewidth\fi}
\centering
\begingroup
\setlength{\unitlength}{1pt}
\begin{picture}(110,90)(0,-1)
\color{sea}
\linethickness{.9pt}
\qbezier[8](55,74)(55,61)(55,48)
\qbezier[8](87,51)(74,47)(62,43)
\qbezier[8](75,13)(67,24)(59,35)
\qbezier[8](35,13)(43,24)(51,35)
\qbezier[8](23,51)(36,47)(48,43)
\put(55,41){\makebox(0,0){\large$z$}}
\color{ink}
\linethickness{1.05pt}
\qbezier(55,74)(71,62.5)(87,51)
\qbezier(87,51)(81,32)(75,13)
\put(35,13){\line(1,0){40}}
\qbezier(35,13)(29,32)(23,51)
\qbezier(23,51)(39,62.5)(55,74)
\put(55,74){\circle*{4.5}}\put(87,51){\circle*{4.5}}
\put(75,13){\circle*{4.5}}\put(35,13){\circle*{4.5}}
\put(23,51){\circle*{4.5}}
\scriptsize
\put(55,83){\makebox(0,0){1}}
\put(96,52){\makebox(0,0){2}}
\put(82,9){\makebox(0,0){3}}
\put(28,9){\makebox(0,0){4}}
\put(14,52){\makebox(0,0){5}}
\put(78,69){\makebox(0,0){$e_{12}$}}
\put(92,32){\makebox(0,0){$e_{23}$}}
\put(55,4){\makebox(0,0){$e_{34}$}}
\put(18,32){\makebox(0,0){$e_{45}$}}
\put(32,69){\makebox(0,0){$e_{51}$}}
\end{picture}
\endgroup

\end{minipage}\ifcompact\par\smallskip\else\hspace{.025\linewidth}\fi%
\begin{minipage}[c]{\ifcompact\linewidth\else.68\linewidth\fi}
\centering\small\ifcompact\setlength{\tabcolsep}{4pt}\fi
\begin{tabular}{@{}lll@{}}
\toprule
Message count $M_n$ & Limit of $M_n/b^n$ & Limiting exponent\\
\midrule
$A_n$ & $\alpha\in(0,1)$ & $+\infty$\\
$\ceil{b^n}$ & $1$ & $\log 32$\\
$n\ceil{b^n}$ & $+\infty$ & $\log 4$\\
\bottomrule
\end{tabular}
\end{minipage}
\end{center}
Each message can produce two edges at the first use. After any edge at
most $A_{n-1}$ messages can still be distinguished without error. Hence
$2A_n\le5A_{n-1}$. Since $A_1=2$, we have $A_n\le(4/5)b^n$ for $n\ge1$.
Rounding $b^n$ up takes us outside the zero-error region.

How much error does this excess force? For $n\ge5$ and $M=\ceil{b^n}$
we prove in \secref{sec:cycle} that
\[
 32^{-n}/20\ \le\ \pa(n,M)\ \le\ \pmx(n,M)\ \le\ 32^{4-n}.
\]
The middle row follows at once. The last uses a converse for counts
exceeding $b^n$ by a growing factor. Alternating the last two counts
still gives rate $\log b$, but neither optimal exponent converges.

\ifjournalreview\else\newpage\fi
\subsection{The classification}
Let $W$ have finite nonempty alphabets $\X,\Y$ and row supports
$S_x=\{y:W_x(y)>0\}$. Let $r$ be the largest number of inputs with
pairwise disjoint supports. With $\Delta$ denoting a probability simplex, set
\begin{equation}\label{eq:kappa}
 \frac1\kappa=\min_{U\in\Delta(\X)}\max_{y\in\Y}
               \sum_{x:y\in S_x}U_x,\qquad \Rs=\log\kappa .
\end{equation}
When $r\ge2$, $\Rs$ is the zero-error feedback capacity
\cite{shannon1956zero}. For $r=1$ that capacity is zero even when
$\kappa>1$. All logarithms are natural. At time $i$ a deterministic
encoder may use only the message and outputs through time $i-1$.
Write $\pa$ and $\pmx$ for the separately minimized error probabilities
with a unique terminal decision. A zero error gives exponent $+\infty$.

\begin{theorem}[Exact message counts]\label{thm:exact}
For every such $W$ and every fixed $R>0$, let $M_n=\ceil{e^{nR}}$.
The limits of $-n^{-1}\log\pa(n,M_n)$ and $-n^{-1}\log\pmx(n,M_n)$
exist in $[0,+\infty]$ and agree. Their common value is
\begin{equation}\label{eq:exact}
 \boxed{\displaystyle
 \Eex(W,R)=
 \begin{cases}
   \Esm(W,R),&r=1,\\
   +\infty,&r\ge2,\ R<\Rs,\\
   \Esp(W,R),&r\ge2,\ R>\Rs,\\
   +\infty,&2\le r=\kappa,\ R=\Rs,\\
   \Ec(W),&2\le r<\kappa,\ R=\Rs .
 \end{cases}}
\end{equation}
At $R=0$ the literal count is one and $\Eex(W,0)=+\infty$.
\end{theorem}

Here $\Esp$ is the sphere-packing exponent defined in~\eqref{eq:gallager}.
For the first branch, mix each row with a small fraction of the uniform
output law, evaluate a deterministic game on the positive table and take
the limit as the fraction tends to zero. For positive channels one
can use the game directly. In the last branch every rational accuracy
$0<e<1/100$ admits a finite family of rational linear feasibility
problems. For \emph{every} admissible parameter choice the largest feasible
target in~\eqref{eq:Pe} differs from $\Ec(W)$ by at most $10e$.
Both procedures eliminate optimization over feedback code trees from
the limiting formula.

\subsection{Why the boundary requires a separate argument}
The feedback sphere-packing converse of Nakibo\u{g}lu
\cite[Theorem~1]{nakiboglu2019feedback} treats rates in compact
subintervals strictly between the order-zero R\'enyi capacity and Shannon
capacity. At the lower endpoint the prescribed count satisfies
\[
 0\le n^{-1}\log\ceil{\kappa^n}-\log\kappa\le\kappa^{-n}/n .
\]
No fixed positive rate margin remains. Even deleting half the messages,
a standard step in passing from average to maximum error, can change the
question at this scale. Our construction for this branch retains every
message at the root. It allocates candidates after each output history
and reserves a common zero-error suffix for the final decision.

\subsection{Relation to prior work}
Shannon's support formulation~\cite{shannon1956zero} explains which
rates can be approached without error. Its integer recursion also
gives the constant $\alpha$ in our example. Gallager's moment
method~\cite{gallager1965simple} and the classical sphere-packing
analysis~\cite{shannon1967lower,csiszar2011information} provide the
natural comparison above the support threshold. Feedback converses
include the work of Dobrushin~\cite{dobrushin1962asymptotic} and
Haroutunian~\cite{haroutunian1977lower}. We distinguish the Augustin
method for sphere packing~\cite{nakiboglu2019sphere} from its feedback
application~\cite{nakiboglu2019feedback}. Section~\ref{sec:support}
gives the interior argument in the form required for nonuniform residual
priors. Our constant-multiple bound in \secref{sec:multiple} addresses
the shrinking rate margin by controlling the count itself.

For binary channels, noiseless-feedback block coding has a long history
\cite{berlekamp1964block,zigangirov1970upper}. Bounds on the number
of correctable errors~\cite{zigangirov1976number} have a different
criterion from probabilities under a fixed law. Burnashev
\cite{burnashev2022zero} addresses the binary symmetric channel at
zero rate. A related online record~\cite{ait2026bsc} lists a binary
symmetric channel formalization under the same contributor name as
the general-channel software~\cite{singletaps2026dmc}. We cite the
record for provenance. Our argument below does not depend on a
binary-channel formula.

A fixed number of competitors connects feedback coding with active
simple hypothesis testing. Here a test action specifies one input
for each hypothesis and the observation row depends on the true
hypothesis. Recent work studies minimax algorithms and differential
equation bounds for that problem~\cite{vijayan2025asht,vijayanmandal2026asht}.
The action space in an $M_n$-message code grows with $M_n$. The record
game keeps the log counts of large groups and the identities of a
bounded number of individually significant competitors.
\ifshortpaper\else
Appendices~\ref{app:layers} and~\ref{app:depth} quantify the connection
and show why even binary inputs and outputs do not give a universal
bound on the required number of records.
\fi

Other feedback reliability questions change the stopping or decision
rule. Burnashev's random transmission time~\cite{burnashev1976data},
its cost-constrained extension~\cite{nakiboglu2008error}, and
variable-length Markov-channel coding~\cite{como2009error} allow a
random horizon. Errors-and-erasures decoding~\cite{nakiboglu2012errors}
allows a separate terminal outcome. The lists used here are internal
to a fixed-length code. A missed final decision always counts as error.
Our asymptotic question also differs from determining the best count
at a fixed nonvanishing error level~\cite{polyanskiy2010channel}.

\subsection{How to read the proof}
The two hard cases have separate proofs. For disjoint supports, read
Sections~\ref{sec:support}--\ref{sec:recovery}. The threshold problem
is a balance of how many messages remain possible and how unlikely
their histories are. A reader interested in the jump alone can go
from \secref{sec:support} directly to \secref{sec:cycle}.
For pairwise intersection, start at \secref{sec:game}. The issue is
how to compress likelihoods without losing the second competitor.
Sections~\ref{sec:achieve} and~\ref{sec:converse} compare the two
recursions in opposite directions. Sections~\ref{sec:smoothing}
and~\ref{sec:clocks} restore zero entries. Section~\ref{sec:close}
assembles the conclusions.

\section{Model and rate conventions}\label{sec:model}

A channel $W$ is a nonnegative matrix with row sums one. We allow
duplicate rows, asymmetry and zero entries, including unused columns.
For integers $n,M\ge1$ let $[M]=\{1,\ldots,M\}$. A code consists of
functions
\[
 f_i:[M]\times\Y^{i-1}\longrightarrow\X\quad(1\le i\le n),
 \qquad \varphi:\Y^n\longrightarrow[M].
\]
Its likelihood and conditional error for message $j$ are
\[
 W_j(y^n)=\prod_{i=1}^n W_{f_i(j,y^{i-1})}(y_i),\qquad
 p_j=\sum_{y^n:\varphi(y^n)\ne j}W_j(y^n).
\]
Context distinguishes the path likelihood $W_j(y^n)$ from a channel
row $W_x(y)$. The most recent observation available at time $i$ is
$y_{i-1}$. There is no stopping rule. Define
\ifcompact
\[
\begin{gathered}
 \pa(n,M)=\min_{f,\varphi}M^{-1}\sum_j p_j,\\
 \pmx(n,M)=\min_{f,\varphi}\max_j p_j .
\end{gathered}
\]
\else
\[
 \pa(n,M)=\min_{f,\varphi}M^{-1}\sum_j p_j,\qquad
 \pmx(n,M)=\min_{f,\varphi}\max_j p_j .
\]
\fi
Both minima exist by finiteness. Write $\Ea(W,M)$ and $\Em(W,M)$
for their normalized negative logarithms, with $-\log0=+\infty$.
We suppress $W$ when fixed. Always $\Em\le\Ea$.
Reducing the message count can only improve each optimized error
probability, by retaining the best conditional errors. We make no
finite-length equality claim. Random choices used below to establish
existence are eliminated when the code is fixed.

For a criterion $a\in\{\av,\max\}$ define the rate value by
\ifcompact
\begin{equation}\label{eq:ratevalue}
\begin{gathered}
 \Ert^a(W,R)=\sup_{\substack{M_n\to\infty\\ \liminf_n n^{-1}\log M_n\ge R}} \liminf_n E_n^a(W,M_n),\\
 R\ge0 .
\end{gathered}
\end{equation}
\else
\begin{equation}\label{eq:ratevalue}
 \Ert^a(W,R)=\sup_{\substack{M_n\to\infty\\
                    \liminf_n n^{-1}\log M_n\ge R}}
                   \liminf_n E_n^a(W,M_n),\qquad R\ge0 .
\end{equation}
\fi
The divergence requirement matters at zero. Define $\Eg$ on strictly
positive tables by the game in~\eqref{eq:recordvalue}, and use
\[
 \Esm(W,R)=\lim_{A\to\infty}\Eg((1-e^{-A})W+e^{-A}\unif(\Y),R),
\]
where the uniform law is added to every row.

\begin{theorem}[Rate and smoothing limits]\label{thm:rate}
The smoothing limit exists in $[0,+\infty]$. Both criteria
in~\eqref{eq:ratevalue} have the common value
\[
 \Ert(W,R)=
 \begin{cases}
 \Esm(W,R),&r=1,\\
 +\infty,&r\ge2,\ R\le\Rs,\\
 \Esp(W,R),&r\ge2,\ R>\Rs .
 \end{cases}
\]
For $r\ge2$ one has $\Esm(W,R)=\Esp(W,R)$ at every $R\ge0$.
There exists one diverging sequence with rate tending to $R$ attaining
both rate values as ordinary limits. For every sequence admissible
in~\eqref{eq:ratevalue} the limsup of each exponent is at most that value.
\end{theorem}

In particular, replacing the rate constraint by convergence to $R$ or
the inner liminf by limsup gives the same supremum. For $r=1$ the
stronger sequencewise convergence holds whenever the rate converges
and the count diverges. At $r\ge2$, $R=\Rs$ the supremum alone says
little about a specified count, as our opening example shows.

\topic{A guide to the formulas}
The following dependencies can be used to check each branch independently.
The constants in approximation results are sufficient bounds. They are
large even for small alphabets.
\begin{center}
\ifcompact\footnotesize\setlength{\tabcolsep}{3pt}\fi
\begin{tabular}{@{}>{\raggedright\arraybackslash}p{.29\linewidth}%
>{\raggedright\arraybackslash}p{.32\linewidth}%
>{\raggedright\arraybackslash}p{.32\linewidth}@{}}
\toprule
Question & Finite object & Limit argument\\
\midrule
Can all errors vanish? & Integer count $A_j$ in~\eqref{eq:packing}
 & Normalized count in~\eqref{eq:alpha}\\
What if the rate exceeds $\Rs$ and $r\ge2$? & List and final position code
 & \lemref{lem:interior} and~\eqref{eq:listlower}\\
What if $M_n=\ceil{\kappa^n}$ and $2\le r<\kappa$? & Rational target test~\eqref{eq:Pe}
 & \thmref{thm:critical}, both inequalities in~\eqref{eq:sandwich}\\
What if $W$ is positive? & Table of at most $K$ records, $D$ steps
 & \thmref{thm:positive}, first $D$, then $K$\\
What if $r=1$ with zeros? & Positive perturbation $W^A$
 & \thmref{thm:smooth}, last $A\to\infty$\\
\bottomrule
\end{tabular}
\end{center}

\topic{A necessary rate hypothesis}
The factor $M_n/\kappa^n\to\infty$ by itself does not imply convergence
to $\Esp(W,\Rs)$. For the five-cycle, $M_n=2\cdot6^n$ has this
property. At most $6^n$ messages can be decoded correctly on even one
output string, so both optimal errors are at least $1/2$. Both
exponents tend to zero. This explains the second hypothesis in
\thmref{thm:multiple}.

All asymptotic statements are pointwise in the specified channel and
rate. In what follows $\KL{P}{Q}$ denotes divergence, with a zero term
when $P$ vanishes and value $+\infty$ if $P$ charges a $Q$-null event.
The constants $C_{\mathrm{crit}}$, $C_{\mathrm{rec}}$ and
$C_{\mathrm{sm}}$ occur in the critical allocation, the record game
and the smoothing comparison, respectively. In particular the record
bound for a perturbed channel uses the minimum entry of that perturbed
table. The smoothing bound uses the original minimum \emph{positive}
entry.

\section{Support, lists and the strict interior}\label{sec:support}

This section supplies the ordinary coding and converse bounds used later at
the boundary. Feedback has two distinct uses here. When only a few
candidates remain, two disjoint rows can resolve a list without error.
When many remain, one must count the candidates after \emph{every}
possible output. This distinction accounts for the two scales of the
argument below.

Write $d=|\X|$, $m=|\Y|$, $w_*=\min_{x,y:W_x(y)>0}W_x(y)$
and $L=-\log w_*$. A column that is identically zero may be deleted for
coding on $W$. Indeed, restrict the code to histories avoiding the column,
or extend it arbitrarily on null histories. Its load and its contribution to
the Gallager sum are zero. We keep the original alphabet for smoothing.

\subsection{Counting without error}
Put $\lambda_y(U)=\sum_{x:y\in S_x}U_x$. Finite matrix game duality gives
\begin{equation}\label{eq:faces}
 \kappa^{-1}=\min_U\max_y\lambda_y(U)=\max_Q\min_x Q(S_x).
\end{equation}
The extrema range over probability vectors. Denote the optimal sets by
$\Pi$ and $\Q$, respectively. A uniform mixture of $r$ disjoint rows
gives $r\le\kappa$. The incidence matrix is rational, so the value and
some optimal strategies are rational.

Let $A_j$ be the maximum number of messages transmissible without error
in $j$ uses. For integer $a\ge1$ put
\ifcompact
\[
 T(a)=\max_{n_x\in\mathbb Z_{\ge0}}\left\{\sum_x n_x:\sum_{x:y\in S_x}n_x\le a\ (y\in\Y)\right\}.
\]
\else
\[
 T(a)=\max\left\{\sum_x n_x:\ n_x\in\mathbb Z_{\ge0},\
                     \sum_{x:y\in S_x}n_x\le a\quad(y\in\Y)\right\}.
\]
\fi
At the root, $n_x$ messages use input $x$. Every child must support all
messages compatible with its output. Conversely, feedback permits an
independent code at each child. Consequently
\ifcompact
\begin{equation}\label{eq:packing}
\begin{gathered}
 A_0=1,\qquad A_1=r,\qquad A_{j+1}=T(A_j),\\
 \kappa a-d\le T(a)\le\kappa a.
\end{gathered}
\end{equation}
\else
\begin{equation}\label{eq:packing}
 A_0=1,\qquad A_1=r,\qquad A_{j+1}=T(A_j),\qquad
 \kappa a-d\le T(a)\le\kappa a.
\end{equation}
\fi
The last inequalities follow by relaxing to real variables and rounding
down an optimal vector. If $r=1$, then $A_j=1$ for all $j$. If $r\ge2$,
$A_j\ge r^j$, and summing the rounding losses shows that
\ifcompact
\begin{equation}\label{eq:alpha}
\begin{gathered}
 \frac{A_j}{\kappa^j}\downarrow\alpha,\qquad 0<\frac{A_j-d/(\kappa-1)}{\kappa^j}\le\alpha\le r/\kappa\\
 \text{for all sufficiently large }j.
\end{gathered}
\end{equation}
\else
\begin{equation}\label{eq:alpha}
 \frac{A_j}{\kappa^j}\downarrow\alpha,\qquad
 0<\frac{A_j-d/(\kappa-1)}{\kappa^j}\le\alpha\le r/\kappa
 \quad\text{for all sufficiently large }j.
\end{equation}
\fi
Thus all rates below $\Rs$ eventually permit the prescribed count when
$r\ge2$. If $r=\kappa$, a product of disjoint rows transmits $r^n$
messages at every length. If $2\le r<\kappa$, the exact count at $\Rs$
exceeds $A_n$ at every positive length. In that case both optimal errors
are positive. In fact a single incorrectly decoded positive path gives
$\pa(n,M)\ge w_*^n/M$ whenever $M>A_n$.

\subsection{A list followed by a final decision}\label{sec:list}
For $\rho>0$ put $p=1+\rho$, $\xi_\rho=1/p$. Define
\ifcompact
\begin{equation}\label{eq:gallager}
\begin{gathered}
 Z(\rho)=\min_{U\in\Delta(\X)}\sum_y\left(\sum_x U_x W_x(y)^{\xi_\rho}\right)^p,\\
 G(\rho)=-\log Z(\rho),\qquad G(0)=0 .
\end{gathered}
\end{equation}
\else
\begin{equation}\label{eq:gallager}
 Z(\rho)=\min_{U\in\Delta(\X)}\sum_y\left(\sum_x U_x W_x(y)^{\xi_\rho}\right)^p,
 \qquad G(\rho)=-\log Z(\rho),\qquad G(0)=0 .
\end{equation}
\fi
Thus $\Esp(W,R)=\sup_{\rho\ge0}(G(\rho)-\rho R)$. A column with
load at least $1/\kappa$ gives the lower bound below, and $U\in\Pi$
gives the upper bound in the following estimate.
\begin{equation}\label{eq:Gall-bounds}
 w_*\kappa^{-p}\le Z(\rho)\le m\kappa^{-p}.
\end{equation}
In particular $G(\rho)/\rho\to\Rs$, $B:=\Esp(W,\Rs)\le L+\Rs$,
and $\Esp$ is infinite below $\Rs$. Above $\Rs$ the supremum is locally
over a fixed compact interval and is continuous. At $\Rs$, right continuity
follows by testing each fixed $\rho$ and using monotonicity in the rate.
The same compactness argument in~\eqref{eq:gallager} gives continuity in $W$
at any fixed finite $\rho$.

\begin{lemma}[List bound]\label{lem:list}
For every $b,M\ge1$, $\rho>0$ and integer $k\ge\max(1,\rho)$ there is
a length-$b$ encoder without feedback and a list of at most $k$ messages
whose largest conditional probability of missing the true message is at most
$2(2M)^\rho e^{-bG(\rho)}$.
\end{lemma}
\begin{proof}
Draw $2M$ independent words using a minimizing $U$ in~\eqref{eq:gallager}
at each position. List the $k$ most likely messages, breaking ties in a
fixed order. Given the transmitted word and an output of likelihood $P>0$,
a miss implies that
$\sum_{|J|=k}\prod_{j\in J}(P_j/P)^{\xi_\rho}\ge1$, with $J$ ranging over other
messages and $P_j$ their likelihoods. Raise the sum to $\rho/k$.
Concavity and independence bound its conditional expectation by
$(2M)^\rho P^{-\xi_\rho\rho}(\Ee P_j^{\xi_\rho})^\rho$.
Multiplication by $P$, averaging the true word and summing the outputs
give $(2M)^\rho Z(\rho)^b$, since $1-\xi_\rho\rho=\xi_\rho$.
Fix a codebook with no greater average miss probability and keep the
best $M$ messages. Deleting competitors cannot increase a miss probability.
\end{proof}

For $r\ge2$ two disjoint rows transmit a bit without error. After observing
the first $b$ outputs, both parties know the list. The encoder needs at most
$\ceil{\log_2 k}$ further symbols to specify a position. A miss is charged
as an error. Holding $\rho,k$ fixed while taking $n\to\infty$ gives
\ifcompact
\begin{equation}\label{eq:listlower}
\begin{gathered}
 \liminf_n\Em(W,M_n)\ge \Esp(W,R)\\
 \text{if }\limsup_n n^{-1}\log M_n\le R,\quad r\ge2 .
\end{gathered}
\end{equation}
\else
\begin{equation}\label{eq:listlower}
 \liminf_n\Em(W,M_n)\ge \Esp(W,R)
 \quad\text{if }\limsup_n n^{-1}\log M_n\le R,\quad r\ge2 .
\end{equation}
\fi
The doubling in the proof occurs in constructing a list code. It does not
relax the final message requirement.

\subsection{A converse with a diffuse prior}\label{sec:interior}
We give the argument because the residual prior in the next section is
random and nonuniform. The uniform version in the interior is also
covered by the feedback sphere-packing converse
of Nakibo\u{g}lu~\cite{nakiboglu2019feedback}.

\begin{lemma}\label{lem:interior}
If $\liminf_n n^{-1}\log M_n\ge R>\Rs$, then
$\limsup_n\Ea(W,M_n)\le\Esp(W,R)$. In particular, for any
$\gamma,\delta>0$ and all sufficiently large $h$, a prior with maximum
atom at most $1/\ceil{\exp(h(\Rs+\gamma))}$ forces average error at least
$\exp[-h(B+\delta)]$ in any length-$h$ continuation.
\end{lemma}
\begin{proof}
For a minimizer $U$ at $\rho>0$, set $m_y=\sum_x U_xW_x(y)^{\xi_\rho}$,
$Q_\rho(y)=m_y^p/Z(\rho)$. The directional derivative towards each input
vertex gives $\sum_y m_y^{p-1}W_x(y)^{\xi_\rho}\ge Z(\rho)$, including zero columns.
Consequently
\ifcompact
\begin{equation}\label{eq:Qtilt}
\begin{gathered}
 c_x=\sum_y W_x(y)^{\xi_\rho}Q_\rho(y)^{1-\xi_\rho}\ge Z(\rho)^{\xi_\rho},\\
 V_{\rho,x}(y)=W_x(y)^{\xi_\rho}Q_\rho(y)^{1-\xi_\rho}/c_x .
\end{gathered}
\end{equation}
\else
\begin{equation}\label{eq:Qtilt}
 c_x=\sum_y W_x(y)^{\xi_\rho}Q_\rho(y)^{1-\xi_\rho}\ge Z(\rho)^{\xi_\rho},\qquad
 V_{\rho,x}(y)=W_x(y)^{\xi_\rho}Q_\rho(y)^{1-\xi_\rho}/c_x .
\end{equation}
\fi
Writing $d_x=\KL{V_{\rho,x}}{W_x}$, $i_x=\KL{V_{\rho,x}}{Q_\rho}$, we get
$d_x+\rho i_x=-p\log c_x\le G(\rho)$. At zero price take $V_{0,x}=W_x$
and $Q_0$ uniform.

Fix $\Rs<r'<R$ and $A$ with $G(A)/A<r'$. On $[0,A]$ choose a finite
grid of mesh at most $\lambda$ containing both endpoints. All log ratios
on auxiliary positive supports are bounded for this fixed grid. For a price
$u$ rounded up to $\rho$ on the grid, $i_x\ge0$ yields
\[
 d_x+u(i_x-r')\le\Esp(W,r')+\lambda r'.
\]
Run the given encoder with the auxiliary rows, accumulating the predictable
sums $D_j,I_j$ of $d_x,i_x$. Split time into blocks of length at most
$\ceil{n^{1/3}}$. At a block start $j$, put $z=I_j-jr'$ and price the
block by rounding up $P'(z)$, where
\[
 P(z)=\max_{0\le u\le A}\{uz-u^2/(2\eta)\},\qquad \eta=n^{-2/3}.
\]
The derivative of $P$ is Lipschitz with constant $\eta$. The sum of
the squared block lengths is at most $n\ceil{n^{1/3}}$, and the
price grid is fixed. Thus the total Taylor error is $O(n^{2/3})$.
Summing the block inequalities gives
\[
 D_n+P(I_n-nr')\le n(\Esp(W,r')+\lambda r')+o(n).
\]
When $z\ge A/\eta$ the price is $A$ and $i_x\le G(A)/A<r'$.
The overshoot is at most one block's change, giving $I_n\le nr'+o(n)$.

The pricing rule can depend on the message. Use as a message-independent
reference the output law mixing uniformly over grid prices independently
in each block, with product outputs $Q_\rho$ in that block. The specified
price history costs at most $O(n^{2/3})$ nats in this mixture.
Under the auxiliary law the two accumulated log ratios differ from
their predictable sums by $o(n)$ outside probability $o(1)$, uniformly
in the message and encoder. Indeed the centered increments are
orthogonal, with variance sum $O(n)$, so threshold $n^{2/3}$ suffices.
On these good paths the auxiliary conditional likelihood is at most
$e^{nr'+o(n)}$ times the common reference. The total auxiliary probability
of a correct good path is at most $e^{nr'+o(n)}/M_n$, since each output
is decoded once. On the other good paths the true likelihood is at least
the auxiliary likelihood times $\exp[-n(\Esp(W,r')+\lambda r')-o(n)]$.
Let $\lambda\downarrow0$ and $r'\uparrow R$.

For the second assertion, the probability vectors with coordinates bounded
by $1/k$ form the convex hull of uniform laws on $k$-element subsets.
At an extreme point two strictly fractional coordinates would admit
opposite perturbations, and the sum constraint excludes just one.
Restricting to a subset and redirecting decisions outside it cannot increase
its error. Apply the first assertion with $k=\ceil{\exp(h(\Rs+\gamma))}$
and use $\Esp(W,\Rs+\gamma)\le B$.
\end{proof}

Together, \eqref{eq:listlower} and \lemref{lem:interior} settle the branch
$r\ge2$, $R>\Rs$. There is no fixed positive gap for the prescribed
count at $\Rs$. The next section identifies exactly where a constant
factor in the count can still pay for a converse.

\section{How many excess messages force sphere packing?}\label{sec:multiple}

We now assume $r\ge2$. An excess by a fixed factor has vanishing rate
cost. A sufficiently large factor, depending only on the desired precision,
nevertheless forces a useful lower bound on error. The uniformity in
the remaining length will allow us to apply this assertion inside a tree.

\subsection{The price at the support threshold}
Let $Y_*=\bigcup_{Q\in\Q}\supp Q$, $Z=\Y\setminus Y_*$ and
\[
 \Ps=\{U\in\Delta(\X):\kappa\lambda_y(U)=1\ (y\in Y_*)\}.
\]
There is a $Q\in\Q$ positive on $Y_*$ by averaging finitely many witnesses.
For $U\in\Pi$, the two evaluations of
$\sum_yQ_y\lambda_y(U)=\sum_xU_xQ(S_x)$ show that $\Pi\subseteq\Ps$.
For every $U\in\Ps$ and $Q\in\Q$, the same identity gives
$Q(S_x)=1/\kappa$ on $\supp U$. Put $V_{Q,x}=Q(\cdot\mid S_x)$.
On $\Ps\times\Q$ we have
\begin{align}
 d(U,Q)&=\sum_x U_x\KL{V_{Q,x}}{W_x}\notag\\
 &=\sum_yQ_y\log(\kappa Q_y)
   -\kappa\sum_y Q_y\sum_{x:y\in S_x}U_x\log W_x(y).
 \label{eq:cost}
\end{align}
It lies in $[0,L]$, is affine in $U$, convex in $Q$ and continuous.
We use the first line also for unrestricted $U$.
For $\mathcal P=\Pi$ or $\Ps$ the max-min and min-max of $d$ coincide.
Indeed the vector of costs at the finitely many vertices of $\mathcal P$,
as $Q$ varies, plus the nonnegative orthant is closed and convex.
Separate a constant vector strictly below the min-max from this set.
The normal can be chosen nonnegative and normalized to sum one.
It specifies a mixture of vertices guaranteeing that constant. Write
$B_{\Y}$ and $B_*$ for the respective values.

\begin{lemma}\label{lem:infiniteprice}
One has $B_{\Y}\le B$. Moreover there are a rational $U^0\in\Pi$
and a rational $\delta_0\in(0,1]$ with
$\kappa\lambda_z(U^0)\le1-\delta_0$ for every $z\in Z$.
\end{lemma}
\begin{proof}
In~\eqref{eq:Qtilt}, $c_x\ge\kappa^{-1}\exp[\xi_\rho(\Rs-B)]$.
Uniformly in $Q_\rho$, expand $c_x$ as
\[
 Q_\rho(S_x)+\xi_\rho\sum_{y\in S_x}Q_\rho(y)\log\frac{W_x(y)}{Q_\rho(y)}
 +O(\xi_\rho^2).
\]
This holds even near zero since $v^{1/2}(1+\log^2 v)$ is bounded on
$(0,1]$. Take a convergent subsequence as $\xi_\rho\downarrow0$. The limit
$Q_0$ belongs to $\Q$. Average the expansion with any $U\in\Pi$.
The constant term is at most $1/\kappa$, so the limiting linear term
is at least $(\Rs-B)/\kappa$. Equation~\eqref{eq:cost} gives
$d(U,Q_0)\le B$ simultaneously for all such $U$.

If some $z\in Z$ were tight throughout $\Pi$, minimizing $\lambda_z$
over $\Pi$ would have value $1/\kappa$. Finite linear programming duality
would give $v_y\ge0$ with
$\ind_{\{z\in S_x\}}+v(S_x)\ge(1+\sum_yv_y)/\kappa$ for every $x$.
Normalizing $v+\delta_z$ gives an optimal output assigning positive
mass to $z$, a contradiction. Average rational witnesses of slack and
take their minimum slack. For $Z=\varnothing$ take $\delta_0=1$.
\end{proof}

\subsection{A constant-multiple converse}
\begin{theorem}\label{thm:multiple}
For a finite channel with $r\ge2$ put $B=\Esp(W,\Rs)$.
For every $\eps>0$ there exist $S_0,N_0$ such that for all
$n\ge N_0$ and $M\ge S_0\kappa^n$,
\begin{equation}\label{eq:multiple}
 \pa(n,M)\ge \exp[-n(B+\eps)].
\end{equation}
Consequently if $M_n/\kappa^n\to\infty$ and
$n^{-1}\log M_n\to\Rs$, both exponents converge to $B$.
\end{theorem}
\begin{proof}
Choose a positive $\delta$ smaller than both $1/2$ and $\eps/8$.
For the reference $Q_0$ obtained in \lemref{lem:infiniteprice}, write
$d_x(0)=\KL{V_{Q_0,x}}{W_x}$. The linear program maximizing
$\sum_xU_xd_x(0)$ over $U\in\Pi$ has value at most $B$.
By duality there are nonnegative $u_y$ with sum $u_\Sigma$ such that
\[
 d_x(0)\le B+\kappa u(S_x)-u_\Sigma .
\]
Put $Q_a=(1-au_\Sigma)Q_0+au$, $V_{a,x}=Q_a(\cdot\mid S_x)$ and
$d_x(a)=\KL{V_{a,x}}{W_x}$. For some $a_0>0$ and all $0<a\le a_0$,
\begin{equation}\label{eq:sloping}
 \log[\kappa Q_a(S_x)]\ge a(d_x(a)-B-\delta).
\end{equation}
For tight rows use the derivative at zero and continuity of $d_x$.
For all other rows there is strict slack at zero. Decrease $a_0$ so
$1-a_0u_\Sigma\ge1/2$. The auxiliary log likelihood relative to $W_x$
has uniformly bounded second moment by boundedness of $v\log^2v$.
\ifshortpaper\else

To see the direction of this perturbation, the primal constraints
$\kappa\lambda_y(U)\le1$ have multipliers $u_y\ge0$, while the
normalization $\sum_x U_x=1$ has a free multiplier $v$. The dual
constraints are $v+\kappa u(S_x)\ge d_x(0)$ with objective $v+u_\Sigma$.
We may increase $v$ to $B-u_\Sigma$ without losing feasibility.
When $Q_0(S_x)=1/\kappa$,
\[
 \left.\frac{d}{da}\log[\kappa Q_a(S_x)]\right|_{a=0}
 =\kappa u(S_x)-u_\Sigma\ge d_x(0)-B .
\]
The margin $\delta$ absorbs both the first-order remainder
and the change in $d_x(a)$. Finiteness permits one choice of $a_0$
for all rows.
\fi

\topic{Choosing predictable prices}
Run an arbitrary encoder with uniform messages and rows $V_{a_i,X_i}$.
The price may depend on the message and the preceding outputs. Write
\[
 Y_j=\sum_{i=1}^j(d_{X_i}(a_i)-B-2\delta),\qquad
 T_j=\sum_{i=1}^j\log[\kappa Q_{a_i}(S_{X_i})].
\]
Stop at the first $Y_j\ge2\delta n$ (a trigger), or at $n$.
Increments of $Y$ have magnitude at most $C_0=4+L+B$. We need a common
reference that can afford to describe the prices without a growing
overhead at a nontriggered endpoint.

Let $T=\delta n$, choose a large constant $F$, put
$g_*=\sqrt{FT/a_0}$ and use the convex function
\[
 f(y)=
 \begin{cases}
 FT/(T-y),&y\le T-g_*,\\
 FT/g_*+a_0(y-T+g_*),&y\ge T-g_* .
 \end{cases}
\]
Then $f(0)=F$ for large $n$. Choose $0<\theta<1/8$ with
$8C_0\theta\le\delta/2$. At the start of a block choose $l\ge0$ so that
\[
 (1-\theta)g_l<\max(T-Y_j,g_*)\le g_l,\qquad
 g_l=2C_0n(1-\theta)^l.
\]
Use price $a=FT/g_l^2$ for $b_l=\floor{\theta g_l/C_0}$ steps or
until stopping. Since $g_l\ge g_*$, $b_l\ge\theta g_l/(2C_0)$ for large $n$.
Throughout the block the denominator in $f'=FT/\max(T-y,g_*)^2$,
before squaring, lies between $(1-2\theta)g_l$ and $(1+\theta)g_l$.
Thus $|f'-a|\le8\theta a$. Summation of~\eqref{eq:sloping} gives
\[
 \Delta T_j\ge\Delta f(Y_j)+(\delta/2)a\,(\text{steps used}).
\]
\ifshortpaper\else
Indeed let $b$ be the actual number of steps in this block.
The excess of the predictable cost over $B+2\delta$ is $\Delta Y_j$.
By~\eqref{eq:sloping} and the bound on $f'$,
\begin{align*}
 \Delta T_j&\ge a\Delta Y_j+\delta ab,\\
 \Delta f(Y_j)&\le a\Delta Y_j+8\theta a|\Delta Y_j|
              \le a\Delta Y_j+8\theta aC_0 b .
\end{align*}
Subtracting gives the claim, including for a truncated last block.
The unused $\delta ab/2$ will cover the cost of identifying the block
scale to a reference that cannot see the message.
\fi

\topic{A reference independent of the message}
At each new block the reference draws $l$ with probability $2^{-l-1}$
and uses $Q_a$ independently for $b_l$ steps. For unused tiny scales
truncate $a$ above by $a_0$ and $b_l$ below by one. Write $\mathbb Q$
for this output law. Specifying a block costs $c_l=(l+1)\log 2$.
For a full block the gain $(\delta/2)ab_l$ is at least
$F\delta^2\theta(1-\theta)^{-l}/(8C_0^2)$. At the end of the last
possibly incomplete block, $f$ is at least
$F\delta(1-\theta)^{-l}/[2C_0(1+\theta)]$.
Choose $F$ so that these quantities exceed $c_l$ and $2c_l$, respectively,
for every $l$. This is possible since $\sup_l(l+1)(1-\theta)^l<\infty$.
At stopping, $T_j-\sum c_l\ge f(Y_j)/2-F$.
For a stopped path of message $i$ its auxiliary prefix law $V_i$ therefore
satisfies
\begin{equation}\label{eq:pricecost}
 V_i(y^j)\le\mathbb Q(y^j)\kappa^j
 \begin{cases}
 e^F,&\text{no trigger},\\
 e^{-\gamma n},&\text{trigger},
 \end{cases}
 \qquad \gamma=a_0\delta/3 .
\end{equation}
Indeed the reference contains the specified price sequence and on that
branch the auxiliary-to-reference likelihood ratio is $\kappa^j e^{-T_j}$.
On triggering, $f(Y_j)\ge a_0\delta n$.

\topic{Returning to the channel}
The stopped centered log likelihood has variance $O(n)$, by orthogonality
with all increments set to zero after stopping. As $Y_j\le2\delta n+C_0$,
outside auxiliary probability $o(1)$ we have
\begin{equation}\label{eq:return}
 W_i(y^j)\ge V_i(y^j)e^{-jB-6\delta n}.
\end{equation}
Take $S_0\ge8e^F$. If nontriggered good paths have auxiliary mass at least
$1/2$, their correct mass is at most $e^F\kappa^n/M\le1/8$ by
\eqref{eq:pricecost}. Now use~\eqref{eq:return}.

In the remaining case, good pairs at a trigger carry at least a third
of the auxiliary mass for large $n$. Group them by length $j$ and prefix
$y^j$. Discard each group of mass $\sum_i V_i(y^j)/M<\mathbb Q(y^j)/(6n)$.
This costs at most $1/6$. In a retained group the largest normalized
auxiliary atom is at most $6n e^{-\gamma n}\kappa^{-h}$, $h=n-j$.
For large $n$ this is at most $1/\ceil{\exp(h(\Rs+\gamma/2))}$.
By \lemref{lem:interior} the true continuation error under these weights
is at least $\frac12e^{-h(B+\delta)}$. This includes bounded $h$, even
zero, since at most $m^h$ times the largest atom can be correct.
Use~\eqref{eq:return} on each prefix. At a fixed length the resulting
contributions are disjoint in message and history. Summing over lengths
can overcount a true error by at most $n$, since stopping used the message.
We obtain $\pa(n,M)\ge (12n)^{-1}e^{-n(B+7\delta)}$.
This proves~\eqref{eq:multiple}. The last assertion uses
\eqref{eq:listlower} and $\Em\le\Ea$.
\end{proof}

\section{A finite allocation problem at the threshold}\label{sec:plan}

Throughout Sections~\ref{sec:plan}--\ref{sec:recovery}, $2\le r<\kappa$.
With $j$ uses left, measure a group of compatible messages in units
of $\kappa^j$. On an ordinary output in $Y_*$, proportions in $\Ps$
preserve these units. A column in $Z$ can change the number of units.
We call such a change a jump. A group that has already paid a large
deviation cost can finish by list coding. Every other group must fit
inside a zero-error code at the end. These observations suggest tracking
both a count and a cost.

The count answers a question about space in a suffix code. The cost
answers a different question about how much error probability the
prefix has already absorbed. On a jump, the test allows a change in
count but gives no cost credit for that segment. This forces a single
allocation to work even when the jump time is unknown.

\subsection{Parameters}\label{sec:parameters}
Fix a rational $0<e<1/100$ and an integer $C_{\mathrm{crit}}>10+d+m+L+\Rs$.
Use rational auxiliary numbers unless an integer is specified.
\begin{enumerate}
\item Choose $0\le B_-\le B\le B_-+e$ and an integer
$S\ge3$ such that~\eqref{eq:multiple} holds with $S_0=S-1$
and $\eps=e$ for all sufficiently large lengths.
Take $0<a_0\le\alpha$ from~\eqref{eq:alpha}.
\item Set $\theta=e/(10C_{\mathrm{crit}})$, $\ell=\theta\delta_0$, $\lambda=1-\ell$.
Choose
\ifcompact
\[
\begin{gathered}
 0<\omega<\frac{\ell a_0}{100\kappa},\\
 0<u<\min\{\omega a_0/100,(1-\alpha)/10\},\\
 \alpha\le a_+\le\alpha+u .
\end{gathered}
\]
\else
\[
 0<\omega<\frac{\ell a_0}{100\kappa},\quad
 0<u<\min\{\omega a_0/100,(1-\alpha)/10\},\quad
 \alpha\le a_+\le\alpha+u .
\]
\fi
The reserve $\omega$ will pay for integral rounding near the end.
\item Take integers $J\ge1$ and $H>J$, and $0<\nu\le e/10$, with
$h=1/H$ and
\ifcompact
\begin{equation}\label{eq:params}
\begin{gathered}
 2S\lambda^J\le a_0/4,\quad C_{\mathrm{crit}}(J+1)h\le e,\\
 \kappa^J S(10C_{\mathrm{crit}}\nu+C_{\mathrm{crit}}^2h)\le ue^2 .
\end{gathered}
\end{equation}
\else
\begin{equation}\label{eq:params}
  2S\lambda^J\le a_0/4,\quad C_{\mathrm{crit}}(J+1)h\le e,\quad
  \kappa^J S(10C_{\mathrm{crit}}\nu+C_{\mathrm{crit}}^2h)\le ue^2 .
\end{equation}
\fi
Choose $J$ first. Then $h$ and $\nu$ may be arbitrarily small.
\item Choose a finite rational set $\mathcal N\subset\Q$ positive
on $Y_*$ such that for each $Q\in\Q$ some $Q'\in\mathcal N$ satisfies
$\sup_{U\in\Ps}|d(U,Q)-d(U,Q')|\le\nu$.
Approximate $d(\cdot,Q')$ on $\Ps$ by a rational linear functional
$\widehat d_{Q'}$ to within $\nu$. Compactness, continuity, and mixing
rational points with one full-support point on $Y_*$ suffice.
Let $\mathcal L=[0,C_{\mathrm{crit}}]\cap\nu\mathbb Z$.
\end{enumerate}
All choices exist for each fixed channel. This specification uses
enclosures for real quantities. No running-time bound or oracle for
deciding whether an arbitrary real entry vanishes is implicit here.

\subsection{Variables and constraints}
Test a target $b\in[0,C_{\mathrm{crit}}]\cap e\mathbb Z$. A node at depth $j$ after
$l$ jumps carries masses indexed by costs $c\in[0,C_{\mathrm{crit}}]\cap h\nu\mathbb Z$.
At the root $(j,l)=(0,0)$ put mass one at zero. Remove every group for which
\begin{equation}\label{eq:exit}
 c+(1-jh)B_-\ge b.
\end{equation}
Call the remaining masses $s_c$. Require $\sum_c s_c\le S$.
If $l=J$, stop here, even at depth $H$. Otherwise, if $j=H$, require
$\sum_c s_c\le a_+$ and stop.

At every continuing node, for \emph{each} $Q\in\mathcal N$, choose
nonnegative vectors $f_{c,v}=(f_{c,v,x})_{x\in\X}$, $v\in\mathcal L$,
with $p_{c,v}=\sum_x f_{c,v,x}$, satisfying
\begin{align}
 \sum_v p_{c,v}&=s_c,\notag\\
 \kappa\sum_{x:y\in S_x} f_{c,v,x}&=p_{c,v}\qquad(y\in Y_*),\label{eq:assign}\\
 |\widehat d_Q(f_{c,v})-v p_{c,v}|&\le 2\nu p_{c,v}.\notag
\end{align}
Thus $U_{c,v}=f_{c,v}/p_{c,v}$ belongs to $\Ps$ and
$|d(U_{c,v},Q)-v|\le3\nu$ whenever $p_{c,v}>0$.
The \emph{same} vectors must serve all successors of this choice of $Q$.
Sum contributions with identical costs before applying~\eqref{eq:exit}
at depth $j+1$.
\begin{center}
\ifcompact\begingroup
\footnotesize\setlength{\unitlength}{1pt}
\begin{picture}(238,88)
\color{ink}
\put(38,62){\framebox(162,22){After exits, $Q$ gives $f_{c,v}=pU$}}
\put(119,62){\line(0,-1){12}}
\put(57,50){\line(1,0){124}}
\put(57,50){\vector(0,-1){12}}
\put(181,50){\vector(0,-1){12}}
\color{sea}
\put(0,3){\framebox(114,35){}}
\put(57,27){\makebox(0,0){Ordinary child}}
\put(57,14){\makebox(0,0){mass $p$ at $c+hv$}}
\put(124,3){\framebox(114,35){}}
\put(181,27){\makebox(0,0){Jump at $z\in Z$}}
\put(181,14){\makebox(0,0){mass $\kappa p\lambda_z(U)$ at $c$}}
\end{picture}
\endgroup
\else
\begingroup
\small
\setlength{\unitlength}{1pt}
\begin{picture}(415,88)
\color{ink}
\put(0,32){\framebox(85,24){$s_c$ after exits}}
\put(85,44){\vector(1,0){28}}
\put(99,53){\makebox(0,0){$Q$}}
\put(113,26){\framebox(95,36){}}
\put(160,51){\makebox(0,0){One portion}}
\put(160,37){\makebox(0,0){$f_{c,v}=pU$}}
\put(208,44){\line(1,0){17}}
\put(225,23){\line(0,1){42}}
\put(225,65){\vector(1,0){21}}
\put(225,23){\vector(1,0){21}}
\color{sea}
\put(246,47){\framebox(169,36){}}
\put(330,72){\makebox(0,0){Ordinary child at $l$ jumps}}
\put(330,58){\makebox(0,0){mass $p$ at cost $c+hv$}}
\put(246,5){\framebox(169,36){}}
\put(330,30){\makebox(0,0){Child $z\in Z$ at $l+1$ jumps}}
\put(330,16){\makebox(0,0){mass $\kappa p\lambda_z(U)$ at cost $c$}}
\end{picture}
\endgroup
\fi
\end{center}
\noindent
Here $p=p_{c,v}$ and $U=U_{c,v}$ when $p>0$. A zero portion
contributes zero mass to every successor. The jump child aggregates
all $v$ at the original cost $c$ and increases $l$ by one. The
ordinary child leaves $l$ unchanged.

\topic{Two allocations with the same mean}
In the five-cycle use a uniform edge reference and spread each
input class uniformly over vertices. On either incident edge the copy
likelihood is $1/32$ of the ordinary likelihood. Thus a portion with
copy fraction $p$ has cost rate $p\log32$ and jump multiplier $5p/2$.
Before rounding, $p=2/5$ throughout gives every ordinary survivor
the increment $h\log4$. Split unit mass instead into $3/5$ using only
originals and $2/5$ using only copies. The increments are now zero
and $h\log32$. Both allocations give unit jump mass and the same mean
ordinary cost. With a required increment strictly between $h\log4$ and $h\log32$,
only the split permits some mass to exit at the next boundary.

\topic{The finite test}
A fixed target determines the exit tests without reference to the
unknown masses. The entire finite history tree therefore gives one
rational linear feasibility test. Real and rational feasibility agree
here. Split each equality into two inequalities and eliminate variables
successively by pairing each lower bound with each upper bound.
All coefficients remain rational. When restoring a variable, the resulting
nonempty interval with rational finite endpoints contains a rational
choice, also if one or both ends are unbounded. Define
\begin{equation}\label{eq:Pe}
 P_e=\max\{b\in[0,C_{\mathrm{crit}}]\cap e\mathbb Z:\text{the test is feasible}\}.
\end{equation}
Zero is feasible. The notation suppresses all other parameter choices.
Groups may carry distinct labels even at equal costs by splitting
each prescribed flow proportionally. Convex mixtures of feasible
continuations can likewise retain separate labels.

Let $Q_*$ minimize $\max_{U\in\Ps}d(U,Q)$. At every step use one
fixed net point approximating $Q_*$ and follow its ordinary successor. All positive flows have
$v\le B_*+4\nu$. Above $\max\{B_-,B_*+4\nu\}$ no group could exit,
leaving mass $1>a_+$ at the end. Hence
\begin{equation}\label{eq:Pupper}
 P_e\le \max\{B_-,B_*+4\nu\}.
\end{equation}

\begin{theorem}[Critical approximation]\label{thm:critical}
Let $W$ be a finite channel with $2\le r<\kappa$, and put
$M_n=\ceil{\kappa^n}$. For every rational $0<e<1/100$ and every
choice satisfying \secref{sec:parameters}, the target $P_e$
in~\eqref{eq:Pe} satisfies
\begin{equation}\label{eq:sandwich}
 P_e-4e\le\liminf_n\Em(M_n)\le\limsup_n\Ea(M_n)\le P_e+10e .
\end{equation}
Consequently the two exponents converge to the same $\Ec(W)$,
and $|P_e-\Ec(W)|\le10e$.
\end{theorem}

The right inequality will follow by extracting fractional flows from
a code. For the left inequality we must address two apparent advantages
of the test. It can split indivisible messages, and it can choose a flow
after seeing $Q$. Sections~\ref{sec:integers} and~\ref{sec:information}
remove these advantages separately. Section~\ref{sec:recovery} combines
the constructions.

\section{Extracting an allocation from an arbitrary code}\label{sec:extraction}

Suppose that infinitely often a code with $\ceil{\kappa^n}$ messages has
average error at most $\exp[-n(b+8e)]$. We show feasibility at $b$.
Set $k=\ceil{\sqrt n}$ and $t_j=\floor{j(n-k)/H}$.
The finite test is fixed as $n$ increases. Each history of the test
specifies a separate experiment. Masses of different experiments are
never added.

The difficulty is to extract one allocation from histories belonging
to different messages. We first count the messages with small
conditional error at a common prefix. We can then discard exceptional
histories under an auxiliary output law without losing appreciable
mass under the message-dependent laws.

\subsection{Two comparisons for surviving mass}
At depth $j$ let $q=n-t_j$. An auxiliary history $a$ records the output
prefix and the locations of all forced outputs, to be specified below.
Write $P(a)$ for its reference probability and $\pi(a)$ for the product
of the uniform location probabilities alone. Each pair $(i,a)$ of a
message and a history has a nonnegative weight $\mu_i(a)$ and, when
positive, a unique assigned cost $c$. With $W_i(y^t)$ denoting the real
prefix probability, maintain at arrival
\begin{align}
 \mu_i(a)&\le \kappa^{-q}P(a),\label{eq:massref}\\
 \mu_i(a)&\le\frac{\pi(a)}{M_n}W_i(y^{t_j})
   \exp\{n[c+4jh\nu+lhC_{\mathrm{crit}}+o(1)]\}.\label{eq:massreal}
\end{align}
Both hold with mass $1/M_n$ at the root. During an extension one may
use the old cost and add $hC_{\mathrm{crit}}+o(1)$ inside the brackets.

\begin{lemma}[Transferring small sets]\label{lem:mass}
Under~\eqref{eq:massref}--\eqref{eq:massreal}, after exits and up to
the next cost update, a history event $F$ carries active mass at most
$SP(F)+o(1)$. A set of pairs selected using both $i$ and $a$ has
mass at most $S\tau+o(1)$ if each selected weight is at most
$\tau\kappa^{-q}P(a)$, where $0\le\tau\le1$.
\end{lemma}
\begin{proof}
After the exit test, an old cost satisfies, throughout the next segment
with $q$ now the current residual length,
\[
 c+4jh\nu+(l+1)hC_{\mathrm{crit}}+(q/n)(B+e)\le b+4e+o(1)
\]
by~\eqref{eq:params} and $B+e-B_-\le2e$. Write $p_i(y^{n-q})$ for
the true conditional error of the residual code. Pairs with
$p_i\ge\exp[-q(B+e)]$ have total weight at most
$\exp[-n(4e-o(1))]$. Indeed, multiply~\eqref{eq:massreal} by
$\exp[q(B+e)]p_i$ and sum. For fixed forced locations, the real
prefix sum is bounded by the original error. Averaging over locations
introduces no factor for their number.
\ifshortpaper\else

For the calculation let $E_q$ be the set of pairs with large residual
error and write $y$ for a prefix of length $n-q$. Conditional on a
tuple $\mathbf t$ of forced positions, the labels of surviving pairs
are determined by the message and the prefix. In particular no pair
occurs twice within this one experiment. Writing $P_{\rm err}$ for the
original uniform average error, we obtain
\begin{align*}
 \sum_{(i,a)\in E_q}\mu_i(a)
 &\le e^{n(b+4e+o(1))}
   \sum_{\mathbf t}\pi(\mathbf t)\frac1{M_n}
       \sum_{i,y}W_i(y)p_i(y)\\
 &=e^{n(b+4e+o(1))}P_{\rm err}
 \le e^{-n(4e-o(1))}.
\end{align*}
The first line enlarges the nonnegative inner sum to all prefixes
and messages, including those absent in the auxiliary experiment.
This is why deleting exceptional pairs does not change the estimate.
\fi

At each prefix fewer than $(S-1)\kappa^q+1$ messages have smaller
conditional error, by restricting the residual code to those messages
and applying~\thmref{thm:multiple}. Here $q\ge k\to\infty$.
Multiply this count by $\kappa^{-q}P(a)$ and sum over $a\in F$ for
the first bound. For the second, multiply by $\tau\kappa^{-q}P(a)$
and sum over all histories. Add back the negligible mass of pairs
with larger conditional error in each case.
\end{proof}
In particular the total active mass is at most $S+o(1)$.

\subsection{The ordinary experiment}
Fix a requested $Q\in\mathcal N$ and let $N=t_{j+1}-t_j$.
Generate reference outputs independently under $Q$. Extend each
message using $V_{Q,x}$ at its actual input $x$, without deleting any
paths during this segment. Since $V_{Q,x}\le\kappa Q$, the reference
comparison persists. Each log likelihood increment relative to $W_x$
is at most $L$, as required for the interim bound.

Let $\widehat U$ and $\widehat P$ be the empirical input and joint laws.
Except on pairs of total weight $o(1)$, uniformly,
\ifcompact
\begin{equation}\label{eq:empirical}
\begin{gathered}
 \widehat P_Y=Q+o(1),\\
 \widehat P(x,y)=\widehat U_x V_{Q,x}(y)+o(1),\\
 \sum_x\widehat U_x\log(\kappa Q(S_x))=o(1).
\end{gathered}
\end{equation}
\else
\begin{equation}\label{eq:empirical}
 \widehat P_Y=Q+o(1),\quad
 \widehat P(x,y)=\widehat U_x V_{Q,x}(y)+o(1),\quad
 \sum_x\widehat U_x\log(\kappa Q(S_x))=o(1).
\end{equation}
\fi
For the first assertion use \lemref{lem:mass} and the law
of large numbers. For the second, condition on the old pair. The
differences of joint indicators from their conditional expectations
are bounded martingale differences. A coordinate tolerance $N^{-1/4}$
works in both assertions. For the third the sum is nonnegative.
If larger than $N^{-1/4}$, the ratio in~\eqref{eq:massref} acquires
a factor at most $\exp(-N^{3/4})$ because its successive multipliers
are $1/(\kappa Q(S_x))$. Apply the pair bound.

Every limit input law in~\eqref{eq:empirical} uses only rows with
$Q(S_x)=1/\kappa$ and produces $Q$ under the auxiliary transitions.
Since $Q$ is positive on $Y_*$, the law belongs to $\Ps$.
\ifshortpaper\else
In detail, write $U_\infty$ for a subsequential limit.
The last relation of~\eqref{eq:empirical} integrates a nonnegative
function to zero. Thus every row of positive $U_\infty$-mass is tight.
The first two relations now give, for $y\in Y_*$,
\[
 Q_y=\sum_x U_{\infty,x} V_{Q,x}(y)
     =\kappa Q_y\sum_{x:y\in S_x}U_{\infty,x}.
\]
Division by $Q_y$ is justified precisely because the net was chosen
positive on the whole active set. If the distance to $\Ps$ did not
tend to zero uniformly, a sequence of good paths at distance bounded
away from zero would have a limit contradicting this equality.
\fi
Thus a nearest $U'\in\Ps$ differs from $\widehat U$ by $o(1)$ uniformly,
by compactness. On these paths the mean log likelihood ratio of
$V_{Q,x}$ to $W_x$ is $d(U',Q)+o(1)$, since the net is finite.
Round this to a level $v$ within $\nu$ of $d(U',Q)$.
Integrating $U'$ against the good mass at each $(c,v)$ gives
$f_{c,v}$. The row and cost constraints in~\eqref{eq:assign} hold
and the conservation equations hold within $o(1)$. Delete the
exceptional pairs and replace $c$ by $c+hv$. This preserves
\eqref{eq:massreal} since $N/n=h+o(1)$.

\subsection{Why one flow serves every jump}
Restart at the \emph{beginning} of the segment for each $z\in Z$.
Choose a uniform location $T$ among its $N$ uses. At that location
force reference output $z$ and multiply message weights by
$\kappa\ind_{\{z\in S_x\}}$. Include the factor $1/N$ in both
measures. Use ordinary transitions elsewhere. Comparison
\eqref{eq:massref} still holds, and the total likelihood charge is at
most $NL+\log\kappa$. Keep the old cost and charge one jump.

Before the input at $T$, the actual encoder has received no signal
about the forced location. Thus the input law there is precisely that
of the undeleted ordinary experiment at the same time. Subsequent
auxiliary rows sum to one. Averaging over $T$ gives jump mass at old
cost $c$ equal to
\[
 \kappa\int_{\text{ordinary paths at }c}\lambda_z(\widehat U)\,d\mu
 =\kappa\sum_v\sum_{x:z\in S_x} f_{c,v,x}+o(1).
\]
In particular the forced experiment need not reproduce the empirical
type that would have followed an ordinary output.
\ifshortpaper\else

To see the order of averaging, denote the undeleted ordinary measure
restricted to old cost $c$ by $\mu_c$. Let $X_s$ be the input on that
path at the $s$th use of the segment. The forced contribution is
\[
 \frac{\kappa}{N}\sum_{s=1}^N\int\ind_{\{z\in S_{X_s}\}}\,d\mu_c
 =\kappa\int\sum_x\widehat U_x\ind_{\{z\in S_x\}}\,d\mu_c.
\]
On the left only the input at a single time is probed. The full
ordinary type appears only after the sum over $s$ has been taken.
In particular one cannot first condition on a future ordinary cost
level $v$ and then force an output using that conditional distribution.
\fi

\subsection{The terminal test}
If $j=H$ and $l<J$, residual length is $k$ and surviving costs are
below $b$. Nonzero conditional errors are at least $w_*^k$.
By~\eqref{eq:massreal} their total weight is $o(1)$, as $k=o(n)$.
At most $A_k$ messages have zero conditional error at any prefix.
Equation~\eqref{eq:massref} now bounds surviving mass by
$A_k/\kappa^k=\alpha+o(1)$. At the jump cap only the bound $S+o(1)$
is needed. The history tree has fixed finite size. Take a single
subsequence on which all bounded flows and masses converge. The exit
tests use fixed labels, so all limiting constraints hold exactly.

Finally $A_n<\kappa^n$ gives $\pa(n,M_n)\ge w_*^n/M_n$ and hence a
limsup at most $L+\Rs<C_{\mathrm{crit}}$. If that limsup exceeded $P_e+10e$, then
$b=P_e+e$ would lie on the target grid since $b<P_e+10e<C_{\mathrm{crit}}$.
Infinitely often the exponent would exceed $b+8e=P_e+9e$.
Feasibility at $b$ would contradict the definition of $P_e$,
proving the right inequality of~\eqref{eq:sandwich}.

\section{Integer allocation within one segment}\label{sec:integers}

For a joint law $\zeta$ supported where $W_x(y)>0$, write
\[
 I_W(\zeta)=\sum_{x,y}\zeta_{xy}\log
                  \frac{\zeta_{xy}}{\zeta_{x\cdot}W_x(y)} .
\]
This is a conditional divergence. It is continuous on that closed face
by the entropy identity, including at zero row masses. We use the word
\emph{protect} for transferring messages to a separate zero-error
procedure, justified in \secref{sec:recovery}.

\begin{lemma}\label{lem:integer}
Consider $N$ consecutive uses, $N/n\to h$, ending with at least
$k=\ceil{\sqrt n}$ uses left. A batch of compatible messages starts with
normalized size $s_0\le M$, where $M$ is fixed and counts are always
divided by $\kappa$ to the power of the residual length.
Given $P\in\Ps$ and $\eta,\tau,\chi>0$, a deterministic strictly causal
rule has the following properties on every path for all sufficiently
large $n$, uniformly in $P,s_0$.
\begin{enumerate}
\item The sum of sizes transferred to protection, measured at transfer,
is at most $\tau$.
\item If all outputs belong to $Y_*$, the remaining size is at most
$(1+\eta)s_0$. For each remaining message its segment type $\zeta$ satisfies
$I_W(\zeta)\ge d(P,Q^\circ)-\chi$, where $Q^\circ$ is a nearest point in
$\Q$ to the output type $\Theta$, with fixed tie breaking.
\item If the first output outside $Y_*$ is $z$, the final remaining size
is at most $(1+\eta)s_0\kappa\lambda_z(P)+\tau$.
\end{enumerate}
\end{lemma}

\begin{proof}
Choose $0<a<\tau/8$. Whenever the size $s$ falls below $a$, transfer
the entire batch and stop. Until a jump, keep an account $z_x$ for each
input, initially $\eta s_0/(4d)$, and put $Z_b=\sum_x z_x$. With a small
fixed $\gamma>0$ use proportions
\[
 P_j=(1-\gamma Z_b/s)P+(\gamma/s)\sum_x z_x\delta_x .
\]
Subdivide the batch by joint count tables accumulated in this segment.
For each table round its allocation to $P_j$ down, distributing the
remaining units in a fixed order among fractional coordinates. Every
coordinate error is at most one. The one-step error in normalized counts
has $\ell^1$ norm at most
$e_n=d(n+1)^{dm}\kappa^{-k}$, with $ne_n=o(1)$.
Every past table of a compatible message can be reconstructed from
the common prefix.

On $y\in Y_*$ update $z_x'=z_x[1+\gamma(1-\kappa\ind_{\{y\in S_x\}})]$.
Since $\kappa\lambda_y(P)=1$,
\[
 |s'+Z_b'-s-Z_b|\le e_n .
\]
Thus $s+Z_b\le(1+\eta/2)s_0$ for large $n$. Taking $\gamma\kappa<1/2$
and $\gamma(1+\eta)M<a/2$ makes the proportions legitimate by induction
and gives $\norm{P_j-P}_1\le2\gamma(1+\eta)M/a$. On the first jump $z$
the new size is at most
$(1+\eta/2)s_0\kappa\lambda_z(P)+\kappa\gamma(1+\eta)M+e_n$.
Then allocate the entire remaining batch by $U^0\in\Pi$ at every step.
Each further increase is at most $d\kappa^{-k}$. This proves the jump
claim for small enough $\gamma$.

Consider an ordinary segment with the batch still present. Then
$s_0\ge a$, since a smaller batch would have been transferred immediately.
Each account started at least at $\eta a/(4d)$ and ends at most at
$(1+\eta)M$. Taking logs
in the account update and using $\log(1+v)\ge v-2v^2$ for $|v|\le1/2$
gives, for each $x$,
\[
 1-\kappa\Theta(S_x)\le 2\gamma\kappa^2+
 \frac{\log(4d(1+\eta)M/(\eta a))}{\gamma N}.
\]
By compactness the distance to $\Q$ is arbitrarily small if we first
choose $\gamma$ small and then $n$ large. This statement holds for a
fixed realized output string without a probabilistic assumption on it.

For that string freeze the realized $P_j$ and put
$A_{j,x}=\kappa P_j(x)\ind_{\{y_j\in S_x\}}$, $F_j=\sum_x A_{j,x}$.
Ignoring additive rounding, each old table moves to the table enlarged
by $(x,y_j)$ with coefficient $A_{j,x}$. The positive linear map has
$\ell^1$ norm $F_j$. Since $|s'-F_js|\le e_n$ and $s,s'\ge a$,
$F_j\le(s'/s)(1+e_n/a)$. Any consecutive product is at most
$(1+\eta)M\exp(ne_n/a)/a$ by telescoping. All additive errors together
therefore contribute $o(1)$ at the end.

The unrounded result is $s_0\prod_jF_j$ times the type law of independent
draws with probabilities $A_{j,x}/F_j$. Here $F_j=1+O(\gamma)$ uniformly.
A variance bound on each cell and a union bound leave only $o(1)$ size
outside
\[
 \max_{x,y}\left|\zeta_{xy}-\kappa P_x\Theta_y\ind_{\{y\in S_x\}}\right|
 \le O(\gamma)+N^{-1/4}.
\]
Transfer those exceptions to protection. The table with $\Theta$ replaced
by $Q^\circ$ has input law $P$ and conditional divergence $d(P,Q^\circ)$.
Uniform continuity now proves the desired estimate. The transfer bound
holds also when the last update sends an entire small batch to protection.
\end{proof}

\section{Choosing the input before the output law is known}\label{sec:information}

A feasible tree contains a different answer to each $Q'\in\mathcal N$.
At a segment boundary the code knows only past outputs. We give a rule
that keeps several continuations alive and controls their aggregate cost
deficit. The number of continuations depends on the test alone.

Maintain a convex mixture of test nodes at depth $j$, allowing empty
nodes. Apply the exit rule first. Each remaining label $i$ has mass $w_i$
including its node weight, planned cost $c_i$, and a second account $g_i$,
initially zero. Thus $\sum_i w_i\le S$. Write $p_{iv}(Q')$ for the
conditional fractions in~\eqref{eq:assign} and $U_{iv}(Q')$ for their
input proportions. Null fractions can use any member of $\Ps$. Put
\ifcompact
\[
\begin{gathered}
 P_i(Q')=\sum_v p_{iv}(Q')U_{iv}(Q'),\\
 a_i(Q')=\sum_v p_{iv}(Q')v,\\
 z_i=(c_i-g_i)_+,\qquad F=\sum_i w_i z_i^2.
\end{gathered}
\]
\else
\[
 P_i(Q')=\sum_v p_{iv}(Q')U_{iv}(Q'),\qquad
 a_i(Q')=\sum_v p_{iv}(Q')v,\quad
 z_i=(c_i-g_i)_+,\qquad F=\sum_i w_i z_i^2.
\]
\fi
Labels with no actual messages may retain their planned weights.

\subsection{One mixture for all labels}
A large deficit $z_i$ makes one unit of additional cost more valuable
to label $i$. Weighting by $w_i z_i$ lets one control the first-order
change of the total squared deficit without imposing a separate
constraint on every label.

\begin{lemma}[A simultaneous choice]\label{lem:mixture}
There is a common probability vector $\gamma$ on $\mathcal N$,
chosen before the segment, whose averages $P_i,a_i$ of $P_i(Q'),a_i(Q')$
satisfy
\begin{equation}\label{eq:approach}
 \sum_i w_i z_i[a_i-d(P_i,Q)]\le4\nu\sum_i w_i z_i
 \qquad\text{for every }Q\in\Q .
\end{equation}
\end{lemma}
\begin{proof}
For each fixed $Q$, a point mass at a nearest net point in the cost
criterion suffices by the $3\nu$ flow error and $\nu$ net error.
For a simultaneous choice, form the vector indexed by $Q'$ of the
left minus right sides for pure choices. Each coordinate is concave
in $Q$. Its image plus the nonpositive orthant is closed, convex and
disjoint from the open positive orthant. A separating normal is
nonnegative and can be normalized to give $\gamma$. This is where
convexity in the \emph{output} law is needed.
\ifshortpaper\else

For clarity, the coordinate at a fixed $Q'$ is
\[
 b_{Q'}(Q)=\sum_i w_i z_i
      [a_i(Q')-d(P_i(Q'),Q)-4\nu].
\]
For every $Q$ at least one coordinate is nonpositive. This suffices
for separation from the open positive orthant, even if no single
coordinate works on all of $\Q$. Adding the nonpositive orthant
forces a separating normal to have nonnegative entries. Its value
on the open positive orthant has infimum zero. After normalization,
$\sum_{Q'}\gamma_{Q'}b_{Q'}(Q)\le0$ simultaneously for every $Q$.
Affinity in $P_i$ then gives precisely~\eqref{eq:approach}.
\fi
\end{proof}

The input target actually used in \lemref{lem:integer} is
$\bar P_i=(1-\theta)P_i+\theta U^0$. The small change in divergence
will be charged separately. For an ordinary segment, keep the ordinary
successor at every $Q'$ with mixture weight multiplied by $\gamma_{Q'}$.
Split each old label by its $p_{iv}(Q')$ and assign
\[
 c'=c_i+hv,\qquad g'=g_i+h d(P_i,Q^\circ).
\]
The same $Q^\circ$ works for all batches because the observed output
type is common. The inequality
$(x+y)_+^2\le x_+^2+2x_+y+y^2$ and~\eqref{eq:approach} give,
before exits,
\begin{equation}\label{eq:Fordinary}
 F'\le F+8C_{\mathrm{crit}}Sh\nu+C_{\mathrm{crit}}^2Sh^2 .
\end{equation}
\ifshortpaper\else
Here the mixed term involves the deficit at the \emph{start}
of the segment. Write $d_i=d(P_i,Q^\circ)$ and
$\sigma_{ivQ'}=w_i\gamma_{Q'}p_{iv}(Q')$. Then
\begin{align*}
 F'&=\sum_{i,v,Q'}\sigma_{ivQ'}
           [c_i-g_i+h(v-d_i)]_+^2\\
 &\le F+2h\sum_i w_i z_i(a_i-d_i)
       +h^2\sum_{i,v,Q'}\sigma_{ivQ'}(v-d_i)^2\\
 &\le F+8\nu h\sum_i w_i z_i+C_{\mathrm{crit}}^2 h^2\sum_iw_i .
\end{align*}
Now $0\le z_i\le c_i\le C_{\mathrm{crit}}$ and $\sum_iw_i\le S$.
This estimate allows individual promises to be missed, provided the
total weight of the large misses is small at exit.
\fi

\subsection{A jump can follow an ordinary continuation}
For a first noncore output $z$ in the segment, split each node weight
times $\gamma_{Q'}$ again. Send fraction $(1-\theta)/\lambda$ to its
$z$ successor and fraction $\theta(1-\delta_0)/\lambda$ to its ordinary
successor. These sum to one. Use each successor's planned costs, and set
$g'=g_i+hC_{\mathrm{crit}}$ for both. This credit will be fully deducted in the real
cost calculation. Thus $z'\le z_i$ for each child deficit and $F'\le\kappa F$.
For the set $\mathcal I(i)$ of children of a label, before exits,
\begin{equation}\label{eq:jumpweight}
 \lambda\sum_{j\in\mathcal I(i)}w'_j
 =w_i[(1-\theta)\kappa\lambda_z(P_i)+\theta(1-\delta_0)]
 \ge w_i\kappa\lambda_z(\bar P_i).
\end{equation}
The ordinary successor takes care of messages surviving under the
$U^0$ part of the input. On the ordinary experiment the child masses
sum to $w_i$. A planned path makes at most as many jumps as the observed
path, so continuations exist until the $J$th observed jump.
\ifshortpaper\else

Discarding the ordinary continuation at an observed jump would
generally leave too little capacity. The required mass per unit
of the parent is
\[
 \kappa\lambda_z(\bar P_i)
   =(1-\theta)\kappa\lambda_z(P_i)+
       \theta\kappa\lambda_z(U^0).
\]
The first term is supplied by the jump continuation. The second can
be positive even though $U^0$ has strict slack. It is bounded by the
ordinary allocation's contribution $\theta(1-\delta_0)$, exactly
the extra term in~\eqref{eq:jumpweight}.
\fi

\subsection{Charging exits once}
\begin{lemma}[Total deficit at exit]\label{lem:exitdeficit}
Along any history stopped on or before its $J$th jump, the rule
of \lemref{lem:mixture} gives
\begin{equation}\label{eq:badexit}
 \sum_{\text{exits }i} w_i(c_i-g_i)_+^2
 \le\kappa^J S(8C_{\mathrm{crit}}\nu+C_{\mathrm{crit}}^2h)\le ue^2 .
\end{equation}
In particular the total weight leaving with deficit greater than $e$
is at most $u$.
\end{lemma}
\begin{proof}
Add to $F$ the accumulated squares already removed at exit. An exit
leaves this sum unchanged. Each ordinary step adds at most the
increment in~\eqref{eq:Fordinary}. Each jump multiplies the sum by
at most $\kappa$, since the removed contributions are nonnegative.
There are at most $H$ ordinary steps, $Hh=1$, and the initial deficit
is zero. This gives~\eqref{eq:badexit} by~\eqref{eq:params}. A label
with deficit greater than $e$ contributes more than $w_i e^2$.
\end{proof}
The mixture describes how to
assign disjoint parts of a batch and requires no shared random seed.

\section{Recovering an exact-count code}\label{sec:recovery}

We finish \thmref{thm:critical}. Fix a feasible $b$. If $b\le B_-+e$,
\eqref{eq:listlower} suffices. Otherwise $b\le B_*+4\nu$ by~\eqref{eq:Pupper}.
Use the boundaries $t_j$ and the last $k=\ceil{\sqrt n}$ uses of
\secref{sec:extraction}. Put $\floor{\omega\kappa^n}$ messages in a
reserve and send the rest to the allocation. At each prefix a compatible
message is tracked, in reserve, protected, or working on a list code
after exit. These are separate input rules on disjoint sets of messages.
The public prefix determines all sets and rules, even though the decoder
does not know the true set. Two bounds are needed. The number of
candidates at the start of the suffix must fit on every history. The
probability of missing that set must be small for every message.

\subsection{Fitting the survivors into integer slots}
After $j$ segments, $l$ of which had at least one jump output, put
\[
 D_{j,l}=(1-\omega)(1+u/H)^j\lambda^l\le1+2u<2 .
\]
Keep the actual normalized size of label $i$ at most $D_{j,l}w_i$.
At the root at most two excess messages go directly to protection.
For each label use \lemref{lem:integer} with $M=2S+2$,
$\eta=u/H$, $\chi=e/2$ and target $\bar P_i$.
On an ordinary segment the resulting size fits into
$D_{j+1,l}\sum_{a\in\mathcal I(i)}w'_a$. On a jump segment it is at most
\[
 D_{j,l}(1+u/H)w_i\kappa\lambda_z(\bar P_i)+\tau
 \le D_{j+1,l+1}\sum_{a\in\mathcal I(i)}w'_a+\tau
\]
by~\eqref{eq:jumpweight}. With $q'$ uses left, fill each child's
$\floor{D_{j+1,l'}w'_a\kappa^{q'}}$ places in index order.
Send any excess to protection. All surviving members of a parent have
the same lower bound on their segment cost. Consequently assignment
to children can wait until the end of the segment.

Protected messages are pooled and assigned by rounding $U^0$ at every
use, increasing normalized size by at most $d\kappa^{-k}$ per step.
Each parent spawns at most $2|\mathcal N|(|\mathcal L|+1)$ labels per
segment. The total number of label instances along a path is bounded
independently of $n$. Choose $\tau$ so small that all transfers allowed
by \lemref{lem:integer}, including the reserve, and all additive jump
errors sum to less than $u/2$. Integer slot losses and protection
rounding together are $O((n+1)\kappa^{-k})$ with the test fixed.
All these exceptions therefore use at most $u$ for large $n$.
\ifshortpaper\else

More explicitly, let $N_*$ bound the number of calls to
\lemref{lem:integer} along any one history and $N_{\rm ch}$ the total
number of child capacities rounded on it. The normalized occupancy
reserved for these exceptions is at most
\[
 2\kappa^{-n}+2N_*\tau+(N_{\rm ch}+nd)\kappa^{-k}.
\]
The first term covers the root rounding. The two contributions per
call allow the exceptional set and the additive jump error.
A slot rounded with $q'\ge k$ uses left loses less than $\kappa^{-q'}$.
Once protected, the batch can increase only through its own rounding.
The bounds $N_*,N_{\rm ch}$ depend on the finite test and can be fixed
before choosing $\tau$ and then $n$. There is no sum over all output
histories.
\fi

\subsection{What the cost pays for}
For a message path let $I=\sum_{s<j}(t_{s+1}-t_s)I_W(\zeta_s)/n$,
where $\zeta_s$ is the actual joint type in segment $s$.
An ordinary segment contributes a divergence at least
$d(P_i,Q^\circ)-e/2-\theta L$, by affinity. A jump segment contributes
at least zero and credits $hC_{\mathrm{crit}}$ to $g$. Since $JhC_{\mathrm{crit}}\le e$ and boundary
rounding costs $o(1)$, every tracked member has $I\ge g-2e-o(1)$.
At exit, protect labels with $c-g>e$. By \lemref{lem:exitdeficit} this costs
at most $2u$ in normalized size over all exits along a history. All
other exits, with $q$ uses left, satisfy
\begin{equation}\label{eq:exitcost}
 I+(q/n)B_-\ge b-3e-o(1).
\end{equation}
\ifshortpaper\else
To verify the losses, split the completed segments into ordinary
ones $\mathcal O$ and jump segments $\mathcal J$. Boundary rounding
and the reserved suffix change the total normalized lengths by $o(1)$.
Each member of the label therefore satisfies
\begin{align*}
 g-I
 &\le\sum_{s\in\mathcal O}h(e/2+\theta L)
    +\sum_{s\in\mathcal J}hC_{\mathrm{crit}}+o(1)\\
 &\le e/2+e/10+e+o(1)\le2e+o(1),\\
 I+(q/n)B_-&\ge c+(1-jh)B_--(c-g)-(g-I)-o(1).
\end{align*}
At a normal exit $c-g\le e$. The additional loss in the list estimate
below will be at most $e$ on the full block scale.
\fi

Combine these ordinary exits at each boundary and prefix. There are at
most $C_1\kappa^q$ members, where $C_1=2\kappa S+3$ since the previous
active mass was at most $S$ and the largest multiplier is $\kappa$.
Choose finite $\rho>0$ with $G(\rho)-\rho\Rs\ge B_--e$, and a fixed
integer $K_0\ge\max(2,\rho)$. Use \lemref{lem:list} for $q-k$ uses.
For every member the conditional miss probability is at most
\ifcompact
\begin{equation}\label{eq:exitlist}
\begin{gathered}
 \min\{1,2(2C_1\kappa^q)^\rho\exp[-(q-k)G(\rho)]\}\\
 \le \exp[-q(B_--e)+o(n)] .
\end{gathered}
\end{equation}
\else
\begin{equation}\label{eq:exitlist}
 \min\{1,2(2C_1\kappa^q)^\rho\exp[-(q-k)G(\rho)]\}
 \le \exp[-q(B_--e)+o(n)] .
\end{equation}
\fi
For $q=k$ use the trivial bound one. The extra positions in the proof
of \lemref{lem:list} are local to the list construction. Every original
message has been retained. At most $H+1$ lists need to be resolved.

\subsection{Why the last code always fits}
\begin{lemma}[Capacity of the common suffix]\label{lem:suffix}
For all sufficiently large $n$, on every prefix of length $n-k$,
the union of the protected messages and the exit lists has at most
$A_k$ elements.
\end{lemma}
\begin{proof}
Use \lemref{lem:integer} also on the reserve with a fixed
$P^*\in\Ps$ attaining $\min_Q d(P^*,Q)=B_*$. Without a jump, its
unprotected survivors have $I\ge B_*-e/2-o(1)\ge b-2e-o(1)$.
We may count all their paths as errors. At the first jump segment
transfer the reserve survivors to protection, using at most
$2\kappa\omega+\tau$, with $\tau$ already included above.

After the $J$th observed jump, process the exits and then protect all
remaining tracked messages. Their size is at most $2S\lambda^J\le a_0/4$.
If the end is reached with fewer jumps, every remaining planned node
satisfies the $a_+$ test. Protect all its remaining messages. Including
all exceptions, the required size is bounded respectively by
\[
 \begin{cases}
 (1-\omega)(1+2u)a_++3u,&l=0,\\
 (1-\omega)(1+2u)\lambda a_++2\kappa\omega+3u,&1\le l<J,\\
 a_0/4+2\kappa\omega+3u,&l=J .
 \end{cases}
\]
The first two are at most $\alpha-\omega\alpha+6u$ and
$\alpha-\ell\alpha+2\kappa\omega+6u$. All three are strictly below
$\alpha$ by the parameter choices. Without the reserve the first
case would lack its strict margin.
\ifshortpaper\else
In the first case the slack is at least $\omega\alpha-6u>0$,
using $100u<\omega a_0$. In the second it is at least
$\ell\alpha-2\kappa\omega-6u>0$, since $100\kappa\omega<\ell a_0$.
In the third, $a_0/4+2\kappa\omega+3u<a_0$.
All margins are fixed before the last blocklength limit.
\fi For large $n$ we can even add
$(H+1)K_0/\kappa^k$ and stay below $\alpha$. Thus the union of
protected messages and all lists has at most $A_k$ members, by
$A_k/\kappa^k\ge\alpha$.
\end{proof}
Both parties can enumerate the union in \lemref{lem:suffix}. Use
a zero-error code for the position of
the true message in the union, and arbitrary inputs if absent.

\subsection{A bound for each message}
Fix a message, an exit boundary and the preceding joint types. In each
segment run the same causal rule under the empirical conditional rows
$\zeta_{xy}/\zeta_{x\cdot}$, filling empty rows arbitrarily. On every
prefix with these types the real likelihood divided by the auxiliary
likelihood equals $\exp(-nI)$. Hence even a subset selected by the
exit rule has real probability at most $\exp(-nI)$. There are at most
$(H+1)(n+1)^{Hdm}=\exp(o(n))$ boundary and type choices. Multiplying
by~\eqref{eq:exitlist} and using~\eqref{eq:exitcost} gives an error
bound $\exp[-n(b-4e-o(1))]$ uniformly in the message. The same type
bound handles the no-jump reserve. Protected messages incur no error.
Taking $b=P_e$ proves the left side of~\eqref{eq:sandwich}. Since
$e$ is arbitrary and $\Em\le\Ea$, the two limits exist and coincide.
\hfill$\square$

\section{A record game for positive channels}\label{sec:game}

We now turn to the other side of the classification. Until
\secref{sec:smoothing}, assume $W_x(y)>0$ everywhere. Suppose
$M_n\to\infty$ and $R_n=n^{-1}\log M_n\to R\ge0$.
At a common prefix let $X_i$ be its log likelihood under message $i$,
divided by $n$. Maximum likelihood removes one largest term from the
error sum. With $l_i(a,y)=\log W_{a_i}(y)$ this gives the exact recursion
\begin{align}
 g_n(X)&=n^{-1}\log\left(\sum_i e^{nX_i}-\max_i e^{nX_i}\right),\notag\\
 T_n U(X)&=\min_{a\in\X^{M_n}}n^{-1}\log
       \sum_y\exp\{nU(X+l(a,y)/n)\},\label{eq:finite}\\
 U_n&=(T_n^n g_n)(0)=R_n-\Ea(M_n).\notag
\end{align}
Indeed each child can optimize its own continuation. The initial
normalizing factor $1/M_n$ accounts for $R_n$. Our aim is to replace
the exponentially many coordinates by boundedly many records for a
prescribed accuracy. A lone exceptional score and a collection of
moderate scores affect the tail differently. The game keeps individual
scores for the first possibility and a score together with a count
for the second. Its response variable $b$ measures how much log count
a group gives up to follow a better-scoring subcollection.

\subsection{State and order of play}
A group $(x,r')$ stores a score and a nonnegative log count, both on the
scale of $n$. A group with $r'=0$ can still describe a diverging
subexponential count. A singleton $(x)$ stores the score of one distinct
competitor. Throughout, a table contains at most $K$ records and at
least one group. Initially it is the group $(0,R)$. The game takes
$D$ steps of size $h=1/D$, accumulating rewards starting from zero.
\begin{enumerate}
\item The maximizer reorganizes the table. Records may be discarded.
Each singleton may be kept once. Each group may supply copies of itself
and new singletons at its score.
\item The minimizer assigns a pure input to each singleton and an input
law $\pi$ to each group independently.
\item The maximizer chooses one common output law $Q$ and earns $hH(Q)$,
where $H(Q)=-\sum_yQ_y\log Q_y$. A singleton assigned row $a$ moves to
$x+h\sum_yQ_y\log W_a(y)$. A group may have several successors, each
given by
\[
 (x+hF(\pi,Q,b),r'-hb),\qquad 0\le b\le\min(L,r'/h).
\]
Records may be omitted, but no singleton is copied. The size and group
requirements hold after reorganization and after updating.
\end{enumerate}
At the end add
\begin{equation}\label{eq:terminalgame}
 g(Y)=\max\{\max_{\text{groups}}(x+r'),\
                     \text{second largest singleton score}\},
\end{equation}
omitting the second term if fewer than two singletons remain.
One leading singleton can be decoded correctly. A group represents a
tail which persists after removing a single message. Denote the value
under the stated order of play by $V_{K,D}(R)$.

\subsection{The cost of reducing a group}
For $1\le q<\infty$ put
\ifcompact
\begin{align}
 \ell_{\pi,q}(y)&=q\log\sum_a\pi_a W_a(y)^{1/q},\notag\\
 \ell_{\pi,\infty}(y)&=\sum_a\pi_a\log W_a(y),\notag\\
 f_{\pi,Q}(q)&=\sum_y Q_y\ell_{\pi,q}(y),\notag\\
 F(\pi,Q,b)&=\min\{0,\inf_{q\ge1}(f_{\pi,Q}(q)+qb)\}.
 \label{eq:F}
\end{align}
\else
\begin{align}
 \ell_{\pi,q}(y)&=q\log\sum_a\pi_a W_a(y)^{1/q},&
 \ell_{\pi,\infty}(y)&=\sum_a\pi_a\log W_a(y),\notag\\
 f_{\pi,Q}(q)&=\sum_y Q_y\ell_{\pi,q}(y),&
 F(\pi,Q,b)&=\min\{0,\inf_{q\ge1}(f_{\pi,Q}(q)+qb)\}.
 \label{eq:F}
\end{align}
\fi
The variable $q$ prices a decrease in log count. Write $f=f_{\pi,Q}$.
With $Z_y(t)=\log\sum_a\pi_a W_a(y)^t$, the derivatives of $Z_y$ are
a tilted mean and variance of $\log W_a(y)$, respectively in $[-L,0]$
and $[0,L^2]$. Thus
\ifcompact
\[
\begin{gathered}
 \ell'_{\pi,q}=Z_y(1/q)-Z_y'(1/q)/q,\\
 \ell''_{\pi,q}=Z_y''(1/q)/q^3,\quad -L\le q\ell'_{\pi,q}\le0 .
\end{gathered}
\]
\else
\[
 \ell'_{\pi,q}=Z_y(1/q)-Z_y'(1/q)/q,\quad
 \ell''_{\pi,q}=Z_y''(1/q)/q^3,\quad -L\le q\ell'_{\pi,q}\le0 .
\]
\fi
In particular $0\le f(q)-f(\infty)\le L^2/(2q)$ and
$|\ell_{\pi,q}-\ell_{\pi,q'}|\le L|\log(q/q')|$ for finite prices.
These estimates hold for all positive prices. The function $F$ takes
values in $[-L,0]$, is concave jointly in $(Q,b)$, is nondecreasing in
$b$, and equals $f(\infty)$ at $b=0$. Moreover
\begin{equation}\label{eq:price}
 \max_{0\le b\le L}\{F(\pi,Q,b)-qb\}=f(q).
\end{equation}
Indeed $b_q=-f'(q)\in[0,L/q]$ supports the convex function $f$, and
$f(q)+qb_q=\sum_yQ_y Z_y'(1/q)\le0$, so truncating at zero preserves
equality. Use the right derivative at one, and only $b=0$ at infinity.
Restricting the infimum to $q\le T$ raises $F$ by at most $L^2/(2T)$,
by replacing larger prices by $T$. This proves continuity. For a fixed
number of steps, parameterize $b$ as a fraction of $\min(L,r'/h)$.
There are finitely many table operations and all other choices are compact.
Backward induction gives attained extrema and continuity for fixed record
types and strictly positive step lengths.

\begin{theorem}[Positive-channel formula]\label{thm:positive}
Let $W$ be a strictly positive finite channel. If $M_n\to\infty$
and $n^{-1}\log M_n\to R\ge0$, both optimal exponents converge to
\ifcompact
\begin{equation}\label{eq:recordvalue}
\begin{gathered}
 \Eg(W,R)=R-\sup_{K\ge1}v_K(R),\\
 v_K(R)=\lim_{D\to\infty}V_{K,D}(R)\\
 =\inf_{D\ge1}\{V_{K,D}(R)+L/D\}.
\end{gathered}
\end{equation}
\else
\begin{equation}\label{eq:recordvalue}
 \Eg(W,R)=R-\sup_{K\ge1}v_K(R),\qquad
 v_K(R)=\lim_{D\to\infty}V_{K,D}(R)
       =\inf_{D\ge1}\{V_{K,D}(R)+L/D\}.
\end{equation}
\fi
The $v_K$ are nondecreasing. For $0<\eta\le1/16$ set
\begin{gather}
 C_{\mathrm{rec}}=2+L+R+d+m,\quad \mu=\eta^4/64,\quad\beta=\mu\eta^2/16,\notag\\
 J=\ceil{(1+L)/\mu},\qquad K_0=1+J+\ceil{4C_{\mathrm{rec}}/\beta}.\label{eq:recordpars}
\end{gather}
Then
\ifcompact
\begin{align}
 \Eg(W,R)&\ge R-V_{K,D}(R)-L/D-100C_{\mathrm{rec}}^2\eta\label{eq:lowergame}\\
 &\hspace{22mm}\text{for }K\ge K_0,\notag\\
 \Eg(W,R)&\le R-V_{K,D}(R)+100C_{\mathrm{rec}}^2\eta\label{eq:uppergame}\\
 &\hspace{7mm}\text{for }D\ge64C_{\mathrm{rec}}^2\eta^{-6}\log(2KD).\notag
\end{align}
\else
\begin{align}
 \Eg(W,R)&\ge R-V_{K,D}(R)-L/D-100C_{\mathrm{rec}}^2\eta &&(K\ge K_0),\label{eq:lowergame}\\
 \Eg(W,R)&\le R-V_{K,D}(R)+100C_{\mathrm{rec}}^2\eta
 &&(D\ge64C_{\mathrm{rec}}^2\eta^{-6}\log(2KD)).\label{eq:uppergame}
\end{align}
\fi
\end{theorem}

\subsection{Refinement costs at most one extraction}
For a partition $\mathcal P$ of $[0,1]$ into positive lengths, use
its step lengths in the same rules and denote the value by $V(\mathcal P)$.
If $\mathcal P'$ refines it, then
\begin{equation}\label{eq:refine}
 V(\mathcal P')\le V(\mathcal P)+L|\mathcal P|,
\end{equation}
where $|\mathcal P|$ is the mesh. Simulate a coarse minimizing strategy.
At a coarse boundary, match records just after the first fine
reorganization by one coarse reorganization. Fine group scores and
counts are bounded above by their partners. A fine singleton may exceed
its partner by at most $L|\mathcal P|$.

Repeat the coarse assignment on every group descendant that remains
a group, and on every old singleton. Use arbitrary inputs for singletons
newly extracted inside this interval. At its end take the coarse output
law $Q=\sum_j h_j Q_j/h$ for interval length $h=\sum_jh_j$.
Concavity gives at least the fine entropy reward. For each final group
trace its ancestors and take $b=\sum_j h_j b_j/h$. This is feasible
and $\sum_j h_jF(\pi,Q_j,b_j)\le hF(\pi,Q,b)$. An old singleton has
identical increments on both sides. For a newly extracted singleton
keep a coarse group, using the ancestral $b_j$ up to extraction and
zero thereafter. The extraction can be made at the next reorganization.
Its score loss is at most $Lh$ because the fine score can only decrease
and the coarse move after extraction costs at most $Lh$.

Each fine final record consumes only one coarse slot. A singleton
ancestor has at most one descendant. At least one group persists.
At the terminal boundary an unextracted partner contributes at least
its score through $x+r'$. An ancestral line becomes a singleton at most
once, so losses do not accumulate. This proves~\eqref{eq:refine} using
only completed fine intervals to choose coarse successors. Grouping
$n$ equal steps at indices $\floor{jn/D}$ and using continuity now gives
$\limsup_n V_{K,n}\le V_{K,D}+L/D$. Taking the infimum over $D$ proves
the time limit in~\eqref{eq:recordvalue}. More records only enlarge
the maximizing choices.

\subsection{Two tools for comparing the recursions}\label{sec:prices}
Write $P=1/\eta$, $\sigma=\eta^2$, $t_0=\sigma(1-1/P)$ and put
\[
 \psi(t)=\begin{cases}
 t,&t\le0,\\
 -\sigma\log(1-t/\sigma),&0\le t\le t_0,\\
 \sigma\log P+P(t-t_0),&t\ge t_0 .
 \end{cases}
\]
Then $q(t)=\psi'(t)\in[1,P]$ is Lipschitz with constant $P^2/\sigma$,
$\psi(t)\ge\max(t,Pt-P\sigma)$, and
\begin{equation}\label{eq:pricechange}
 |\log q(u)-\log q(v)|\le|\psi(u)-\psi(v)|/\sigma\le P|u-v|/\sigma .
\end{equation}
Indeed $\log q$ is $\psi/\sigma$ clipped to $[0,\log P]$.

For positions of weights $\lambda_j\ge0$ summing to one and prices
$q_j\in[1,\infty]$, define
\begin{equation}\label{eq:Hstar}
 H_*=\min_{\pi_j}\log\sum_y
          \exp\left(\sum_j\lambda_j\ell_{\pi_j,q_j}(y)\right).
\end{equation}
Price-one positions admit pure minimizing rows. Holding other choices
fixed, the sum inside the logarithm is concave in that input law.
For fixed inputs the log sum equals the maximum over $Q$ of
$H(Q)+\sum_j\lambda_j f_{\pi_j,Q}(q_j)$, by nonnegativity of divergence
to the normalized exponential. This identity will be used in both
directions with the order of moves unchanged.

\section{From records to a real encoder}\label{sec:achieve}

Fix the parameters of~\eqref{eq:recordpars} and $K\ge K_0$. Here $D=n$
and $h=1/n$. We prove
\begin{equation}\label{eq:CV}
 \limsup_n[U_n-V_{K,n}(R)]\le100C_{\mathrm{rec}}^2\eta .
\end{equation}
The comparison is between arbitrary reachable states at the same time.
They need not arise from a common output sequence.

\subsection{A matching with a controlled number of positions}
Partition the real indices into individuals $I$ and at most $J$ nonempty
groups. Match each individual to a distinct existing singleton on the
game side or a newly extracted singleton from any group. Match each
real group $G$ to any game group $(y_G,r_G)$, allowing reuse. Temporarily
place no bound on extractions. For a probability vector $p$ on messages,
let $s_i=-h\log p_i$, $\lambda_G=p(G)$, and set
\[
 f_i(s)=\begin{cases}
 -y_i-6\eta,&i\in I\text{ matched to score }y_i,\\
 \psi(s-r_G)-y_G,&i\in G,\ r_G\ge\sigma,\\
 Ps-3\eta-y_G,&i\in G,\ r_G<\sigma.
 \end{cases}
\]
Call the latter two types large and small, respectively, referring to
the matched log count. With $\omega$ the largest within-group spread
of $X$ (zero if no groups), define
\begin{align}
 B_{\mathcal A}(p)&=\sum_i p_i[X_i+f_i(s_i)]
           -\mu\sum_G\lambda_G^2-\mu\sum_i p_i^2,\notag\\
 \Phi(X,Y)&=\min_{\mathcal A}
       \left\{\eta\omega+\beta|I|+\max_p B_{\mathcal A}(p)\right\}.
 \label{eq:Phi}
\end{align}
Products at zero use continuous extension. The outer choices are finite.
\ifshortpaper\else

The order of the two optimizations in~\eqref{eq:Phi} has a purpose.
The matching must work for every reweighting of the real messages,
including the one induced by the next output. The spread charge
controls variation within a group, and the individual charge limits
how many positions must be extracted. The two negative squares will
absorb changes in group masses and individual masses separately.
No part of this matching is an extra observation made by the encoder.
\fi
For group coordinates $D_i(u)=u f_i(-h\log u)$,
\begin{equation}\label{eq:Dderiv}
 D_i'=f_i-hf_i',\qquad -uD_i''/h=f_i'-hf_i''\ge1/2
\end{equation}
for large $n$, using $f_i''\le P^2/\sigma$ on smooth pieces.
First derivatives match at the breakpoints. The maximum is unique by
the quadratic penalty and positive on grouped coordinates by the
infinite derivative at zero.

At the root use a single group. By concavity the inner maximum is
attained at uniform $p$, so $\Phi\le o(1)$ from $\psi(R_n-R)$ or
$PR_n-3\eta$. At the end remove the index matched to a highest existing
singleton, or an arbitrary index if the chosen highest singleton is
unmatched or none exists. Remaining individuals have partner score at
most $g(Y)$. For grouped indices $f_i(s)\ge s-g(Y)-3\eta$.
Use weights proportional to $e^{nX_i}$ on the remaining indices.
For individual coordinates the missing entropy is at most
$h\log(\max(1,|I|))+h$ by the entropy bound for a subprobability,
which is absorbed by $\beta|I|$ for large $n$ when $I$ is nonempty.
Removing a largest term minimizes the tail. Thus
\begin{equation}\label{eq:Phiend}
 g_n(X)-g(Y)\le\Phi(X,Y)+6\eta+2\mu.
\end{equation}
\ifshortpaper\else
For the entropy step, let $\mathcal R$ be the retained set and
$p_i=e^{nX_i}/\sum_{k\in\mathcal R}e^{nX_k}$ on $\mathcal R$. With $u=p(I)$ the
contribution omitted from the individual positions is bounded by
\[
 \sum_{i\in I}p_i s_i
 \le h u\log(|I|/u)
 \le h\log |I|+h/e \qquad (u>0),
\]
where $e$ here is the base of natural logarithms. When $u=0$ the
contribution is zero. The normalized log sum on $\mathcal R$ equals
$\sum_i p_i(X_i+s_i)$, so the entropy bound and the two penalties give
\begin{align*}
 g_n(X)-g(Y)
 &\le \sum_i p_i(X_i+s_i)-g(Y)\\
 &\le B_{\mathcal A}(p)+6\eta+2\mu+\beta|I|.
\end{align*}
This holds for each matching, even when the removed index was not
the most likely real message. Maximizing in $p$ and adding the
nonnegative spread charge permit minimization over matchings.
\fi

In a backward comparison we need only states with $\Phi<2C_{\mathrm{rec}}$.
Otherwise the real remaining value is at most $R_n$ and the game
value at least $-L$. On reachable states $X_i\ge-L$, every partner
score is nonpositive and $r_G\le R$. Since $\psi(-r_G)=-r_G$,
testing a point mass in any of the three cases gives
$\max_p B_{\mathcal A}\ge-L-R-6\eta-2\mu$, whence $|I|\le4C_{\mathrm{rec}}/\beta$.
The game can realize the optimal matching, keeping one group per matched
group and one extra if needed. This uses at most $K_0$ positions.

\subsection{Three properties of an optimal matching}
\begin{lemma}[Spread and individual weights]\label{lem:weights}
For large $n$ an optimal matching has $\omega\le\eta^3/4$.
In each large group all prices are within a factor $e^\eta$ of their
minimum $q_G$. If $q_G>1$ then $p_i\le e^{-n\sigma}$ there.
In every small group $p_i<\eta$.
\end{lemma}
\begin{proof}
\emph{Spread.} Keep the individuals fixed and bin the
other scores in intervals of width $\mu$. In each bin use the partner
of the largest intersection with an old group. There are at most $J$
bins. For any new trial probability redistribute each bin mass $u$
uniformly over this intersection of size $m'\ge m_b/J$ for bin size $m_b$.
Concavity bounds the new $f$ contribution by
$u f(\log(m_b/u)/n)$, and the redistributed old contribution is
$u f(\log(m'/u)/n)$. The difference is at most $uPh\log J$.
The score loss is at most $\mu$ in total and the penalties cost at most
$2\mu$. Optimality yields $\eta(\omega-\mu)\le3\mu+Ph\log J\le4\mu$,
as asserted.

\emph{Large groups.} In a large group, stationarity and~\eqref{eq:Dderiv} give
\[
 |\psi(s_i-r_G)-\psi(s_j-r_G)|
 \le\omega+Ph+2\mu\le\eta\sigma .
\]
With $q_G=\min_{i\in G}\psi'(s_i-r_G)$ the derivatives thus lie between
$q_G$ and $e^\eta q_G$ by~\eqref{eq:pricechange}. If $q_G>1$ every
$p_i\le e^{-n\sigma}$.
\ifshortpaper\else
To make the cancellation explicit, the first variation along
$\delta_i-\delta_j$ vanishes for $i,j$ in the same group because
both coordinates are positive. Writing $q_i=\psi'(s_i-r_G)$,
the two stationarity equations have difference
\[
 \psi(s_i-r_G)-\psi(s_j-r_G)
  =X_j-X_i+h(q_i-q_j)+2\mu(p_i-p_j).
\]
The common partner score and the group penalty cancel. This is why
a bound on the spread of the real scores controls the ratio of
prices, even if the individual probabilities have very different sizes.
\fi

\emph{Small groups.} Suppose instead that $p_i\ge\eta$ in such a group. Match
that index individually to an extraction from its partner. Spread
does not increase. At any trial $v$ the total increase is bounded by
$\beta+(2\mu-3\eta)v_i$. The old objective at $v$ is below its maximum
by at least $\mu(v_i-p_i)^2$ by concavity and the negative squares.
For $v_i\ge\eta/2$ the first bound is strictly negative, and otherwise
$\beta-\mu\eta^2/4<0$ bounds the net change relative to the maximum.
This contradicts optimality. The temporary freedom to extract arbitrarily
many singletons in~\eqref{eq:Phi} is useful here.
\end{proof}

\subsection{A uniform one-step estimate}
Write $hl_i$ for the actual score moves. After the prescribed
reorganization, take any game assignment and output law $Q$. For an
individual set $B_i=\sum_y Q_y\log W_{a_i}(y)$ using its game row.
For a small group use $b=0$, $B_G=f_{\pi_G,Q}(\infty)$.
For a large group choose $b=b_{q_G}$ in~\eqref{eq:price}, feasible since
$hb\le hL\le\sigma$. Then $B_G=F-q_G b=f_{\pi_G,Q}(q_G)$.
Write $B_i=B_G$ on groups. Continue the old matching. When the updated
$r'<\sigma$ crosses the cutoff, keep the large-group expression as an
upper bound, since $Ps-3\eta\le\psi(s-r')$.

Use a superscript $+$ for the resulting updated functions. Write
$d_i(z,p_i)=D_i^+(p_i)+(D_i^+)'(p_i)(z-p_i)-D_i^+(z)$, zero for
individuals. For any new trial vector $v$, $\lambda'_G=v(G)$,
the change of the inner objective from its old maximum is at most
\ifcompact
\begin{align}
 &\sum_i\{hv_i(l_i-B_i)-d_i(v_i,p_i)\}\notag\\
 &\quad-\mu\sum_G(\lambda'_G-\lambda_G)^2-\mu\sum_i(v_i-p_i)^2\notag\\
 &\quad+2L\eta h+O_{\eta,L}(h^2).\label{eq:variation}
\end{align}
\else
\begin{align}
 &\sum_i\{hv_i(l_i-B_i)-d_i(v_i,p_i)\}
   -\mu\sum_G(\lambda'_G-\lambda_G)^2-\mu\sum_i(v_i-p_i)^2\notag\\
 &\hspace{35mm}{}+2L\eta h+O_{\eta,L}(h^2).\label{eq:variation}
\end{align}
\fi
Indeed expand the updated functions at $p$, use the old first-order
inequality, and retain the exact quadratic remainders. For large groups
the change of $f_i$ at $s_i$ is
$-hB_G+hb(\psi'(s_i-r_G)-q_G)+O_{\eta,L}(h^2)$.
The middle term is at most $(e^\eta-1)Lh$, since $q_Gb\le L$.
The change of $hf_i'$ is at most $P^2Lh^2/\sigma$, multiplied by
$|v_i-p_i|$ whose sum is at most two. Other changes are linear.
\ifshortpaper\else

For details, denote the inner objective by $B$ and its updated version,
with the cutoff upper bound, by $B^+$. For $v$ in the simplex,
$\nabla B(p)\cdot(v-p)\le0$ with one-sided derivatives on zero
individual coordinates. Holding the old matching fixed, write
$\delta f_i=f_i^+(s_i)-f_i(s_i)$ and similarly $\delta f_i'$.
For an individual these mean a constant displacement and zero derivative
change, including at $p_i=0$. The contribution of coordinate $i$ from
the two tangents, after removing the old first variation, is exactly
\[
 h v_i l_i + p_i\delta f_i+
   (\delta f_i-h\delta f_i')(v_i-p_i)-d_i(v_i,p_i).
\]
The two terms containing $\delta f_i$ combine to $v_i\delta f_i$.
Expanding the negative squares gives the exact remaining terms
$-\mu\sum_G(\lambda'_G-\lambda_G)^2-\mu\sum_i(v_i-p_i)^2$.
The linear estimate thus holds uniformly in the new trial vector,
as required to take the new maximum.
\fi

Set $\widehat q_G=q_G-\eta$ on large groups and $P$ on small ones.
Define
\[
 A_G=\widehat q_G\log\sum_{i\in G}(p_i/\lambda_G)e^{l_i/\widehat q_G}.
\]
\begin{lemma}[A group log mean]\label{lem:logmean}
For every trial vector $v$, each group satisfies
\begin{equation}\label{eq:localentropy}
 \sum_{i\in G}\{hv_i l_i-d_i(v_i,p_i)\}\le h\lambda'_G A_G.
\end{equation}
\end{lemma}
\begin{proof}
For $a=l_i-A_G$ maximize $hza-d_i(z,p_i)$ on $[0,1]$.
By integrating~\eqref{eq:Dderiv}, its maximizer satisfies
$|\log(z/p_i)|\le2|a|\le2L$, also at the upper endpoint.
Along the intervening interval $s$ moves by at most $2Lh$ and $r_G$
by at most $Lh$. The updated curvature in~\eqref{eq:Dderiv} is therefore
at least $q_G-(P^2/\sigma)(3L+1)h\ge\widehat q_G$ for large groups,
and equals $P$ for small ones. Integration gives a lower bound
$h\widehat q_G(z\log(z/p_i)-z+p_i)$ on $d_i$ at the maximizer.
The supremum is thus at most $h\widehat q_G p_i(e^{a/\widehat q_G}-1)$.
Summing cancels the exponential terms against the constants, proving
\eqref{eq:localentropy}.
\end{proof}
\ifshortpaper\else

The cancellation in \lemref{lem:logmean} can also be read directly
from the definition of the log mean. At each positive group mass,
\[
 \sum_{i\in G}p_i\left(e^{(l_i-A_G)/\widehat q_G}-1\right)
 =e^{-A_G/\widehat q_G}\sum_{i\in G}p_i e^{l_i/\widehat q_G}
    -\lambda_G=0 .
\]
The curvature bound was needed only up to the maximizing scalar
coordinate. Extending that stronger bound to the whole simplex
would require control of prices far from the old optimizer.
\fi

Apply \lemref{lem:logmean} to~\eqref{eq:variation}.
Use $hL|t|-\mu t^2\le h^2L^2/(4\mu)$ at the at most $K_0$ positions
to restore the old group masses and individual weights in~\eqref{eq:variation}.
Spread costs at most $\eta hL$ more. With
$A=\sum_{i\in I}p_i l_i+\sum_G\lambda_G A_G$ and $B'=\sum_i p_i B_i$,
\begin{equation}\label{eq:Phiupdate}
 \Phi(X+hl,Y')-\Phi(X,Y)\le h(A-B')+3\eta Lh+O_{\eta,C_{\mathrm{rec}}}(h^2).
\end{equation}

\subsection{Rounding the real input}
We now use the two weight bounds from \lemref{lem:weights}.
Minimize~\eqref{eq:Hstar} with prices one on individuals, $q_G$ on large
groups, infinity on small groups. At price one use the selected pure
row for each individual and also for \emph{every member} of a large
group with $q_G=1$. In such a group $l_i$ is constant across members,
so $A_G$ equals that constant at any positive price. No small-atom
bound is needed. When $q_G>1$, cut cumulative $p_i$ masses at the
target proportions, assigning whole indices consistently at cuts.
The error per row in unnormalized mass is at most $2e^{-n\sigma}$.
The log power mean for prices in $[1/2,P]$ is $2Pe^{2L}$-Lipschitz
in input $\ell^1$ distance. After weighting by group masses the total
rounding error is $o(1)$. Changing price to $\widehat q_G$ costs at most
$2L\eta$ by the log-price bound.

For small groups the target at infinity depends only on their pooled
row masses $\sum_G\lambda_G\pi_G$. Round \emph{once} across these
groups. Since $p_i<\eta$, each row loses at most $2\eta$ in absolute
mass, at total log cost at most $2dL\eta$. In each actual group the
price-$P$ log mean exceeds the linear log average by at most $L^2/(2P)$.
Thus a single real assignment gives
$\log\sum_y\exp A(y)\le H_*+5C_{\mathrm{rec}}^2\eta+o(1)$.
For every game assignment the maximizer can choose $Q$ with
$H(Q)+B'\ge H_*$ by~\eqref{eq:Hstar}, and take the successors above.

If the next value difference is bounded by $c+\Phi$, insert
\eqref{eq:Phiupdate} and sum over real outputs as in~\eqref{eq:finite}.
The bound at the current step is $c+\Phi+h(8C_{\mathrm{rec}}^2\eta+o(1))$, uniformly
on reachable states. The real test assignment was fixed before the game
inputs and $Q$. Iteration using~\eqref{eq:Phiend} and the root bound
proves~\eqref{eq:CV}.
\ifshortpaper\else

To clarify the order of moves in this last comparison, fix the real
assignment constructed above and call its output-specific scores
$A(y)$. For any subsequent game assignment choose the response with
$H(Q)+B'\ge H_*$. Using this single game successor $Y'$ for all real
outputs in the inductive bound gives
\begin{align*}
 (T_n U)(X)
 &\le V(Y')+c+\Phi(X,Y)-hB'
       +h\log\sum_y e^{A(y)}+3\eta Lh+O_{\eta,C_{\mathrm{rec}}}(h^2)\\
 &\le V(Y')+hH(Q)+c+\Phi(X,Y)
       +h(8C_{\mathrm{rec}}^2\eta+o(1)).
\end{align*}
Here $U,V$ are the continuation values of the next step. The
maximizer may improve on the exhibited response. The inequality
continues to hold after minimizing over the game assignment and
maximizing over reorganizations, since the chosen reorganization
is legal. This avoids any need for a correspondence between the
real and virtual output histories.
\fi

\section{A bound against every causal encoder}\label{sec:converse}

Now fix $K,D,\eta$ as in~\eqref{eq:uppergame}, $h=1/D$.
Compare one game step to the real segment between $\floor{jn/D}$
and $\floor{(j+1)n/D}$, of length $b_n$ with $|b_n/n-h|\le1/n$.
We will show
\begin{equation}\label{eq:CW}
 V_{K,D}(R)\le\liminf_n U_n+100C_{\mathrm{rec}}^2\eta.
\end{equation}

\subsection{Comparing ranks, averages and individuals}
Let $X$ be the game table and $Y$ the real scores in decreasing order
$Y_{(k)}$. Define
\ifcompact
\[
\begin{gathered}
 \tau=\frac{\eta^5}{16\log(2KD)},\quad T=\min\{M_n,\ceil{\exp(n\sigma/2)}\},\\
 \bar Y=T^{-1}\sum_{k\le T}Y_{(k)} .
\end{gathered}
\]
\else
\[
 \tau=\frac{\eta^5}{16\log(2KD)},\quad
 T=\min\{M_n,\ceil{\exp(n\sigma/2)}\},\qquad
 \bar Y=T^{-1}\sum_{k\le T}Y_{(k)} .
\]
\fi
In particular $T\to\infty$ even at zero rate. Partition the game groups
into classes. Within each class use one reference and assign the following
costs to its groups $(x_i,s_i)$, taking the maximum as the class cost
$d_j$.
\[
 \begin{cases}
 x_i+\psi(s_i-r')-Y_{(k)},&r'=(\log k)/n\ge\sigma,\\
 x_i+P s_i-3\eta-\bar Y,&\text{average reference}.
 \end{cases}
\]
Each singleton contributes its own cost, either
$x_i-6\eta-r'-Y_{(k)}$ for the same allowed ranks, or
$x_i-6\eta-2\sigma-Y_{u_i}$ for a direct match. Direct matches must
be distinct. Rank and average references may overlap. Let $\omega$
be the largest within-class spread of $s_i$. Set
\[
 \Psi(X,Y)=\min_{\mathcal A}
    \left\{\eta\omega+\tau\log\sum_j\exp(d_j/\tau)\right\}.
\]
The maximum within each class prevents identical copies from accumulating
a separate smoothing charge. At the root use rank $M_n$ if $R_n\ge\sigma$
and the average otherwise. We obtain $\Psi\le o(1)$. At the end
$Y_{(k)}+(\log k)/n\le g_n(Y)+(\log2)/n$ for $k\ge2$, and
$\bar Y\le g_n(Y)+L/T$. At most one direct match occupies the leading
real index. Hence $g(X)-g_n(Y)\le\Psi(X,Y)+8\eta+o(1)$.

Separating all classes into one-group classes raises the log sum by at
most $\tau\log K$. Thus in an optimum $\omega\le\tau\log K/\eta\le
\eta^4/16$. In a rank class $q_i=\psi'(s_i-r')$ lies in
$[q_j,e^\eta q_j]$ for $q_j=\min_i q_i$, by~\eqref{eq:pricechange}.

\topic{Reorganization}
Retain old references and keep copies in their original classes.
A singleton extracted from a rank class uses that rank and costs at
least $6\eta$ less than the old class maximum since $\psi(s_i-r')\ge-r'$.
For an extraction from an average class choose an unoccupied direct
match in the first $2K$ real indices. Each such score is at least
$\bar Y-2KL/T$. The cost drops by at least $2\eta$ for large $n$.
These choices can be made simultaneously. Spread does not increase,
and the log sum rises by at most
$\tau\log(1+Ke^{-2\eta/\tau})\le\eta h$. Reoptimize after this step.

\subsection{A segment test that allows adaptation}
With the new optimal matching put $\lambda_j=e^{d_j/\tau}/\sum_i e^{d_i/\tau}$.
Use price $q_j$ on rank classes, one on singletons, infinity on average
classes. For real score increments $\zeta_i\in[-Lb_n/n,0]$ let $I_k$
be the set of the first $k$ indices at the segment start.
For a rank reference at price $q$ set
\[
 B_j(\zeta)=\frac qn\log\left(k^{-1}\sum_{i\in I_k}
                                     e^{n\zeta_i/q}\right).
\]
Use the mean increment of the initial first $T$ indices for averages,
and the matched increment for a direct reference. Write $B'=\sum_j\lambda_jB_j$.
\begin{lemma}[A test for an adaptive segment]\label{lem:adaptive}
For the fixed initial references and arbitrary causal input choices
within the segment, the optimal recursion satisfies
\begin{equation}\label{eq:testsegment}
 (T_n^{b_n}B')(0)\ge(b_n/n)H_* .
\end{equation}
\end{lemma}
\begin{proof}
At any interior prefix apply the same tests to partial increments.
The one-symbol change times $n$ in each rank test equals
$\ell_{\pi,q}$ for the input distribution under current exponential
weights. Average tests use arithmetic input proportions, direct tests
use their actual pure inputs. The log sum over outputs is therefore
at least $H_*$, even when several tests involve the same messages.
Iterating proves~\eqref{eq:testsegment} for adaptive assignments.
\end{proof}
\ifshortpaper\else

For example, in a rank test at price $q$ let
$w_i=e^{n\zeta_i/q}/\sum_{k'\in I_k}e^{n\zeta_{k'}/q}$ on $I_k$.
For the next actual allocation $a$ the ratio of exponential sums
on output $y$ gives
\[
 n[B_j(\zeta+l(a,y)/n)-B_j(\zeta)]
 =q\log\sum_{i\in I_k}w_i W_{a_i}(y)^{1/q}
 =\ell_{\pi,q}(y),
\]
where $\pi_x=\sum_{i\in I_k:a_i=x}w_i$.
The initial set $I_k$ stays fixed but the weights are recomputed at
every prefix. Distinct tests may assign different weights to the same
index. The minimization defining $H_*$ permits all such tuples of
proportions and hence lower bounds the log sum for each actual tuple.
\fi

For each rank test separately bin $I_k$ by $\floor{n\zeta_i}$.
Choose a nonempty bin of size $k'$ and minimum increment $a$ maximizing
$a+q(r''-r')$, where $r''=(\log k')/n$. Summing at most
$\ceil{Lb_n}+3$ bins gives
\ifcompact
\begin{equation}\label{eq:bins}
\begin{gathered}
 a+q(r''-r')\ge B_j-\epsilon_n,\\
 0\le q(r'-r'')\le Lb_n/n+\epsilon_n,\\
 \epsilon_n=\frac{1+P\log(\ceil{Lb_n}+3)}n .
\end{gathered}
\end{equation}
\else
\begin{equation}\label{eq:bins}
 a+q(r''-r')\ge B_j-\epsilon_n,\quad
 0\le q(r'-r'')\le Lb_n/n+\epsilon_n,\quad
 \epsilon_n=\frac{1+P\log(\ceil{Lb_n}+3)}n .
\end{equation}
\fi
The new $k'$th score is at least $Y_{(k)}+a$.
If $r''<\sigma$, still $r''\ge3\sigma/4$ for large $n$ since
$Lh<\sigma/8$. Thus $k'\ge T,2K$. Replace a group reference by
the new average, using $Ps-3\eta\le\psi(s-r'')$.
Replace a singleton rank by a free direct match among the new first
$2K$, using $r''\le2\sigma$. Old direct matches persist. The updated
top-$T$ average is at least the mean of the updated old top $T$.
These changes justify using the virtual rank bounds simultaneously.
\ifshortpaper\else

Here is the counting estimate behind~\eqref{eq:bins}. For each
nonempty bin $b$ let $k_b$ and $a_b$ be its count and lower endpoint
among the observed increments. Since its width is at most $1/n$,
\begin{align*}
 \frac{1}{k}\sum_{i\in I_k}e^{n\zeta_i/q}
 &\le \sum_b\frac{k_b}{k}\exp[(n a_b+1)/q]\\
 &\le (\ceil{Lb_n}+3)\exp[(na+1)/q+n(r''-r')].
\end{align*}
Taking $q/n$ times the logarithm costs at most $\epsilon_n$.
The second bound in~\eqref{eq:bins} follows since $a\le0$ and
$B_j\ge-Lb_n/n$. The argument uses only the values of the increments
on the realized segment, even if the encoder changes its input mapping
at every symbol.
\fi

\subsection{One input works for all successor tables}
Use a minimizing assignment in~\eqref{eq:Hstar}, common within each class.
Put $A_j(Q)=f_{\pi_j,Q}(q_j)$ and $A(Q)=\sum_j\lambda_j A_j(Q)$, using
pure rows for singletons. Then $H(Q)+A(Q)\le H_*$ for all $Q$.
For a successor of a rank group write $\Delta=r'-r''$. Its cost
increase is at most
\[
 h[F-q_i b]+q_i\Delta-a+
                \frac{P^2}{2\sigma}(\Delta+hb)^2 .
\]
The first term is at most $hA_j(Q)+L\eta h$ by~\eqref{eq:F}.
Equation~\eqref{eq:bins} gives
$(q_i-q_j)\Delta\le2\eta(Lh+o(1))$ and
$q_j\Delta-a\le-B_j+\epsilon_n$. The quadratic remainder is at most
$2P^2L^2h^2/\sigma+o(1)\le C_{\mathrm{rec}}^2\eta h+o(1)$.
For averages use $F-Pb\le f_{\pi_j,Q}(P)\le A_j+L^2/(2P)$.
Singletons have exact game increment $hA_j$ and use direct increments
or~\eqref{eq:bins} at price one. Thus every retained position costs
at most $hA_j-B_j+8C_{\mathrm{rec}}^2\eta h+o(1)$ more, regardless of the number of
group descendants. Deleted positions can be omitted. Spread rises
by at most $hL$.

Along the vector $t_j=hA_j-B_j$ the second derivative of the smoothed
maximum equals the tilted variance of $t_j$ divided by $\tau$.
Since $|t_j|\le Lh+o(1)$, the remainder is at most
$L^2h^2/(2\tau)+o(1)\le C_{\mathrm{rec}}^2\eta h+o(1)$. Including reorganization,
\[
 \Psi(X',Y+\zeta)\le\Psi(X,Y)+hA(Q)-B'(\zeta)+12C_{\mathrm{rec}}^2\eta h+o(1).
\]
All small terms are uniform with the test fixed.

Suppose $V(X')-U(Y+\zeta)\le c+\Psi(X',Y+\zeta)$ at the next boundary.
Take the infimum of $U(Y+\zeta)-B'(\zeta)$ over real increments.
By monotonicity, translation invariance and \lemref{lem:adaptive}
it is at most $T_n^{b_n}U(Y)-(b_n/n)H_*$. Adding $hH(Q)$ on the game
side costs at most $hH_*$ together with $hA(Q)$. The discrepancy is
at most $C_{\mathrm{rec}}/n$. This works for every initial reorganization and every
subsequent maximizing choice. Iterating over the fixed $D$ segments
proves~\eqref{eq:CW}.
\ifshortpaper\else

In particular, taking the infimum in this argument does not ask
the real encoder to produce a prescribed vector of moves. Let
$u_0=\inf_{\zeta}[U(Y+\zeta)-B'(\zeta)]$ on all reachable increments,
over all assignments and output strings of the segment. On that set
$U(Y+\zeta)\ge u_0+B'(\zeta)$. Applying the recursion on the whole
segment and using \lemref{lem:adaptive} gives
\[
 (T_n^{b_n}U)(Y)\ge u_0+(T_n^{b_n}B')(0)
      \ge u_0+(b_n/n)H_* .
\]
This is the direction needed in the preceding upper bound on the
game value. Replacing the real recursion by one for a fixed open-loop
assignment would fail to establish the same statement.
\fi

\begin{proof}[Completion of \thmref{thm:positive}]
At fixed $K$ send $D\to\infty$ in~\eqref{eq:CW}, then $\eta\downarrow0$.
This yields $v_K\le\liminf U_n$. Conversely~\eqref{eq:CV} with
$K=K_0(\eta)$ gives $\limsup U_n\le\sup_K v_K$ after sending
$\eta\downarrow0$. Equations~\eqref{eq:finite} and~\eqref{eq:refine}
give the formula and both finite bounds. Finally,
$\pa(n,M)\le\pmx(n,M)\le2\pa(n,2M)$ by retaining the better half of
a code for $2M$ messages. Both counts have the same limiting rate
and diverge, so the maximum-error limit agrees.
\end{proof}

\section{Zeros in the channel and a comparison with two clocks}\label{sec:smoothing}

Suppose now $r=1$. Every pair of rows intersects, although the intersection
of \emph{all} rows may be empty. Put
\ifcompact
\[
\begin{gathered}
 W^A_x(y)=(1-e^{-A})W_x(y)+e^{-A}/m,\\
 C_{\mathrm{sm}}=100+d+m+R+L+1/w_* .
\end{gathered}
\]
\else
\[
 W^A_x(y)=(1-e^{-A})W_x(y)+e^{-A}/m,\qquad
 C_{\mathrm{sm}}=100+d+m+R+L+1/w_* .
\]
\fi
For $M_n\to\infty$, $R_n\to R\ge0$, define $U_n(W)=R_n-\Ea(W,M_n)$
by the likelihood sum in~\eqref{eq:finite}, with dead scores equal to
$-\infty$.

\begin{theorem}[Removal of smoothing]\label{thm:smooth}
Let $W$ be a finite channel with $r=1$, so every two row supports
intersect. For $M_n\to\infty$ and $n^{-1}\log M_n\to R\ge0$,
the two optimal exponents converge to
\[
 \Esm(W,R)=\lim_{A\to\infty}\Eg(W^A,R).
\]
For $0<t\le1/C_{\mathrm{sm}}$ and $A\ge t^{-240}$,
\begin{equation}\label{eq:smootherror}
 0\le\Esm(W,R)-\Eg(W^A,R)\le10^6 C_{\mathrm{sm}}^4 t.
\end{equation}
\end{theorem}

Use \thmref{thm:positive} on $W^A$ with $\eta=A^{-3}$. Its constant
$C_A=2+L_A+R+d+m$ satisfies $L_A=-\log\min W^A\le A+\log m$ and
$C_A\le2A$. Taking $K=K_0$ there gives
\ifcompact
\begin{equation}\label{eq:chooseK}
\begin{gathered}
 3\le K\le5000 C_A A^{18}\le A^{20},\\
 R-v_K(W^A,R)\le\Eg(W^A,R)+400/A .
\end{gathered}
\end{equation}
\else
\begin{equation}\label{eq:chooseK}
 3\le K\le5000 C_A A^{18}\le A^{20},\quad
 R-v_K(W^A,R)\le\Eg(W^A,R)+400/A .
\end{equation}
\fi
The key estimate, for every $3\le K\le A^{20}$, is
\begin{equation}\label{eq:clocks}
 v_K(W^A,R)\le\liminf_n U_n(W)+10^5 C_{\mathrm{sm}}^4t .
\end{equation}
Fix $A,t,K$ before sending $n$ to infinity. A zero in $W$ can
kill a message in a single use. Its counterpart in $W^A$ can still
have positive likelihood. We therefore run two clocks. The virtual
game always advances, while the real tree receives an output only
when we can preserve its required competitors. We bound the number
of pauses and then complete the missing real uses.

\subsection{Live references}
The seven scales below serve three purposes. They determine which
scores may be compared, how long the comparison can be kept, and
how pauses will be bounded.
\begin{center}
\small\setlength{\tabcolsep}{4pt}
\begin{tabular}{@{}lll@{}}
\toprule
Symbol & Value & Role in the comparison\\
\midrule
$P$ & $t^{-8}$ & Upper price for rank tests\\
$\sigma$ & $t^{10}$ & Threshold for a live rank\\
$H_0$ & $t^{60}$ & Maximum segment duration\\
$w$ & $t^{80}$ & Width of a rank bin\\
$\xi$ & $t^{12}$ & Input mass cutoff\\
\midrule
$P_0$ & $t^{-4}$ & Price on a pause with averaging\\
$s_0$ & $t^6$ & Threshold for a small log count\\
\bottomrule
\end{tabular}
\end{center}
The choices make $P\sigma=t^2$, $Pw/H_0=t^{12}$ and
$P_0s_0=t^2$. These control the cost of changing a reference,
the accumulated binning error and the truncation in the pause
argument, respectively.
Replace the earlier price function by
\[
 \psi(u)=\begin{cases}
 u,&u\le0,\\
 u+(P-1)u^2/(2\sigma),&0\le u\le\sigma,\\
 Pu-(P-1)\sigma/2,&u\ge\sigma .
 \end{cases}
\]
Its derivative is in $[1,P]$ and is $P/\sigma$-Lipschitz,
and $\psi(u)\ge\max(u,Pu-P\sigma)$. Let $a(s)$ be zero up to $s_0/2$,
linear to $2t$ at $s_0$ and constant thereafter. Its change along
group descendants is nonpositive.

The virtual maximizer plays optimally. The initial value is at least
$-L-1$, since two extracted singletons can always be kept alive by a
common output of their two actual input rows, with a group retained.
Call a virtual record active if its score $x\ge-5C_{\mathrm{sm}}$. Descendants of
inactive records cannot affect the terminal maximum. Indeed total
entropy reward is at most $\log m$, whereas an inactive group contributes
less than $-5C_{\mathrm{sm}}+R$. At all times, including just after reorganization,
there must be an active group or two active singletons. Otherwise the
guarantee could no longer be attained.

Real scores $Y_i$ are always divided by the final $n$. A live one lies
in $[-L,0]$. As before put $T=\min(M_n,\ceil{\exp(n\sigma/2)})$.
Use only live ranks $k$ with $r'=(\log k)/n\ge\sigma$, and use the
average $\bar Y$ only if all first $T$ scores are live. Match each
active record by one of the following rules.
\begin{center}
\begin{tabular}{@{}lll@{}}
\toprule
Record & Reference & Cost\\
\midrule
Group $(x,s)$ & Rank & $x+a(s)+\psi(s-r')-Y_{(k)}$\\
Group $(x,s)$ & Average & $x+a(s)+Ps-3P\sigma-\bar Y$\\
Singleton $x$ & Rank & $x-6t-r'-Y_{(k)}$\\
Singleton $x$ & Direct & $x-6t-2\sigma-Y_i$\\
\bottomrule
\end{tabular}
\end{center}
Only direct matches require distinct real indices. Denote the largest
cost by $D_0$ at a boundary, with the subscript distinguishing it from
the time mesh. Initially use rank $M_n$ when available and the average
otherwise. Thus $D_0\le2t+o(1)$. A valid matching ensures at least
two live messages. Stop the comparison early if $D_0\ge10C_{\mathrm{sm}}$ at a
boundary, as justified in \secref{sec:clocks}.

\topic{When averages are needed}
Before the next reorganization an average group has $Ps<16C_{\mathrm{sm}}$ since
$D_0<10C_{\mathrm{sm}}$. Thus $s<s_0/2$ and $a(s)=0$. Write $M$ for the largest
active group score if there is one. If some group has $x_*\ge M-t$
and $s_*\ge s_0$, it has a rank reference. Move every average group to
that same rank. Since $x\le x_*+t$, $a(s_*)=2t$ and $\psi$ is increasing,
this does not increase $D_0$. Call a segment ordinary if no averages
remain. In every other segment, called an average segment, \emph{all}
active groups within $t$ of $M$ have $s<s_0$.

Bin rank groups by $(s,r')$ in squares of width $w$. Use the smallest
rank index in each occupied square. The loss is at most $Pw$ and
there are at most $4C_{\mathrm{sm}}^2t^{-160}$ squares. Choose one $s_*$ in each
square and use the common price $q=\psi'(s_*-r')$ after the replacement.
The derivative mismatch is at most $(P/\sigma)w=t^{62}$. All rank
singletons use the old rank maximizing $r'+Y_{(k)}$ among theirs, at
price one. References remain fixed by ancestry throughout a segment,
including for newly extracted singletons. Drop a reference once it has
no active descendants.

A segment has at most $\floor{nH_0}$ virtual steps. End an average
segment also after the first completed update leaving no active group
or lowering the highest group score below its initial $M-t/4$.
Such early endings occur at most $20C_{\mathrm{sm}}/t+1$ times by monotonicity.
For large $n$ there are at most $N_*=4t^{-60}$ segments, costing at most
$N_*Pw\le4t^{12}$ in binning. Their boundaries may depend on past draws.

\subsection{The single-step coupling}
For a rank reference use the first $k$ indices at the segment start,
with current real increments $\zeta_i$, including $-\infty$ for a death.
Maintain
\[
 B_q=\frac qn\log\left(k^{-1}\sum_{i\le k}e^{n\zeta_i/q}\right).
\]
Aggregate the normalized exponential weights by current input into
$\pi$. The change on output $y$ is $\ell_{\pi,q}(y)/n$ on $W$, wherever
the sum is positive. For averages use mean movement and uniform weights
on the first $T$ indices, and for direct matches the real index's move.
Delete rank input masses below $\xi$ and renormalize to $\tilde\pi$.
On a column supported by any retained input,
$\ell_{\pi,q}(y)\ge-J_0$, where
$J_0=L+P\log(1/\xi)\le20C_{\mathrm{sm}}t^{-9}$. On common columns the bound is $-L$.

After each virtual reorganization choose the minimizing player's inputs
by the following rule, before the virtual response.
\begin{enumerate}
\item For group descendants use $\tilde\pi$ for ranks and the real
arithmetic proportions for averages. In an average segment mix \emph{all}
such proportions with weight $t$ of the uniform input law.
\item For singletons newly extracted within the segment use any retained
input of their ancestral rank in ordinary segments and any pure input
in average segments.
\item For the original rank singletons draw one common input
$I\sim\tilde\pi$. Use a constant dummy draw if there are none. The
virtual maximizer sees the chosen row.
\item For original direct matches use the actual input, with this
exception. When $k_0\ge2d/t$ such singletons remain, select the
$\floor{tk_0}$ least often selected in this segment and distribute
the $d$ rows as evenly as possible among them. Count a selection even
if the row is unchanged. This pool only loses members.
\end{enumerate}
Let $Q_I$ be the maximizing response, with all ties fixed.
In an ordinary segment forbid any output unsupported by every retained
input of some required rank reference, or unsupported by the original
real input of any direct reference, even if selected for reassignment.
In an average segment forbid everything outside $\mathcal C=\bigcap_xS_x$.
Let $\delta=t^{12}$ in the former case and $t^2$ in the latter.
If forbidden mass exceeds $\delta$, pause real time. Otherwise advance
both clocks and draw one real output from $Q'_I$, the conditioning of
$Q_I$ on allowed columns. The virtual step always uses $Q_I$.
Thus every required real reference remains defined. In particular an
empty $\mathcal C$ forces pauses throughout average segments.

\begin{center}
\begingroup
\ifcompact\setlength{\unitlength}{.96pt}\scriptsize
\else\setlength{\unitlength}{1.14pt}\footnotesize\fi
\begin{picture}(250,108)
\color{ink}
\put(72,102){\makebox(0,0){Ordinary segment}}
\put(168,102){\makebox(0,0){Average segment}}
\put(12,94){\line(1,0){118}}
\put(134,94){\line(1,0){70}}
\linethickness{.45pt}
\put(12,14){\line(1,0){192}}
\color{black!42}
\qbezier[22](132,15)(132,54)(132,93)
\color{ink}
\linethickness{.82pt}
\put(12,20){\line(3,1){192}}
\put(211,84){\makebox(0,0)[l]{Virtual}}
\put(12,14){\line(0,-1){2}}
\put(12,6){\makebox(0,0){0}}
\put(12,20){\circle*{2.8}}
\put(36,14){\line(0,-1){2}}
\put(36,6){\makebox(0,0){1}}
\put(36,28){\circle*{2.8}}
\put(60,14){\line(0,-1){2}}
\put(60,6){\makebox(0,0){2}}
\put(60,36){\circle*{2.8}}
\put(84,14){\line(0,-1){2}}
\put(84,6){\makebox(0,0){3}}
\put(84,44){\circle*{2.8}}
\put(108,14){\line(0,-1){2}}
\put(108,6){\makebox(0,0){4}}
\put(108,52){\circle*{2.8}}
\put(132,14){\line(0,-1){2}}
\put(132,6){\makebox(0,0){5}}
\put(132,60){\circle*{2.8}}
\put(156,14){\line(0,-1){2}}
\put(156,6){\makebox(0,0){6}}
\put(156,68){\circle*{2.8}}
\put(180,14){\line(0,-1){2}}
\put(180,6){\makebox(0,0){7}}
\put(180,76){\circle*{2.8}}
\put(204,14){\line(0,-1){2}}
\put(204,6){\makebox(0,0){8}}
\put(204,84){\circle*{2.8}}
\color{sea}
\linethickness{1.05pt}
\put(211,60){\makebox(0,0)[l]{Real}}
\put(12,20){\line(3,1){24}}
\put(36,28){\circle*{3.4}}
\put(36,28){\line(1,0){24}}
\put(48,21){\makebox(0,0){\textbf{R}}}
\put(60,28){\circle*{3.4}}
\put(60,28){\line(3,1){24}}
\put(84,36){\circle*{3.4}}
\put(84,36){\line(1,0){24}}
\put(96,29){\makebox(0,0){\textbf{D}}}
\put(108,36){\circle*{3.4}}
\put(108,36){\line(3,1){24}}
\put(132,44){\circle*{3.4}}
\put(132,44){\line(3,1){24}}
\put(156,52){\circle*{3.4}}
\put(156,52){\line(1,0){24}}
\put(168,45){\makebox(0,0){\textbf{A}}}
\put(180,52){\circle*{3.4}}
\put(180,52){\line(3,1){24}}
\put(204,60){\circle*{3.4}}
\color{ink}
\put(211,6){\makebox(0,0)[l]{Step}}
\end{picture}
\endgroup
\end{center}

The diagram shows a stretch of eight virtual steps, with counts
relative to the start of the stretch. At each marked step the real
count stays fixed. The letters identify the three cases used in
\secref{sec:clocks}. R denotes a rank constraint, D a direct match,
and A the common-output constraint in an average segment. A pause
is part of the comparison only. No encoder is allowed to skip a use.

\subsection{The entropy of the hidden row}
Let $\mathcal F$ contain the past just before drawing $I$, including
the current references and reorganization. Write $p$ for the conditional
probability of advancing both clocks, $J_b$ for its indicator, $\nu$ for
the conditional law of $I$ given advancement and
$\bar Q=\sum_i\nu_i Q'_i$. Ignore conditional terms when $p=0$.
Accumulate the entropy difference
\[
 Z=n^{-1}\sum[H(Q_I)-J_b H(\bar Q)] .
\]
The entropy of the real output string is at least
$\Ee\sum J_b H(\bar Q)$. Apply the chain rule in \emph{real} output order.
Before each real output additionally reveal the virtual step that
produces it, the past before that step's draw and the fact of advancement.
The current draw remains hidden, so the conditional law is $\bar Q$.
On final padding steps lower bound the entropy by zero. Revealing
the whole draw sequence in advance would invalidate this calculation.
\ifshortpaper\else

For a formal chain-rule argument let $S_j$ be the virtual step
producing the $j$th real output, with a separate symbol for a padding
step. Let $D_j$ record $S_j$ and the pre-draw history at that step,
or the stopping history in the padding case. On the event $S_j=s$
for a joint step, the pre-draw history tells us there have
been $j-1$ real outputs. The only further restriction on the present
draw is that both clocks advance at $s$. Thus the conditional output
law there is the mixture $\bar Q_s$, regardless of the virtual steps
that follow. If $J_{b,s}$ denotes the advancement indicator at step $s$,
\begin{align*}
 H(Y^n)&=\sum_{j=1}^n H(Y_j\mid Y^{j-1})\\
 &\ge\sum_{j=1}^n H(Y_j\mid Y^{j-1},D_j)
 \ge \Ee\sum_{s}J_{b,s}H(\bar Q_s).
\end{align*}
Each joint step enters exactly one summand. The argument conditions
on a different amount of information at each real time. Conditioning
once on all the $D_j$ would reveal later histories that contain the
current output.
\fi

For a rank group use $l=f^A_{\pi_{\rm virt},Q_I}(q)$, and for an
average group the same at $q=P$, with superscript $A$ denoting $W^A$.
Then $F^A-qb\le l$. For original singletons use
$l=\sum_y Q_I(y)\log W^A_a(y)$ at their virtual row. Newly extracted
singletons only need nonincrease of score. Let $\Lambda$ equal $n$ times
the corresponding real reference increment, zero on pauses, and $\chi$
indicate a selected direct match.

\begin{lemma}[Conditional entropy with a hidden row]\label{lem:hiddenrow}
Condition on the history before sampling the row $I$. For every
required reference the conditional mean satisfies
\ifcompact
\begin{equation}\label{eq:hidden}
\begin{gathered}
 \Ee[l+H(Q_I)-\Lambda-J_bH(\bar Q)\mid\mathcal F]\\
 \le50C_{\mathrm{sm}}^2t+(1+\log m)(1-p)+L\chi .
\end{gathered}
\end{equation}
\else
\begin{equation}\label{eq:hidden}
 \Ee[l+H(Q_I)-\Lambda-J_bH(\bar Q)\mid\mathcal F]
 \le50C_{\mathrm{sm}}^2t+(1+\log m)(1-p)+L\chi .
\end{equation}
\fi

\end{lemma}
\begin{proof}
Pauses cost at most $\log m$. On advancement,
$H(Q_I)\le H(Q'_I)+h_2(\delta)+\delta\log m$, where $h_2$ denotes binary
entropy. Concavity bounds the conditional average of $H(Q'_I)$ by
$H(\bar Q)$. Replacing a nonpositive integrand by its conditional mean
on allowed columns costs at most $\delta$ times the magnitude of its
lower bound there. For ordinary rank groups the sum
$Z_q=\sum_a\pi_a W_a(y)^{1/q}$ is at least $\xi e^{-L/q}$ there. By
subadditivity of the $1/q$ power,
\ifcompact
\[
\begin{gathered}
 \ell^A_{\tilde\pi,q}(y)-\ell_{\pi,q}(y) \le-q\log(1-d\xi)+qe^{-A/q}/Z_q\\
 \le2Pd\xi+Pe^{L-A/P}/\xi .
\end{gathered}
\]
\else
\[
 \ell^A_{\tilde\pi,q}(y)-\ell_{\pi,q}(y)
 \le-q\log(1-d\xi)+qe^{-A/q}/Z_q
 \le2Pd\xi+Pe^{L-A/P}/\xi .
\]
\fi
Condition using the real lower bound $-J_0$, with $\delta J_0\le20C_{\mathrm{sm}}t^3$.
On common columns the real log mean is $Le^L$-Lipschitz in input
$\ell^1$ distance, by subtracting one from $W_a(y)^{1/q}$ before taking
the difference. The input change is at most $2d\xi+2t$, smoothing adds
at most $\log(1+e^{-A}/w_*)$, and using the arithmetic log mean instead
of price $P$ costs at most $L^2/(2P)$. Conditioning costs at most $t^2L$.
\ifshortpaper\else

For instance, on a common column all entries $W_x(y)^{1/q}$ lie in
$[e^{-L/q},1]$. Since the difference of two input laws sums to zero,
\begin{align*}
 |\ell_{\pi,q}(y)-\ell_{\pi',q}(y)|
 &\le q e^{L/q}
     \left|\sum_x(\pi_x-\pi'_x)(W_x(y)^{1/q}-1)\right|\\
 &\le L e^{L/q}\norm{\pi-\pi'}_1 .
\end{align*}
The factor of $q$ cancels before any upper bound on $q$ is used.
This cancellation allows mixing of order $t$ even when the price
can be as high as $t^{-8}$.
\fi
For a direct match compare on its real positive support, paying at most
$L$ extra for reassignment.

For rank singletons the response may depend on the sampled row. Use
$\widehat W_i(y)=\max(W^A_i(y),t\xi)$ as an upper bound. Conditioning
costs at most $\delta\log(1/(t\xi))$. Log-sum gives
\ifcompact
\begin{align}
 &\sum_i\nu_i\left[H(Q'_i)+\sum_y Q'_i(y)\log\widehat W_i(y)\right]\notag\\
 &\quad\le H(\bar Q)+\sum_y\bar Q(y)\log\sum_i\tilde\pi_i\widehat W_i(y)
 \notag\\[-2pt]&\qquad+\KL{\nu}{\tilde\pi}.\label{eq:rowentropy}
\end{align}
\else
\begin{align}
 \sum_i\nu_i\left[H(Q'_i)+\sum_y Q'_i(y)\log\widehat W_i(y)\right]
 &\le H(\bar Q)+\sum_y\bar Q(y)\log\sum_i\tilde\pi_i\widehat W_i(y)
 \notag\\[-2pt]&\quad+\KL{\nu}{\tilde\pi}.\label{eq:rowentropy}
\end{align}
\fi
Indeed apply the inequality in each column to the conditional row law
under $\nu_iQ'_i(y)$. Its mean divergence to $\tilde\pi$ is mutual
information plus $\KL{\nu}{\tilde\pi}$, and the mutual information
cancels the entropy difference. Advancement is determined by $I$ given
$\mathcal F$, so $p\KL{\nu}{\tilde\pi}=-p\log p\le1-p$. On allowed
columns the real mixture is at least $\xi w_*$. The log mixture change
is at most $2d\xi+(e^{-A}+t\xi)/(\xi w_*)$. These bounds, with
$h_2(\delta)\le\delta\log(e/\delta)$, imply~\eqref{eq:hidden}.
\ifshortpaper\else

For the part of the calculation in which the virtual response can
depend on $I$, write $\rho_y(i)=\nu_i Q'_i(y)/\bar Q(y)$ on columns
of positive mixture mass. Put $b_y=\sum_i\tilde\pi_i\widehat W_i(y)$.
Nonnegativity of the divergence from $\rho_y$ to the normalized
weights $\tilde\pi_i\widehat W_i(y)/b_y$ gives
\[
 \sum_i\rho_y(i)\log\widehat W_i(y)
 \le \log b_y+\KL{\rho_y}{\tilde\pi}.
\]
The exact cancellation in~\eqref{eq:rowentropy} follows by splitting
the logarithm in the mean divergence,
\begin{align*}
 \sum_y\bar Q(y)\KL{\rho_y}{\tilde\pi}
 &=\sum_{i,y}\nu_i Q'_i(y)
    \left(\log\frac{Q'_i(y)}{\bar Q(y)}
                +\log\frac{\nu_i}{\tilde\pi_i}\right)\\
 &=H(\bar Q)-\sum_i\nu_iH(Q'_i)+\KL{\nu}{\tilde\pi}.
\end{align*}
All sums use the joint positive support. If $\mathcal I$ is the set
of rows resulting in advancement for this pre-draw history, then for
$p>0$ one has $\nu_i=\tilde\pi_i\ind_{\{i\in\mathcal I\}}/p$.
The remaining divergence is therefore $\log(1/p)$, multiplied by $p$
when we return to the unconditioned step. Ignoring this change of
the row law would incorrectly discard a cost on which the pause
estimate depends.
\fi

\end{proof}

\topic{From a step to an entire segment}
Apply \lemref{lem:hiddenrow} before each draw of $I$.
Index references when each segment starts and set unused increments
to zero. With $A,t,K$ fixed, the centered increments in~\eqref{eq:hidden}
are bounded martingale differences, their normalized sums having
variance $O_{A,t,K}(1/n)$. Use of each index is decided before the draw.
There are boundedly many segment and reference indices. Thus, for
every reference with active descendants at the end of a segment of
virtual duration $u$, simultaneously,
\ifcompact
\begin{equation}\label{eq:segmententropy}
\begin{gathered}
 n^{-1}\sum l+\Delta Z\le B_q+50C_{\mathrm{sm}}^2tu\\
 +(1+\log m)n^{-1}\sum(1-p)+Ln^{-1}\sum\chi+e_{\rm seg},
\end{gathered}
\end{equation}
\else
\begin{equation}\label{eq:segmententropy}
 n^{-1}\sum l+\Delta Z\le B_q+50C_{\mathrm{sm}}^2tu
 +(1+\log m)n^{-1}\sum(1-p)+Ln^{-1}\sum\chi+e_{\rm seg},
\end{equation}
\fi
where $B_q$ means the appropriate real movement also for direct and
average references, and $\Ee\sum e_{\rm seg}=o(1)$ by summing absolute
centered sums. The expected sum of $1-p$ counts expected pauses only once.
\ifshortpaper\else

Concretely, for reference slot $r$ of segment $s$, form the sum
$M_{s,r}$ of its centered increments divided by $n$, over the
entire virtual horizon and with zeros outside its assigned times.
If $D_*$ bounds the magnitudes of the centered increments, then
$\Ee M_{s,r}^2\le D_*^2/n$ by orthogonality. The random stopping
boundaries cause no extra term, since each membership indicator is
known before that step's draw. Choosing
$e_{{\rm seg},s}=\sum_r |M_{s,r}|$ yields
\[
 \Ee\sum_s e_{{\rm seg},s}\le N_*K D_*/\sqrt n .
\]
This tends to zero in the stated order of limits. The quantities
$K,D_*,N_*$ may depend on $A,t$.
\fi

\section{Controlling lost time and returning to the original tree}\label{sec:clocks}

The number of virtual records may grow as fast as $A^{20}$.
A bound that charges every pause once per record would be too large.
We instead charge a shared rank reference, a shrinking set of direct
matches, or the leading group across all average segments.

\subsection{Three bounds on pauses}
\begin{lemma}[Total paused time]\label{lem:pauses}
For the coupling of \secref{sec:smoothing} let $U$ be the number
of pauses divided by $n$ up to stopping. Then
\begin{equation}\label{eq:pause}
 \limsup_n\sup_{\text{paths and trees}}U\le1000C_{\mathrm{sm}}^3t .
\end{equation}
\end{lemma}
\begin{proof}
\emph{Ordinary segments, rank references.}
On a pause choose a forbidden $y$ with $Q_I(y)>t^{12}/m$. If a rank
reference forbids it, charge one such reference. For a descendant group
the price-one bound gives
\[
 F^A-b\le\sum_o Q_I(o)\log\sum_a\pi_a W^A_a(o)
                 \le-At^{12}/m .
\]
New singletons from this reference and original rank singletons also
use retained rows, so the same bound applies to their score movement.
The maximum descendant score plus remaining log count (zero count
coordinate for a singleton) cannot increase even at extraction.
It starts at most $R$, and remains at least $-5C_{\mathrm{sm}}$ while active.
Allow the last update to remove the reference. The time charged per
reference per segment is at most $6C_{\mathrm{sm}}m/(At^{12})+1/n$.
Summing over the squares and the rank-singleton reference, and then
over segments, gives limiting time at most
$120C_{\mathrm{sm}}^4t^{-232}/A\le120C_{\mathrm{sm}}^3t$.

\topic{Ordinary segments, direct singletons}
Otherwise some real direct input forbids $y$. For $k_0\ge2d/t$
the reassignment ensures each input occurs at least $tk_0/(2d)$
times, and for smaller $k_0$ at least one unmodified row forbids $y$.
The mean score decrease over these singletons is at least
$At^{13}/(2dmn)$. Order the initial $k$ direct singletons by departure
time, breaking ties arbitrarily. The $j$th has always been charged with
denominator at least $k-j+1$. Its total loss is at most
$5C_{\mathrm{sm}}+(A+\log m)/n$, including its last overshoot. Hence the sum of
mean decreases in a segment is at most
$[5C_{\mathrm{sm}}+(A+\log m)/n](1+\log K)$. The total limiting time charged is at most
\[
 40C_{\mathrm{sm}}dm\,t^{-73}(1+\log K)/A\le840C_{\mathrm{sm}}^3t^{47},
\]
using $1+20\log A\le21\sqrt A$.
\ifshortpaper\else
To see why the dependence is logarithmic, write $\Delta_i(s)$ for
the score loss of direct singleton $i$ at virtual step $s$,
and $k_0(s)$ for the size of this pool before updating. Number the
singletons by their order of departure. Then
\[
 \sum_{s:k_0(s)>0}\frac{\sum_{i\ {\rm present}}\Delta_i(s)}{k_0(s)}
 \le\sum_{j=1}^k \frac{\sum_{s:\,j\ {\rm present}}\Delta_j(s)}{k-j+1}.
\]
This bound uses nonnegativity of the losses. It also explains why
singletons newly extracted inside the segment cannot be placed in
the same pool. The denominator estimate uses the absence of arrivals.
\fi Also, selection counts of survivors
differ by at most one since only the least selected are incremented.
A selection step increases the mean by at most $t$, and a deletion
from $k$ to $k'>0$ raises it by at most $(k-k')/k\le\log(k/k')$.
Thus a surviving direct singleton satisfies
\begin{equation}\label{eq:selection}
 n^{-1}\sum\chi\le tu+(1+\log K)/n .
\end{equation}

\topic{Average segments}
On every noncommon column some row has probability zero. The uniform
input component and $A/P_0\ge\log2$ give
$\ell^A_{\pi,P_0}(y)\le P_0\log(1-t/(2d))$ there. Every group successor
on a pause therefore satisfies
\begin{equation}\label{eq:groupdrop}
 F^A-P_0 b\le-P_0t^3/(2d)=-1/(2dt).
\end{equation}
Use a single quantity across the entire comparison,
\ifcompact
\[
 Z_*=\max\left\{-5C_{\mathrm{sm}},\ \max_{(x,s)\ {\rm active\ group}}
   [x+\min(P_0s,t/4)]\right\}.
\]
\else
\[
 Z_*=\max\left(\{-5C_{\mathrm{sm}}\}\cup
  \{x+\min(P_0s,t/4):(x,s)\text{ an active group}\}\right).
\]
\fi
With no active group take $Z_*=-5C_{\mathrm{sm}}$. It starts at most $t/4$ and never increases, even under reorganization.
Unless the update triggers an early segment ending, some group remains
at score at least $M-t/4$, where $M$ is the initial peak. Thus a group
attaining the updated $Z_*$ has score at least $M-t/2$. Its ancestor
had $s<s_0$ by the average-segment rule. Since $P_0s_0=t^2<t/4$,
the truncation is inactive on that line. Equation~\eqref{eq:groupdrop}
forces a decline of at least $1/(2dtn)$. Allowing one exceptional step
per segment gives time at most $2dt(5C_{\mathrm{sm}}+t/4)+N_*/n$.
The three bounds imply~\eqref{eq:pause}.
\ifshortpaper\else
In fact, summing the three limiting contributions gives at most
\begin{align*}
 &120C_{\mathrm{sm}}^3t+840C_{\mathrm{sm}}^3t^{47}
                 +12C_{\mathrm{sm}}^2 t\\
 &\hspace{25mm}\le 972C_{\mathrm{sm}}^3 t <1000C_{\mathrm{sm}}^3 t .
\end{align*}
The losses allowed for the last step of a reference or a segment
vanish for fixed $A,t,K$. The drop of $Z_*$ is charged only once
over the entire play. Reinitializing it at each segment would
introduce a factor of order $t^{-60}$.
\fi
\end{proof}

\subsection{Renewing the matching}
Combine~\eqref{eq:selection} with~\eqref{eq:segmententropy} and put
\ifcompact
\[
\begin{gathered}
 b_{\rm seg}=60C_{\mathrm{sm}}^2tu+(1+\log m)n^{-1}\sum(1-p)\\
 +L(1+\log K)/n+e_{\rm seg}.
\end{gathered}
\]
\else
\[
 b_{\rm seg}=60C_{\mathrm{sm}}^2tu+(1+\log m)n^{-1}\sum(1-p)
                    +L(1+\log K)/n+e_{\rm seg}.
\]
\fi
Then $n^{-1}\sum l+\Delta Z\le B_q+b_{\rm seg}$ for every reference
still needed. As in~\eqref{eq:bins}, bin only the \emph{surviving}
members of the initial $k$ by $\floor{n\zeta_i}$. Dead members contribute
zero to the exponential sum. For the best bin of minimum move $c$
and log count $r''$,
\ifcompact
\[
\begin{gathered}
 c-q\Delta\ge B_q-\epsilon_n,\quad \Delta=r'-r''\ge0,\\
 \epsilon_n=(1+P\log(\ceil{nL}+3))/n .
\end{gathered}
\]
\else
\[
 c-q\Delta\ge B_q-\epsilon_n,\quad
 \Delta=r'-r''\ge0,\qquad
 \epsilon_n=(1+P\log(\ceil{nL}+3))/n .
\]
\fi
Here $B_q\ge-J_0u$ and $q\Delta\le J_0u+\epsilon_n<\sigma/4$ for large
$n$. Thus $r''\ge3\sigma/4$, and the new rank score is at least
$Y_{(k)}+c$. Keep it when $r''\ge\sigma$. Otherwise convert groups
to averages using $Ps'-3P\sigma\le\psi(s'-r'')$ and convert rank
singletons to free direct matches among the new first $2K$. The bin
contains at least $T$ and $2K$ members. An old average with surviving
descendants has retained its original $T$ members on common outputs.
Direct matches that persist keep their indices.

For a rank group ending as a group write $v=x'-x\le0$ and
$b=s-s'\ge0$ for total changes along the lineage. Then
$v-qb\le n^{-1}\sum l$. Since $a$ cannot increase, the cost change
plus entropy difference is at most
\[
 v+\psi(s-r'+\Delta-b)-\psi(s-r')-c+\Delta Z .
\]
One cannot bound $b$ by $Lu$ on the smoothed table. If
$b>\Delta+(L+\log m)u$, the displayed bound is nonpositive by
$\psi'\ge1$, $-c\le Lu$ and $\Delta Z\le u\log m$. Otherwise
$|\Delta-b|\le D_1=(J_0+2C_{\mathrm{sm}})u+\epsilon_n$. The price mismatch
and Taylor estimate bound the increase by
\[
 b_{\rm seg}+\epsilon_n+t^{62}D_1+\tfrac12 t^{-18}D_1^2
 \le b_{\rm seg}+300C_{\mathrm{sm}}^2tu+o(1),
\]
since $u^2\le t^{60}u$. This holds simultaneously for all descendants.
\ifshortpaper\else

To check the cancellation, the linear term from $\psi$ gives
\begin{align*}
 v+q(\Delta-b)-c+\Delta Z
 &=(v-qb+\Delta Z)+(q\Delta-c)\\
 &\le (B_q+b_{\rm seg})+(-B_q+\epsilon_n).
\end{align*}
For the remaining terms, $J_0+2C_{\mathrm{sm}}\le
22C_{\mathrm{sm}}t^{-9}$ and $D_1\le22C_{\mathrm{sm}}t^{-9}u+\epsilon_n$.
Thus the derivative mismatch contributes at most
$22C_{\mathrm{sm}}t^{53}u+o(1)$, and the quadratic term at most
$242C_{\mathrm{sm}}^2t^{24}u+o(1)$. The power $24$ is
$60-18-2\cdot9$. In particular the large possible per-step cost
$L_A$ has disappeared from the deterministic segment remainder.
\fi

An average group uses $v-Pb\le n^{-1}\sum l$, and the new average
dominates the old average plus its movement. Original rank singletons
use the bin estimate at price one. Original direct singletons use
\eqref{eq:segmententropy}. These cases cost at most $b_{\rm seg}+\epsilon_n$.
A singleton born from a rank group inherits the renewed rank or a
direct match. By nonincrease and $\psi(s-r')\ge-r'$ its cost increase
including entropy is at most $-6t+\Delta+(L+\log m)u<0$.
One born from an average group takes a free direct match in the first
$2K$. Those scores are at least the new top-$T$ average minus $2KL/T$,
so its increase is at most $-6t+3P\sigma+(L+\log m)u+2KL/T<0$.
All direct matches can be assigned together since at most $K$ are needed.

Take the maximum over active positions and add $Pw$ for rebinning.
This applies also to the last segment and the segment first crossing
$10C_{\mathrm{sm}}$. Summing to the stopping boundary $\tau$ gives
\begin{equation}\label{eq:stopclock}
 \Ee[D_{0,\tau}+Z_\tau]\le
 2t+4t^{12}+360C_{\mathrm{sm}}^2t+(1+\log m)\Ee U+o(1).
\end{equation}
The number of segments is bounded for fixed parameters, so all vanishing
terms still vanish after summation.

\subsection{Completing the real block}
\begin{lemma}[One real padding step]\label{lem:padding}
Let $r=1$ and $G_0(p)=\sum_i p_i-\max_i p_i$ for a nonnegative
likelihood vector $p$. For any current input assignment $(a_i)_i$,
\begin{equation}\label{eq:padding}
 \exists y:\quad G_0((p_i W_{a_i}(y))_i)\ge[w_* /(2m)]G_0(p).
\end{equation}
\end{lemma}
\begin{proof}
Order the entries by decreasing mass and pair successive indices.
The even entries sum to at least $G_0(p)/2$, since each dominates
the following odd entry if present. Assign each pair a possible
output common to its two rows. Some column receives pairs whose
smaller entries sum to at least $G_0(p)/(2m)$. Both entries in
each such pair retain at least $w_*$ times the smaller initial mass.
At most one entry in total is removed in forming the new tail.
\end{proof}

Use \lemref{lem:padding} at log cost at most $L'=L+\log(2m)$ per use.

Write $g_{\rm v}$ for the virtual terminal score. On the real
output string $y^n$ we use the final score
\[
 g_{\rm r}=n^{-1}\log G_0((W_i(y^n))_i).
\]
The tail inside the logarithm has no factor $1/M_n$.

\topic{Normal completion}
Pad $nU$ real uses. We have
$g_{\rm v}-g_{\rm r}\le D_{0,\tau}+8t+L'U+o(1)$. Indeed the rank
and average bounds used in \secref{sec:converse} apply on live scores,
and distinct direct matches cover the second largest singleton.
\topic{Early completion}
Suppose $D_{0,\tau}\ge10C_{\mathrm{sm}}$ after $j$ real uses. At least two
messages are live at the stopping boundary. Their likelihoods are
each at least $w_*^j$, so the unnormalized tail there is at least
$w_*^j$. Iterating~\eqref{eq:padding} for the remaining uses gives
\[
 g_{\rm r}\ge -\frac{j}{n}L-\frac{n-j}{n}L'\ge-L'.
\]
The last bound is the one used in the R1 formal comparison. In fact, the final
tail is positive, so at least two messages have positive final likelihood.
Each such likelihood is a product of $n$ positive channel entries,
hence at least $w_*^n$. Removing the largest leaves at least one
such term, giving the stronger absolute bound $g_{\rm r}\ge-L$.

Continue the virtual game with optimal maximizing responses.
Its terminal score is at most $R$, and its uncounted entropy is at
most $\log m$. Even the weaker estimate suffices since
$R+\log m+L'\le5C_{\mathrm{sm}}<10C_{\mathrm{sm}}\le D_{0,\tau}$.

Under the resulting auxiliary output law $\mathbb P$, each virtual
play guarantees its initial value. The entropy chain bound yields
\ifcompact
\[
\begin{gathered}
 V_{K,n}(W^A,R)\le \Ee g_{\rm r}+H(\mathbb P)/n+\Ee[D_{0,\tau}+Z_\tau]\\
 +8t+L'\Ee U+o(1).
\end{gathered}
\]
\else
\[
 V_{K,n}(W^A,R)\le
 \Ee g_{\rm r}+H(\mathbb P)/n+\Ee[D_{0,\tau}+Z_\tau]
                    +8t+L'\Ee U+o(1).
\]
\fi
If $B(y^n)$ is the unnormalized error tail of the original tree,
$\Ee\log B(Y^n)+H(\mathbb P)\le\log\sum_{y^n}B(y^n)$ by log-sum.
The auxiliary law is supported on positive tails. Applying
\lemref{lem:pauses} and~\eqref{eq:stopclock}, minimizing over real trees
and taking the time limit proves~\eqref{eq:clocks}.

\begin{proof}[Completion of \thmref{thm:smooth}]
The parties may simulate $W^A$ on $W$ by agreed independent replacements
of outputs with uniform draws. The encoder can reconstruct the past
replacements from feedback. Fix a seed with average error no larger
than the randomized average. Successive uniform replacements compose,
so $\Eg(W^A,R)$ increases with $A$ and is bounded above by
$\liminf_n\Ea(W,M_n)$. This is finite by~\eqref{eq:padding} applied to
initial unit likelihoods. Equations~\eqref{eq:chooseK} and~\eqref{eq:clocks}
bound the limsup by $\Eg(W^A,R)+400/A+10^5C_{\mathrm{sm}}^4t$. Let $t=A^{-1/240}$
and then $A\to\infty$. The same argument for $2M_n$ and expurgation
prove the maximum-error assertion. The finite bounds give~\eqref{eq:smootherror}.
\end{proof}

\section{Completing the classification}\label{sec:close}

\begin{proof}[Proof of \thmref{thm:exact}]
For $r=1$, apply \thmref{thm:smooth} to the exact sequence, which
diverges when $R>0$. When $r\ge2$, \eqref{eq:packing}--\eqref{eq:alpha}
give the zero-error branches and \eqref{eq:listlower} with
\lemref{lem:interior} gives the strict upper-rate branch. At equality
with $r<\kappa$ apply \thmref{thm:critical}, since
$\ceil{\exp(n\Rs)}=\ceil{\kappa^n}$. At zero the literal count is one.
\end{proof}

\subsection{Smoothing when two rows are disjoint}
For $r\ge2$ and every $R\ge0$ we claim
\begin{equation}\label{eq:smoothdisjoint}
 \Esm(W,R)=\Esp(W,R).
\end{equation}
The upper bound is automatic for $R<\Rs$. Otherwise $R\ge\log2$.
For the positive table $W^A$ the support threshold is zero, so
\lemref{lem:interior} bounds its exponent by $\Esp(W^A,R)$.
Output randomization cannot increase $G$. Indeed for $0<s<1$ the
map $v\mapsto(\sum_x U_x v_x^s)^{1/s}$ is homogeneous and superadditive
on nonnegative vectors. Normalize two vectors by their values and
apply concavity of the $s$ power, using continuity at zero. Apply this
columnwise to the output stochastic matrix and sum before minimizing.

For the reverse bound fix $\rho>0$, $k\ge\max(2,\rho)$ integral,
$l=\ceil{\log_2 k}$ and $0<\gamma<1$. Use \lemref{lem:list} on $W^A$
for the first $\sim(1-\gamma)n$ symbols with a diverging message count
of rate tending to $R$. Use the remaining symbols to repeat each of
the $l$ position bits $b=\floor{\gamma n/l}$ times on two originally
disjoint rows. An original-support decision errs with probability at
most $e^{-A}$ per use. A majority error costs at most $2^b e^{-Ab/2}$.
Thus
\ifcompact
\[
 \Eg(W^A,R)\ge\min\left\{\begin{array}{l}
(1-\gamma)G_{W^A}(\rho)-\rho R,\\
(\gamma/l)(A/2-\log2)
\end{array}\right\}.
\]
\else
\[
 \Eg(W^A,R)\ge\min\{(1-\gamma)G_{W^A}(\rho)-\rho R,\
                                  (\gamma/l)(A/2-\log2)\}.
\]
\fi
First let $A\to\infty$, using finite-price continuity, then let
$\gamma\downarrow0$ and optimize over $\rho$. This proves
\eqref{eq:smoothdisjoint}, including infinite limits.

\begin{proof}[Proof of \thmref{thm:rate}]
If $r=1$, restrict any admissible count to
$\min(M_n,\ceil{\exp(nR)})$ for $R>0$, or to
$\min(M_n,\ceil{\exp(\sqrt n)})$ at zero. Keep the best conditional
errors and redirect outside decisions. The new count diverges and
has rate tending to $R$. Apply \thmref{thm:smooth} for the converse
and use the corresponding unrestricted ceiling sequence for attainment.
For $r\ge2$ above $\Rs$, use \lemref{lem:interior} and~\eqref{eq:listlower}.
At $\Rs$ choose $A_n$, and below it use the prescribed count at positive
rates or $\ceil{\exp(\sqrt n)}$ at zero. Equation~\eqref{eq:alpha}
ensures eventual zero error. The smoothing assertion follows from
\thmref{thm:smooth} and~\eqref{eq:smoothdisjoint}.
\end{proof}

\subsection{Stability and delay}
\begin{corollary}\label{cor:continuous}
For fixed alphabet sizes and $R\ge0$, the rate value is continuous in
the channel at every $W$ with $r(W)=1$.
\end{corollary}
\begin{proof}
If $\Delta=\max_{x,y}|U_x(y)-W_x(y)|<w_*$, all original intersections
persist. The pointwise bound $U\ge(1-\Delta/w_*)W$ multiplies along
each path, so $\Ert(U,R)\le\Ert(W,R)-\log(1-\Delta/w_*)$.
Simulation also gives the reverse estimate
$\Ert(U,R)\ge\Eg(U^A,R)$.
For fixed $A$ the latter is continuous by two-sided likelihood comparison
between positive tables. Send $U\to W$ and then $A\to\infty$.
\end{proof}

\begin{corollary}\label{cor:delay}
Suppose $r\ge2$. Write $\pa(n,M;\ell_n)$ for the minimum average
error and $\pmx(n,M;\ell_n)$ for the minimum maximal error when
the input at time $i$ can use only
the message and outputs through
$\max(0,i-\ell_n)$ with $1\le\ell_n=o(n)$. The rate value is unchanged.
For exact counts the same holds below and above $\Rs$, and at equality
if $r=\kappa$.
\end{corollary}
\begin{proof}
Above $\Rs$, shorten the list-code prefix by $\ell_n$ uses and
fill those slots with a fixed input. All prefix outputs are then
available before transmitting the list position. The prefix still
has length $n-o(n)$, so~\eqref{eq:listlower} is unchanged.

For zero error, interleave codes on the $\ell_n$ residue classes of
time indices. Each component sees its preceding output before its next
use. Their lengths $q_i$ are at least $\floor{n/\ell_n}\to\infty$ and
sum to $n$. Since $A_j/\kappa^j\downarrow\alpha$, the product count
$M_n^{\rm prod}=\prod_{i=1}^{\ell_n} A_{q_i}$ satisfies
\[
 n\Rs+\ell_n\log\alpha\le\log M_n^{\rm prod}\le n\Rs .
\]
Thus its rate tends to $\Rs$. For $0<R<\Rs$ it eventually contains
$\ceil{e^{nR}}$ messages. At rate zero restrict to
$\min\{M_n^{\rm prod},\ceil{\exp(\sqrt n)}\}$, which diverges with
vanishing rate. The literal zero-rate count is one.
If $r=\kappa$, use disjoint rows without feedback. The converse in
each case follows by inclusion of strategies.
\end{proof}

This argument leaves open the delayed exact count at $2\le r<\kappa$,
$R=\Rs$. In particular, a loss of $o(n)$ in log count cannot simply
be discarded there.

\section{An exact jump on every odd cycle}\label{sec:cycle}

Let $d_0\ge5$ be odd. Each vertex of a $d_0$-cycle supplies two inputs.
The ordinary row has probability $1/2$ on each incident edge. Its copy
has $\epsilon/2$ on each such edge and $1-\epsilon$ on an additional
common output $z$, where $0<\epsilon<1$. Set $D=-\log\epsilon$.
The uniform edge law and uniform ordinary inputs witness
$\kappa=d_0/2$ in~\eqref{eq:faces}. Disjoint rows correspond to an
independent set since copies only enlarge supports. Thus
$r=(d_0-1)/2<\kappa$.

\begin{theorem}\label{thm:odd}
For the copied cycle on any odd $d_0\ge5$ vertices with
$0<\epsilon<1$, put $\kappa=d_0/2$, $\Rs=\log\kappa$ and
$D=-\log\epsilon$. At $M_n=\ceil{\kappa^n}$ both optimal exponents
converge to $D$. The right limit of $\Eex(W,R)$ at $\Rs$ and the
smoothing limit $\Esm(W,\Rs)$ both equal $D/\kappa$.
For $R>\Rs$ the exact value is
\ifcompact
\[
\begin{gathered}
 \sup_{\rho>0}\rho[\log(\kappa+a_\rho t_\rho)-R],\\
 a_\rho=1-\epsilon^{1/(1+\rho)},\quad t_\rho=(a_\rho/(1-\epsilon))^{1/\rho}.
\end{gathered}
\]
\else
\[
 \sup_{\rho>0}\rho[\log(\kappa+a_\rho t_\rho)-R],\qquad
 a_\rho=1-\epsilon^{1/(1+\rho)},\quad
 t_\rho=(a_\rho/(1-\epsilon))^{1/\rho}.
\]
\fi
\end{theorem}
\begin{proof}
For fixed total mass $u$ on copies, symmetrize separately on each
class by cyclic rotation. Convexity of the sum in~\eqref{eq:gallager}
shows this minimizes it. For $p=1+\rho$, $a=a_\rho$ this gives
\[
 e^{-G(\rho)}=\kappa^{-\rho}\min_{0\le u\le1}
 \{(1-au)^p+(1-\epsilon)\kappa^\rho u^p\}.
\]
The derivative vanishes at $u=t_\rho/(\kappa+at_\rho)$, with minimum
$(1-au)^\rho$ inside braces. Thus $G(\rho)=\rho\log(\kappa+at_\rho)$.
Since $t_\rho\le1$ and $\rho a\le D$, $G(\rho)-\rho\Rs\le D/\kappa$.
As $\rho\to\infty$, $t_\rho\to1$ and $\rho a\to D$, giving equality
in the supremum. Right continuity and~\eqref{eq:smoothdisjoint} give
both limits.

\topic{Integer packing}
For this channel $A_h=\floor{\kappa A_{h-1}}$. Each message counts
twice among the edge constraints. Conversely for $s=A_{h-1}$ give
each vertex $\floor{s/2}$ messages on the ordinary row, adding one
at each vertex of a largest independent set if $s$ is odd. This meets
the bound. The loss at each rounding is at most $1/2$, so $A_h\ge c\kappa^h$
where $c=1-1/(d_0-2)$ for $d_0\ge7$ by summing a geometric series.
For $d_0=5$ start the sum at $A_2=5$ to obtain $c=56/75$, also valid
at $h=0,1$. For every $h\ge5$,
\begin{equation}\label{eq:cyclecapacity}
 (1-c)\kappa^h+13/3\le c\kappa^{h-1}\le A_{h-1}.
\end{equation}
Indeed $c(1+1/\kappa)-1$ equals $17/375$ for the five-cycle and
$(d_0-6)/(d_0(d_0-2))$ otherwise. Multiplication by $\kappa^5$
already gives more than $13/3$ in either case.

\topic{Switching upon the first common output}
Give $A_n$ messages the ordinary zero-error code. Distribute the remaining
compatible messages evenly among copy rows at every edge-only prefix
until $z$ occurs. From $m'$ such messages an edge retains at most
$m'/\kappa+2$. With $h$ uses left their number is at most
$(1-c)\kappa^h+1+2/(1-1/\kappa)\le(1-c)\kappa^h+13/3$.
If the next output is $z$ and $h\ge5$, all ordinary messages disappear
and~\eqref{eq:cyclecapacity} gives a zero-error continuation for every
remaining message. If $z$ never occurs in the first $n-4$ uses, give
ordinary messages priority and count the entire event as an error
for copies. For each copy its probability is $\epsilon^{n-4}$.

\topic{A matching lower bound}
Run any tree for $n-1$ steps with both rows at a vertex replaced by
the uniform law on its two edges. Denote this law along message $i$
by $V_i$ and the uniform edge law by $Q$. On every edge prefix,
$W_i\ge\epsilon^{n-1}V_i$ and $V_i\le\kappa^{n-1}Q^{n-1}$.
At most $r$ messages have last-step conditional error below $w_*/2$,
since two overlapping rows cannot both do so under unique decoding.
Their total auxiliary mass, averaged over messages and summed over
prefixes, is at most $r\kappa^{n-1}/M_n\le r/\kappa$. We conclude
\ifcompact
\begin{equation}\label{eq:cyclefinite}
\begin{gathered}
 \frac{w_*}{2}(1-r/\kappa)\epsilon^{n-1}\\
 \le\pa(n,M_n)\le\pmx(n,M_n)\le\epsilon^{n-4} \qquad(n\ge5).
\end{gathered}
\end{equation}
\else
\begin{equation}\label{eq:cyclefinite}
 \frac{w_*}{2}(1-r/\kappa)\epsilon^{n-1}
 \le\pa(n,M_n)\le\pmx(n,M_n)\le\epsilon^{n-4}
 \qquad(n\ge5).
\end{equation}
\fi
Both exponents tend to $D$.
\end{proof}

For $d_0=5$ and $\epsilon=1/32$, $w_*=1/64$ and~\eqref{eq:cyclefinite}
gives the bounds in the introduction. The zero-error count has rate
$\Rs$ by~\eqref{eq:alpha}. The count $n\ceil{\kappa^n}$ has the same
limiting rate and divergent ratio to $\kappa^n$, so
\thmref{thm:multiple} gives $D/\kappa=\log4$. This proves all three
entries in the opening example.

\section{Formal evidence, scope and open questions}\label{sec:discussion}

\subsection{What was checked}
The companion formalization~\cite{singletaps2026dmc} begins with
causal encoders and terminal decoders. The reviewed revision includes
the one-message case and both hypotheses in \thmref{thm:multiple}.
Its main entry point is \code{FeedbackDMC/Main.lean}.
Separate tests restate the model, verify the five-cycle separation
and check invariance under deletion of unused columns. This deletion
need not preserve a smoothed table at finite $A$.

The review used Lean 4.36.0 with a pinned Mathlib revision.
Local replay and rechecking an export with \code{leanchecker} use Lean's
default kernel. NanoDa supplies a distinct implementation for the
exported dependency closure. The recorded axiom dependencies were
\code{propext}, \code{Classical.choice} and \code{Quot.sound}.
The kernel checks formal terms against formal statements. The translation
of the information-theoretic model, the exposition, the historical
attributions and the match between prose and code remain matters for
review. \ifshortpaper The main entry points are collected in
\appref{app:estimates}.\else A declaration index and the scope of the
checks appear in \appref{app:certificates}.\fi

\subsection{What the formulas determine}
The rate convention decides which quantity one is computing. On the
five-cycle the sphere-packing value at the support threshold describes
both a right limit and a limit of positive channels. It also describes
a growing multiplicative excess at that limiting rate. The exact integer
count gives a larger finite value, while allowing a smaller sequence
of the same limiting rate permits zero error. This separation explains
why the real count, the rate and the perturbation parameter must be
kept distinct in a proof.

The record and allocation formulas give approximation statements with
specified input data. Questions of computability depend on the
representation of a real channel and on the coding model, as emphasized
in related work on reliability functions~\cite{bochedeppe2025computability}.
We assume the support is given when it is used. We claim neither a
practical complexity bound nor a uniform decision procedure for equality
of arbitrary real channel entries to zero.

\subsection{Questions suggested by the result}
For $2\le r<\kappa$, what happens for a prescribed
$M_n/\kappa^n\to c$ with $0<c<\infty$ other than the exact ceiling
convention? Near $c=\alpha$, the integer residual count may matter.
Does sublinear feedback delay preserve the exact critical exponent
in this regime? For a fixed positive channel, can one determine when
the record sequence stabilizes after finitely many layers? Finally,
can the approximation bounds be reduced enough to give useful
numerical certificates on small asymmetric channels?

\subsection*{Disclosure of AI assistance}
OpenAI GPT models assisted in developing the mathematical arguments.
Google Gemini was used to produce the initial Lean formalization and
manuscript outline. OpenAI Codex assisted with review, revisions to
the formalization, checking the examples and drafting the English
manuscript. Automated proof checking concerns the
formal development. It does not certify the manuscript or establish
priority.

\ifjournalreview\appendices\else\appendix\fi
\section{Checking the main statements against the formal model}\label{app:estimates}

Names below omit the project namespace. Lean index $i$ has history
length $i$ and corresponds to use $i+1$ in \secref{sec:model}.
The operational exponent is extended nonnegative. Real logarithms
are used for errors only after establishing positivity.

\ifcompact
\begin{center}\footnotesize
\begin{tabular}{@{}l@{}}
\toprule
Declarations in \texttt{Main.lean}\\
\midrule
\texttt{general\_finite\_dmc\_exact\_reliability}\\
\texttt{general\_finite\_dmc\_exact\_classification}\\
\texttt{exact\_zero\_rate}\\
\texttt{general\_finite\_dmc\_exact\_reliability\_nonneg}\\
\texttt{general\_finite\_dmc\_rateLimit\_DI2}\\
\texttt{general\_finite\_dmc\_smoothing\_limit}\\
\texttt{theorem\_CT\_strictly\_positive}\\
\texttt{critical\_rational\_limit}\\
\texttt{theorem\_CR\_odd\_cycle\_five\_jump}\\
\bottomrule
\end{tabular}
\end{center}
\else
\begin{center}\small
\begin{tabular}{@{}ll@{}}
\toprule
Statement & Declaration in \texttt{Main.lean}\\
\midrule
Exact counts at positive rates & \texttt{general\_finite\_dmc\_exact\_reliability}\\
Case distinction & \texttt{general\_finite\_dmc\_exact\_classification}\\
One message at zero & \texttt{exact\_zero\_rate}\\
Nonnegative domain & \texttt{general\_finite\_dmc\_exact\_reliability\_nonneg}\\
Rate convention & \texttt{general\_finite\_dmc\_rateLimit\_DI2}\\
Positive perturbations & \texttt{general\_finite\_dmc\_smoothing\_limit}\\
Game at positive tables & \texttt{theorem\_CT\_strictly\_positive}\\
Rational critical limit & \texttt{critical\_rational\_limit}\\
Five-cycle jump & \texttt{theorem\_CR\_odd\_cycle\_five\_jump}\\
\bottomrule
\end{tabular}
\end{center}
\fi

\topic{Order of approximation}
For any rational $e_j\downarrow0$, the outer bounds
in~\eqref{eq:sandwich} differ by $14e_j$. The two inner limits
are independent of $j$, so they agree. Their common value then
forces $P_{e_j}$ to converge for every admissible choice of grids.

For the game choose $\eta$ first, then $K\ge K_0$, then $D$ satisfying
\eqref{eq:uppergame}. Equations~\eqref{eq:lowergame} and~\eqref{eq:uppergame}
give interval width $L/D+200C_{\mathrm{rec}}^2\eta$ before numerical discretization.
With zeros and $r=1$, choose $t$ and $A$ first by~\eqref{eq:smootherror}
and use the positive-table constants at that $A$. The cost of smoothing
is one-sided. The same procedure at a disjoint-support critical point
would compute $\Esp(W,\Rs)$ by~\eqref{eq:smoothdisjoint}.

\ifshortpaper\else
\section{Finite grids and the first layers of the record game}\label{app:layers}

The remaining appendices concern consequences of the formulas. In this
appendix and the next, $W$ is positive. Put $E^{[K]}(R)=R-v_K(R)$.
These quantities decrease to $\Eg(W,R)$.

\subsection{Error of a finite grid}
Use simplex grids of denominators $A,B$ for group inputs and outputs,
with $\ell^1$ errors $u=\min(2,d/A)$, $v=\min(2,m/B)\le1$. Round down
then assign remaining units to largest fractional parts. Restrict each
$b$ to nonnegative multiples of $a$ obeying the two group constraints.
Round $R$ up to a multiple of $ha$ and the per-unit score increments
down to multiples of $c$, with $h=1/D$. Keep entropy exact. If $\widehat V$
denotes the resulting value, then for all $T\ge1$
\begin{equation}\label{eq:grid}
 |V_{K,D}(R)-\widehat V|\le
 Le^L u+Lv+v\log(em/v)+Ta+L^2/(2T)+2a+c ,
\end{equation}
with the entropy term zero at $v=0$.

To see this, subtract one from each $W_x(y)^{1/q}$ when comparing the
log means under different proportions. The denominator before the
logarithm is at least $e^{-L/q}$ and the subtracted terms have magnitude
at most $L/q$. Thus the input error is at most $Le^L u$, the output
error at most $Lv$. Entropy changes by at most $v\log(em/v)$ by summing
the scalar modulus $z\log(e/z)$ and applying concavity. Truncation of
prices at $T$ gives
$0\le F(b)-F(b')\le T(b-b')+L^2/(2T)$ for $b'\le b$.

Copy the ancestry in the two games. When simulating a continuous
response on the grid, round $b$ down. The grid retains at least as much
log count and the total difference on each line is at most $ha+Dha\le2a$.
In the opposite direction cap the grid response at the available
continuous count divided by $h$. Each such cut reduces the initial
discrepancy, so the cumulative weighted cuts are at most $ha$.
For either comparison round the minimizing assignment before simulating
the maximizing response. Terminal maxima and second order statistics
are 1-Lipschitz in the maximum coordinate error. Summing along each
line for unit time proves~\eqref{eq:grid} without a factor $K$.
A further grid of mesh $\gamma$ in $\log q$ up to $\log T'$ adds
at most $L^2/(2T')+L\gamma$ by rounding prices down. Errors at most
$\xi$ each in per-unit scores and entropy add at most $2\xi$.
These estimates bound the effect of numerical enclosure separately
from the time and record truncations.

The same simulation with initial counts $R$ and $R+\Delta$ and no
rounding gives, for $\Delta\ge0$,
\begin{equation}\label{eq:ratecontinuity}
 0\le V_{K,D}(R+\Delta)-V_{K,D}(R)
        \le(T+1)\Delta+L^2/(2T).
\end{equation}
The larger side can copy the smaller side, and cutting moves in the
other direction spends at most $\Delta$ cumulatively.

\subsection{One or two records}
For every $D$,
\begin{equation}\label{eq:twolayers}
 V_{1,D}(R)=V_{2,D}(R)=R-\Esp(W,R).
\end{equation}
To bound the value above, fix $q\ge1$ and assign each group a minimizing
input in~\eqref{eq:gallager} at $\rho=q-1$. Each $x+qr'$ plus entropy
increases by at most $-hG(q-1)$ by~\eqref{eq:F}. With at least one
group there cannot be two singletons, so only groups contribute.
Minimize the resulting $qR-G(q-1)$ over $q$.

For the reverse bound keep one group. Given $\pi$ put
$\Lambda(q)=\log\sum_y\exp\ell_{\pi,q}(y)$. If $R>0$, minimize
$\Lambda(q)+(q-1)R$ over $q\ge1$ at $q_0$. Take $Q$ proportional to
$\exp\ell_{\pi,q_0}$ and $b=-\Lambda'(q_0)=-f_{\pi,Q}'(q_0)$.
Then $b=R$ or $q_0=1$ and $b\le R$. Spending at most $hR$ at each
step is feasible. Equation~\eqref{eq:price} gives
\[
 H(Q)+F-b=\Lambda(q_0)+(q_0-1)R\ge-\Esp(W,R).
\]
At $R=0$ use $b=0$ and the Gibbs law at price infinity. The bound
$L^2/(2q)$ justifies the uniform infinite-price limit. This proves
\eqref{eq:twolayers}.

\subsection{A fixed number of messages}\label{sec:fixed}
Fix $M\ge2$ and let $g_2(z)$ be the second largest of $M$ scores.
For an input vector $a$, let $l(a,y)_i=\log W_{a_i}(y)$ and
$\bar l(a,Q)=\sum_yQ_y l(a,y)$. Define the two operators
\begin{align*}
 S_h f(z)&=\min_a\max_Q\{f(z+h\bar l(a,Q))+hH(Q)\},\\
 T_h^{\rm prob} f(z)&=\min_a h\log\sum_y\exp(f(z+hl(a,y))/h).
\end{align*}
Let $A_{M,N}=S_{1/N}^N g_2(0)$. Then $B_M=-\lim_N A_{M,N}$ exists and
\begin{align}
 |A_{M,N}+B_M|&\le L\sqrt{2\log M/N},\label{eq:fixedgame}\\
 |E_n^a(W,M)-B_M|&\le L\sqrt{2\log M/n}+(\log M)/n,\quad
 a\in\{\av,\max\}.\label{eq:fixedreal}
\end{align}

Both operators preserve order and constants added to a function.
On an affine function of slope $w$ both add $h\mathcal H(w)$ with
$\mathcal H(w)=\min_a\log\sum_y\exp(w\cdot l(a,y))$.
For $\gamma>0$ set
\[
 \Phi(z)=\gamma\log(M^{-1}\sum_i e^{z_i/\gamma}),\quad
 \mathcal D(f,k)=\sup_{x,y}\{f(x)-k(y)-\Phi(x-y)\}.
\]
Monotonicity and translation equivariance of $g_2$ give
$\mathcal D(g_2,g_2)\le\gamma\log M$.
For two compositions $\mathcal A,\mathcal B$ of these operators,
each of total time $h$, we claim
\[
 \mathcal D(\mathcal A f,\mathcal B k)\le\mathcal D(f,k)+h^2L^2/(2\gamma).
\]
Indeed let $w=\nabla\Phi(x-y)$. All endpoint displacements
$\xi,\zeta$ lie in $[-hL,0]^M$. Taylor's bound for $\Phi$ in direction
$\xi-\zeta$ has remainder at most $h^2L^2/(2\gamma)$ since its second
derivative is a tilted variance divided by $\gamma$.
It follows that $\sup_\xi(f(x+\xi)-w\cdot\xi)$ minus
$\inf_\zeta(k(y+\zeta)-w\cdot\zeta)$ is at most
$\mathcal D(f,k)+\Phi(x-y)+h^2L^2/(2\gamma)$.
Use these affine envelopes on their reachable boxes. The two
$h\mathcal H(w)$ increments cancel.

Compare $N$ steps with any equal subdivision, in both directions.
At equal starting points the difference is at most
$\gamma\log M+L^2/(2N\gamma)$. Optimize $\gamma$, taking a limit if
$L=0$. Two meshes have a common multiple, so the deterministic values
are Cauchy and~\eqref{eq:fixedgame} follows. The same argument for
$n$ probabilistic steps versus deterministic refinements bounds
$Z=(T_{1/n}^{\rm prob})^n g_2(0)$ within $L\sqrt{2\log M/n}$ of $-B_M$.
At each leaf the likelihood tail lies between the second term and
$M-1$ times that term. Thus
\[
 M^{-1}e^{nZ}\le\pa(n,M)\le\pmx(n,M)\le(M-1)e^{nZ}.
\]
For the last inequality choose the tree minimizing the sum of second
terms and use that the maximum error is at most the sum of conditional
errors. This proves~\eqref{eq:fixedreal}. Restriction makes $B_M$
nonincreasing, so any diverging subexponential count has exponent
$\inf_{M\ge2}B_M$.

\subsection{Reading fixed counts from layers}
For every $M\ge2$,
\begin{equation}\label{eq:layerzero}
 E^{[M+1]}(0)=B_M.
\end{equation}
Extract $M$ singletons from the initial group and retain them alongside
the group. This gives $V_{M+1,D}(0)\ge A_{M,D}$. Conversely simulate
a minimizing strategy for $M$ fixed scores $z_i$. Match old singletons
to their old positions, new ones to available positions. Use the
matched inputs. Give every group the law induced by assigning weights
$p_i\propto e^{-z_i/\gamma}$ to the $M$ current inputs. Counts are zero,
so $b=0$ and the group change is exactly $\sum_i p_i\Delta z_i$.
These weights are the gradient of
$S_\gamma(z)=-\gamma\log(M^{-1}\sum_i e^{-z_i/\gamma})$.
The variance estimate bounds the absolute remainder by $L^2h^2/(2\gamma)$.
Telescoping from zero, each group score is at most
$\min_i z_i+\gamma\log M+L^2h/(2\gamma)$.
Thus every new singleton can take any free position with this same
error, which persists under identical inputs. At termination both the
group maximum and the second singleton are at most the fixed game's
second score plus this error. Taking $\gamma=\sqrt h$ proves
\eqref{eq:layerzero}.

\subsection{An intercept bound and the order of limits}
For $M\ge2$ put $U(R)=\sup_{\rho\ge0}\{\min(B_M,G(\rho))-\rho R\}$.
Then $E^{[M+1]}(R)\le U(R)$. If $B_M\ge\sup_\rho G(\rho)$ this follows
from~\eqref{eq:twolayers}. Otherwise $G$ is continuous nondecreasing
by~\eqref{eq:F} and the monotonicity of the log means. Choose $q_*\ge1$
with $G(q_*-1)=B_M$. After elapsed time $\tau$ and remaining count $r'$ put
$z=(1-\tau)R-r'$ and
$P_\gamma(z)=\max_{1\le q\le q_*}\{qz-\gamma q^2/2\}$.
While $r'\ge hL$ keep a group and use the Gibbs and supporting response
at $q=P_\gamma'(z)$. Then
\[
 H(Q)+F\ge qb-G(q-1)\ge R-U(R)+q(b-R).
\]
Since $P_\gamma'$ is $1/\gamma$-Lipschitz, the score plus entropy
is at least $\tau(R-U(R))+P_\gamma(z)-P_\gamma(0)-(L+R)^2h/(2\gamma)$.
At the end use $q=1$ in the potential and add $r'$. If $r'<hL$ first
occurs earlier, test the potential at $q_*$ and extract $M$ singletons.
The remaining fixed game guarantees $-(1-\tau)B_M-O_{W,M}(\sqrt h)$ by
\eqref{eq:fixedgame} after time scaling. Since
$U(R)+(q_*-1)R\ge B_M$, taking $\gamma=\sqrt h$ gives the desired bound.

Finally, reversing the two extrema gives
\[
 \inf_D\sup_K\{V_{K,D}(R)+L/D\}=R .
\]
A common pure row on all records bounds $V_{K,D}\le R$.
At fixed $D$ keep a group and use price one as long as $r'\ge hL$.
Score plus count plus entropy stays $R$ since $\Lambda(1)=0$.
If the count falls below $hL$, extract $2d^D$ singletons and keep a
group. At each remaining step choose the most frequent singleton input,
take its row for $Q$, and keep the singletons with that input.
At least two survive, with entropy exactly canceling their score moves.
The guarantee is at least $R-hL$. Hence the reversed order would
give exponent zero even on positive-exponent instances.

\section{Binary channels can require arbitrarily many records}\label{app:depth}

\begin{theorem}\label{thm:depth}
For each $K\ge3$ there is a positive binary-input binary-output
channel with $E^{[K]}(R)>E^{[K+1]}(R)$ on an interval of positive length.
Specifically put $m_0=K-1$, $j=m_0+1$, $N=100m_0^2$, $A=m_0-1/2$ and take
\[
 P=(2^{-NA},1-2^{-NA}),\qquad Q=(1-2^{-N},2^{-N}).
\]
With $L=NA\log2$ and $\Delta=[N/(m_0(2m_0+1))-2]\log2$, the gap is
at least $\Delta/2$ for $0\le R\le\min(\Delta/4,\Delta^2/(32L^2))$.
\end{theorem}
\begin{proof}
Put $c(t)=-\log\sum_y P_y^t Q_y^{1-t}$, $C(t)=\max(c(t),c(1-t))$
and $g(t)=\min(At,1-t)$. Each large row entry is between $1/2$ and
one. Estimating the two-term sum by its larger term gives
$|c(t)-N(\log2)g(t)|\le\log2$. The peak of $g$ is at
$a_0=1/(m_0+1/2)$. Outside $(1/j,1/m_0)$ the loss is at least
$1/[m_0(2m_0+1)]$ by evaluating both endpoints. Thus the unique
maximizer $a$ of $c$ lies inside, by strict concavity for distinct rows.
Writing $B=c(a)$ gives
\[
 H_j=\max_{0\le i\le j}c(i/j)\le B-\Delta .
\]

We need $C(t)=c(t)$ on $[0,1/2]$. Put $u=\log(Q_1/P_1)$,
$v=\log(P_2/Q_2)$, $p_1=\sqrt{P_1Q_1}$, $p_2=\sqrt{P_2Q_2}$.
Here $u>v>0$ since $P_1<Q_2<1/2$. The geometric sum at $1/2-s$
minus that at $1/2+s$ equals
$2[p_1\sinh(us)-p_2\sinh(vs)]$. It vanishes at $s=1/2$.
The ratio $\sinh(us)/\sinh(vs)$ increases for $s>0$, since
$x\coth x$ increases by $\sinh(2x)>2x$. The difference is nonpositive
on this interval, proving the assertion.

\topic{The $m_0$-message value}
In the fixed game, preserve two positions by choosing a common output
law whose divergences to their rows are both at most $B$. For unequal
rows use the normalized geometric mean at the optimal Chernoff parameter,
where the derivative equalizes both divergences. For identical rows
use that row. This gives $B_{m_0}\le B$.

For the other direction use the upper envelope of the second score
\[
 U(z)=\min_{i,v\ge0}\left\{av+\gamma\log\sum_k
                  \exp[(z_k-v\ind_{\{k=i\}})/\gamma]\right\},
\]
where $i$ ranges over indices and $v$ over nonnegative reals. At a
zero optimal deduction, every softmax mass would be at most $a$ by
the one-sided derivatives, contradicting $m_0 a<1$. At a positive
optimum the deducted position has gradient mass $a$. Assign $P$ there
and $Q$ elsewhere. Keep this same deduction as a trial at the next step.
The linear change plus entropy is at most $-hB$ by log-sum, and the
second-order error is at most $h^2L^2/(2\gamma)$. Since
$U(0)\le\gamma\log m_0$, taking $\gamma=\sqrt h$ gives $B_{m_0}\ge B$.

\topic{The $j$-message value}
Put $p=1/j$ and $s=c'(p)>0$. Concavity up to $a$ gives
$C(t)\le H_j+s(t-p)$ there, and the line already dominates the global
peak at $a$, so this holds throughout $[0,1]$.
Given the current assigned rows $W_i$, first use their normalized
equal-weight geometric mean $Q'$ as the response. Keep
$z_i=\sum h[\KL{Q'}{W_i}-H_j]$. The mean $j^{-1}\sum_i z_i$ is
nonpositive by the definition of $H_j$. At the first boundary where
$z_i\le-(1-p)us$ for some $i$, with $u$ the remaining time, switch
strategy. This happens by $u=0$. At the preceding boundary this
coordinate exceeded $-(1-p)(u+h)s$. Each one-step change in $z_i$
is at most $h(L+H_j)$ in magnitude, so
$z_i\ge-(1-p)us-O_W(h)$. The nonpositive mean now gives
\[
 \min_{k\ne i} z_k\le \frac{-z_i}{j-1}
 \le \frac{1-p}{j-1}us+O_W(h)=pus+O_W(h),
\]
because $(1-p)/(j-1)=1/j=p$. Choose such a $k$.

For each remaining action choose an output with divergences to rows
$i,k$ at most $H_j+(1-p)s$ and $H_j-ps$, respectively. Otherwise a
nonnegative normal separating that point from the closed convex upper
set of achievable divergence pairs gives a weight $t$ for which the
minimum weighted divergence exceeds $H_j+(t-p)s$. By log-sum the
minimum is the negative log geometric sum, at most $C(t)$, a
contradiction. Both final divergences accumulated over the block are
at most $H_j+O_W(h)$. Score plus entropy is negative accumulated
divergence, giving $B_j\le H_j$.

By~\eqref{eq:layerzero}, $v_K(0)=-B_{m_0}$ and $v_{K+1}(0)=-B_j$.
For positive $R$ in the stated interval use~\eqref{eq:ratecontinuity}
at $T=L/\sqrt{2R}\ge1$. The layer gap is at least
$\Delta-R-L\sqrt{2R}\ge\Delta/2$.
\end{proof}
The example changes with $K$. It leaves open whether a single fixed
positive table can exhibit infinitely many strict drops.

\section{Common copies of a possibly asymmetric channel}\label{app:copies}

Start with a base channel $W^0$ satisfying $2\le r<\kappa$ and having
an optimal support reference positive on every base output. Keep
all rows and add a copy of each, running that row with probability
$\epsilon\in(0,1)$ and otherwise emitting the same new symbol $z$.
Let $W$ be the enlarged table. With the base optimal sets and cost
indicated by a superscript or subscript zero, put
\[
 q=1/\kappa,\quad a=\alpha,\quad D=-\log\epsilon,\quad
 C_b=\max_{\pi\in\Pi^0}\min_{Q\in\Q^0}d_0(\pi,Q),\quad
 t=\frac{\Esp(W,\Rs)-C_b}{D}.
\]

\begin{theorem}[Comparison of common copies]\label{thm:universal}
One has $t\ge q$. For $t\ge1$, $\Ec(W)=\Esp(W,\Rs)$.
For $q\le t\le1$ the exact critical exponent has the form
\begin{equation}\label{eq:universal}
 \Ec(W)=C_b+D\,\mathcal F(\kappa,a,t),\qquad
 t\le\mathcal F(\kappa,a,t)\le1 .
\end{equation}
For fixed $\kappa,a$ this function is nondecreasing and 1-Lipschitz
on realizable values of $t$. At $t=1$ its value is one. For $t<1$,
\begin{equation}\label{eq:saturation}
 \mathcal F(\kappa,a,t)=1\quad\Longleftrightarrow\quad a\ge1-q .
\end{equation}
\end{theorem}

\subsection{Reduction to two successors}
A copy contains its original support, so replacing any copy by its
original can only ease zero-error packing. Thus $r,A_j,\alpha$ are
unchanged. The base optimal input extended by zero and the base optimal
output extended by zero witness unchanged $\kappa$. Every optimal output
has zero mass at $z$, since positive mass there would give, after
renormalization, a strictly better base guarantee on the original rows.
Consequently $Y_*$ consists of all base columns.

For $U\in\Ps$ merge originals and copies into $\pi\in\Pi^0$ and let $p$
be the total copy proportion. Then
\[
 d(U,Q)=d_0(\pi,Q)+Dp,\qquad \kappa\lambda_z(U)=\kappa p .
\]
Every pair $\pi\in\Pi^0$, $0\le p\le1$ is realized by proportional
splitting. Membership in $\Pi$ adds only $p\le q$.
Thus $B_{\Y}=C_b+Dq\le B$ and $B_*=C_b+D$.
By~\eqref{eq:listlower}, \eqref{eq:Pupper} and~\eqref{eq:sandwich},
$B\le\Ec(W)\le\max(B,B_*)$. This proves the range assertions.

Fix $S,H,J,a_+$ of \secref{sec:parameters}. Define a real allocation
tree with initial mass one at progress $x=0$. Remove any label satisfying
$x+(1-jh)t\ge b$. Impose the same post-exit mass bound $S$, jump cap
$J$ and terminal test $a_+$, in that order. Each label may split into
finitely many portions, each assigned $p\in[0,1]$. The ordinary child
keeps its mass and adds $hp$ to progress. The jump child multiplies the
mass by $\kappa p$ and leaves progress unchanged. Both advance one step.
Let $T(t)$ be the supremum of feasible $b\in[0,1]$. Increasing $t$ can
only accelerate exits. Reducing the target by the increase of $t$
also allows the reverse simulation by deleting earlier exits and their
descendants. Hence $T$ is nondecreasing and 1-Lipschitz.

For $t\le1$ the following bounds compare this tree with~\eqref{eq:Pe}.
\begin{equation}\label{eq:realprojection}
 C_b+DT(t)-\nu-C_bJh-2e\le P_e\le C_b+DT(t)+4\nu .
\end{equation}
For the right inequality use a net point approximating a minimizer
of $\max_{\pi\in\Pi^0}d_0(\pi,Q)$. Keep both successors and set $p$
on each portion to its copy proportion. Then $v\le C_b+Dp+4\nu$
and $c\le jhC_b+Dx+4\nu$. At every planned exit,
$P_e\le C_b+D[x+(1-jh)t]+4\nu$. Thus target $(P_e-C_b-4\nu)/D$,
or zero if negative, exits no later. It is at most one by~\eqref{eq:Pupper}.

For the other inequality fix a base input guaranteeing $d_0\ge C_b$
against all optimal references. For every requested net point split
this input proportionally at the real portion's $p$. Choose $v$ within
$\nu$ of $d$, satisfying~\eqref{eq:assign}. On all branches
$c\ge jhC_b+Dx-\nu-C_bJh$, with the last subtraction allowing the lost
base cost on jumps. Thus every exit at $b$ permits a planned exit at
$C_b+Db-\nu-C_bJh-e$ rounded down to a multiple of $e$, or zero if
negative. Combine equal labels by linearity and take the supremum over
$b$. This proves~\eqref{eq:realprojection} without assuming attainment.

Two channels with the same $\kappa,a$ can use common $C_{\mathrm{crit}},S,a_0,\omega,u$,
$J,H,\nu,a_+$ and $\delta_0=1$, by using only originals for $U^0$.
The other data may differ. Along $e\downarrow0$, the common real tests
and~\eqref{eq:realprojection} give equality of normalized values at
equal $t$, and the stated comparison at different $t$.
This establishes that $\mathcal F$ in~\eqref{eq:universal} is well defined.

\subsection{The saturation criterion}
If $a\ge1-q$, hold fraction $1-q$ of the mass at $p=0$ and assign
$p=1$ to the rest. Until the first jump keep these assignments.
A jump removes the idle fraction and restores exactly unit mass.
Restart the split on each jump. On paths with fewer than $J$ jumps
the active fraction attains target $1-Jh$, leaving at most $1-q$
for protection. Exits taken earlier only reduce the required mass.
Now apply~\eqref{eq:realprojection}.

For necessity suppose $a<1-q$, $t<1$, and $\Ec(W)=A=C_b+D>B$.
Choose fixed $\delta>0$ and $0<\tau<1/2$ so
$B+\delta+\tau(L+\Rs)<A$. Use the constant $S_0>1$ of
\thmref{thm:multiple} at tolerance $\delta$. In optimal codes at large
$n$ every prefix of length $i\le\tau n$ has fewer than $S_0\kappa^{n-i}$
compatible messages. Otherwise they have prior mass at least
$\kappa^{-i}/2$, the prefix probability for each is at least $e^{-Li}$,
and the residual error averaged over them is at least
$e^{-(n-i)(B+\delta)}$. This contradicts the limiting exponent.

Use the extraction of \secref{sec:extraction} at target
$e\floor{(A-9e)/e}$ for small $e$. Applying~\eqref{eq:massref} and
the preceding count bound prefix by prefix strengthens the early mass
bound to $S_0$ whenever $jh\le\tau$. Project to the real tree as above.
The resulting targets $\tilde b$ tend to one with the same fixed early
bound, even though $S$ may grow.

Choose $\gamma,\xi>0$ so $c=1-(1+\gamma)q/(1-\xi)>a$ and fix an
integer $m_0$ with $(1+\gamma)^{m_0}>S_0$. In the first $\tau H$ steps
make at most $m_0$ attempts of at most $\floor{\tau H/m_0}$ steps each.
We may take $J>m_0$ as $e\downarrow0$. There are no early exits since
$\tau+(1-\tau)t<\tilde b$. Starting with mass $s\ge1$, follow the
ordinary branch until a jump would give at least $(1+\gamma)s$, then
take that jump and begin the next attempt. All attempts cannot succeed.
In a full failed interval every step has integrated copy proportion
less than $(1+\gamma)qs$. Ordinary mass is conserved, so by averaging,
mass at least $cs$ has mean progress rate at most $1-\xi$ during that
interval. Follow only ordinary branches afterwards. Even granting
unit speed over all other times, this mass cannot exceed
$1-\xi\tau/(2m_0)$ in progress plus remaining allowance for large $H$.
It therefore never exits for small $e$. Terminal mass at least $c>a_+$
contradicts the test, proving~\eqref{eq:saturation}.

\section{A strict gain from two rates of progress}\label{app:gain}

Continue with \appref{app:copies}. Suppose $a<1-q$ and write
$g=1-a$, $b_0=q/g$. The static split below attains $b_0$. We prove
a strict improvement for the normalized exponent $B'=(\Ec(W)-C_b)/D$.

\begin{proposition}\label{prop:gain}
Set $d_1=aq(1-b_0)/2$, $R_1=d_1/4$ and $K_1=q/(b_0+3R_1)^2$. Then
\[
 B'>b_0+\frac{K_1d_1^2}{200a}.
\]
If $\kappa=k\ge4$ and $a=2/k$, then
$B'>1/(k-2)+1/(2000k^2)$.
\end{proposition}

\begin{proof}
It suffices to construct a real tree as in \appref{app:copies}
using remaining allowance $q$, since $t\ge q$. When $t\ge1$, the
claimed bounds also follow from $B'=t$ and the strict upper bound
one on the constructed target below.

\topic{A restart rule}
For mass $s$ and desired speed $q<u<1$, put $\phi(u)=1-q/u$.
Leave $s\phi(u)$ idle and assign proportion $p=u$ to the remaining
$sq/u$. Without jumps this latter mass moves at the prescribed speed.
At a jump the idle part disappears and the moving part yields mass
$\kappa u\,sq/u=s$. Restart the same split. Each jump loses at most
one segment's progress. Several batches can use this rule together
provided $\sum_i s_i\phi(u_i)\le a$. At $u=b_0$, $\phi(u)=a$, giving
the static split at the root, up to the vanishing loss $Jh$.

\topic{Before the first jump}
Keep mass $a$ idle and divide the rest into two equal parts of size
$g/2$. In continuous time $0\le v<1$ choose speeds $p_\pm(v)$ with
common target $b$ and remaining requirements
\[
 u_\pm(v)=\frac{b-\int_0^v p_\pm(w)\,dw}{1-v}.
\]
Use brackets for the mean of the two values. A first jump at $v$
would leave masses $\kappa g p_\pm(v)/2$. Restart is possible if
\begin{equation}\label{eq:restart}
 \langle p\phi(u)\rangle\le a/(\kappa g)=b_0-q .
\end{equation}
Let $\tau=-\log(1-v)/a$, using primes for $\tau$ derivatives, and put
$F_0(u)=u-q\log u$. Since $p=u-u'/a$ and $F_0'=\phi$,
\begin{equation}\label{eq:twospeeds}
 \langle p\phi(u)\rangle=\langle u\rangle-q-
                 a^{-1}\frac{d}{d\tau}\langle F_0(u)\rangle.
\end{equation}
We construct two paths which start together above $b_0$ and meet again
at $b_0$ when $\tau=1$. Thereafter set both $p=u=b_0$.

\topic{Choosing and bounding the paths}
Use the stated $d_1,R_1,K_1$ for the general assertion. For the sharper
case $q=1/k$, $a=2q$ use instead
$d_1=aq/2=q^2$, $R_1=d_1/4$, $K_1=1/(5q)$.
For $0\le \tau\le1$ put
\[
 r_1(\tau)=d_1\tau(1-\tau),\quad
 z(\tau)=\frac{K_1}{6}\int_{\tau}^1 r_1(v)^2\,dv,\quad
 w(\tau)=(1+\tau+\tau^2)z(\tau).
\]
Here $0\le w\le K_1R_1^2/2$, $|w'|\le K_1R_1^2/2$ and
$w'\ge w-K_1r_1^2/2$, by differentiation and $1+2\tau\ge1+\tau+\tau^2$.
Choose $m_1(\tau)\in[b_0-R_1,b_0+2R_1]$ by
\begin{equation}\label{eq:twocurves}
 \tfrac12[F_0(m_1+r_1)+F_0(m_1-r_1)]=F_0(b_0)+w(\tau),
 \qquad u_\pm=m_1\pm r_1 .
\end{equation}

Both arguments lie in $[b_0-2R_1,b_0+3R_1]\subset(q,1)$.
Indeed $b_0-2R_1\ge q/(1-a/2)$ since $d_1\le aq/2$.
For the upper endpoint use the factor $1-b_0$ in the general case,
and $b_0\le2q$, $q\le1/4$ in the sharper case. On this interval
$\phi\ge a/2$ and $F_0''=q/u^2\ge K_1$, using
$b_0+3R_1\le(2+3/16)q$ in the sharper case.
The left side of~\eqref{eq:twocurves} increases strictly in $m_1$.
It is at most $F_0(b_0)$ at the lower endpoint and at least
$F_0(b_0)+aR_1$ at the upper one. Since $K_1\le1/q$ and
$K_1R_1^2/a\le d_1/32$, the solution exists uniquely and is differentiable.

The estimate $|\phi(u_+)-\phi(u_-)|\le2R_1/q\le a/4$ gives
$|m_1'|\le K_1R_1^2/a+d_1/4\le d_1/3$.
Thus $|u_\pm'|/a\le2q(1-b_0)/3$ in the general case, and at most
$2q/3$ in the sharper case. This makes $p_\pm$ positive. Their upper
bounds are respectively
$b_0+(3aq/8+2q/3)(1-b_0)<1$ and
$b_0+3R_1+2q/3<1$. The speeds can have a jump at $\tau=1$.
Taylor's lower bound about $b_0$ gives
\[
 w\ge a(m_1-b_0)+\tfrac12 K_1[(m_1-b_0)^2+r_1^2].
\]
It follows that $w'\ge a(m_1-b_0)$, which gives~\eqref{eq:restart}
by~\eqref{eq:twospeeds}. At the start $b=m_1(0)$ satisfies
$F_0(b)-F_0(b_0)=K_1d_1^2/180$ since
$\int_0^1v^2(1-v)^2\,dv=1/30$. For $\Delta=K_1d_1^2/(200a)$
we have $\Delta/(aq)\le1/800$ and
\[
 F_0(b_0+\Delta)-F_0(b_0)\le(a+\Delta/q)\Delta<K_1d_1^2/180 .
\]
Thus $b>b_0+\Delta$. In the sharper case $\Delta=1/(2000k^2)$.

\topic{Passing to a finite tree}
Use target $b-(J+1)h$. Before the first jump use the segment means
of $p_+$ and $p_-$. Ordinary progress is exactly the integral.
If the first jump is in $[v_0,v_1]$, take the integral mean of the vector
\[
 (p_+,p_-,p_+\phi(u_+),p_-\phi(u_-)).
\]
Its range with both one-sided limits is compact. By the convex hull
theorem in $\R^4$ the mean is a mixture of at most five sample vectors
at $v_i$ with weights $\lambda_i$. Split the two jump masses into
$\kappa g\lambda_i p_\pm(v_i)/2$. The first two coordinates reproduce
the predicted masses exactly. The last two and~\eqref{eq:restart}
permit restart at speeds $u_\pm(v_i)$. No actual jump time has to be
known in advance. The first lost segment costs at most $h$ since
\[
 \int_0^{v_0}p_\pm(v)\,dv+(1-v_1)u_\pm(v_i)
 =b-\int_{v_0}^{v_i}p_\pm(v)\,dv-(v_1-v_i)u_\pm(v_i)\ge b-h .
\]
Later jumps cost at most $Jh$. Without a jump, integration to the
end gives $b$ and only the initial idle mass remains. With jumps,
the restart rule leaves at most $a$ unfinished unless the jump cap
is reached first, when no terminal constraint is imposed. Earlier
exits can be deleted. Total mass never exceeds $\kappa$, so choose
$S\ge\kappa$. Let $e\downarrow0$ in~\eqref{eq:realprojection}, using
$(J+1)h\to0$. This gives $B'\ge b$ and proves the strict inequalities.
\end{proof}

The comparison is with the specified static split. If $t$ is already
large, this estimate alone gives no strict improvement over sphere packing.

\section{A sixteen-input asymmetric example}\label{app:explicit}

Use two disjoint copies of the complete graph on four vertices.
The six output edges in each component are ordered by perfect matchings
$12,34\mid13,24\mid14,23$. Each base input is a vertex. In each matching
it can emit only its incident edge. In both components take the three
probabilities at vertex $i$ from row $i$ of
\[
 \frac1{47}\begin{pmatrix}
 4&16&27\\6&9&32\\27&16&4\\32&9&6
 \end{pmatrix}.
\]
Append common copies with parameter $0<\epsilon<1$ as in
\appref{app:copies}. The resulting $16$ by $13$ channel is asymmetric.
For instance the two base endpoints of edge $12$ give that edge different
probabilities and have different row multisets.
Put $D=-\log\epsilon$, $\beta_4=\mathcal F(4,1/2,1/4)$.

\begin{theorem}\label{thm:explicit}
For $M_n=4^n$ the exact critical value and sphere-packing exponent are
\begin{align*}
 \Ec(W)&=\log(47/36)+D\beta_4,\\
 \Esp(W,\log4)&=\log(47/36)+D/4,\qquad
 \tfrac12+\tfrac1{32000}<\beta_4<1 .
\end{align*}
Replacing each base row by the uniform law on its three edges gives
the same $\beta_4$ with additive constant zero.
\end{theorem}
\begin{proof}
The uniform input and uniform edge law witness $\kappa=4$.
At most one vertex per component can be used without overlap, so $r=2$.
With capacity $s$ on each edge, the four vertex allocations in one
component sum to at most $2s$ by summing edge constraints. For even
$s$ equality is obtained by equal allocation, and for $s=1$ the maximum
is one. Thus $A_1=2$ and $A_h=4A_{h-1}$ thereafter, giving $a=1/2$.

Every pair in one component has total optimal input weight $1/4$,
so the base optimal input is uniform. For an optimal output, the
three edges incident to any vertex have total mass $1/4$. Adding
and subtracting the four equations shows that opposite edges have
equal masses. Hence each edge of matching $j$ has mass $v_j/4$
for a probability vector $v$ that may differ between components.
The conditional reference at each vertex is $v$ in matching order.
Each column product of the integer table is $12^4$. Consequently
\[
 \frac14\sum_{i=1}^4\KL{v}{W_i^0}
 =\sum_{j=1}^3v_j\log v_j+\log(47/12)
 =\log(47/36)+\KL{v}{\unif_3},
\]
where the three incident coordinates are used on the left.
This proves $C_b=\log(47/36)$. Each row product is $12^3$, so at
the uniform edge law $Q_0$ every individual base conditional
divergence also equals $C_b$.

For any $\rho>0$ let $p=1+\rho$, $c=1-\epsilon^{1/p}$ and let $u$
be total copy mass of an arbitrary input law $\pi$. Write
$s_y=\sum_i\pi_i W_i(y)^{1/p}$ on old columns. H\"older's inequality
and exponential Jensen on $Q_0(\cdot\mid S_i^0)$ give
\[
 \left(\sum_{y\ne z}s_y^p\right)^{1/p}
 \ge\sum_{y\ne z}Q_0(y)^{1-1/p}s_y
 \ge4^{-\rho/p}e^{-C_b/p}(1-cu).
\]
Indeed $Q_0(S_i^0)=1/4$ and the conditional mean of the log density
of the base row relative to that reference is $-C_b$. Each copy
introduces an additional factor $\epsilon^{1/p}$.
The new column contributes $(1-\epsilon)u^p$. Lower bounding this
term also by its product with $e^{-C_b}$ gives a Gallager sum at least
\[
 e^{-C_b}4^{-\rho}\{(1-cu)^p+(1-\epsilon)4^\rho u^p\}.
\]
Minimizing as in \thmref{thm:odd} yields
$G(\rho)-\rho\log4\le C_b+D/4$. The reverse bound for the supremum
follows from $B_{\Y}=C_b+D/4$ in \appref{app:copies}.
Thus $t=1/4$. The same calculation holds for uniform base rows with
$C_b=0$. Apply \thmref{thm:universal} and \propref{prop:gain} together
with $1/2<1-1/4$ to get both strict bounds.
\end{proof}

\topic{All entries for $\epsilon=1/2$}
The following matrix is $94W$. The two groups of six columns follow
the matching order above, and the last column is $z$. Rows are the
eight base inputs followed by their copies.
\begin{center}
\small\setlength{\tabcolsep}{5pt}
\begin{tabular}{@{}c|rrrrrr|rrrrrr|r@{}}
\toprule
 &\multicolumn{6}{c|}{First component}&\multicolumn{6}{c|}{Second component}&\\
Input &12&34&13&24&14&23&12&34&13&24&14&23&$z$\\
\midrule
1 & 8&0&32&0&54&0&0&0&0&0&0&0&0\\
2 & 12&0&0&18&0&64&0&0&0&0&0&0&0\\
3 & 0&54&32&0&0&8&0&0&0&0&0&0&0\\
4 & 0&64&0&18&12&0&0&0&0&0&0&0&0\\
5 & 0&0&0&0&0&0&8&0&32&0&54&0&0\\
6 & 0&0&0&0&0&0&12&0&0&18&0&64&0\\
7 & 0&0&0&0&0&0&0&54&32&0&0&8&0\\
8 & 0&0&0&0&0&0&0&64&0&18&12&0&0\\
\midrule
9 & 4&0&16&0&27&0&0&0&0&0&0&0&47\\
10 & 6&0&0&9&0&32&0&0&0&0&0&0&47\\
11 & 0&27&16&0&0&4&0&0&0&0&0&0&47\\
12 & 0&32&0&9&6&0&0&0&0&0&0&0&47\\
13 & 0&0&0&0&0&0&4&0&16&0&27&0&47\\
14 & 0&0&0&0&0&0&6&0&0&9&0&32&47\\
15 & 0&0&0&0&0&0&0&27&16&0&0&4&47\\
16 & 0&0&0&0&0&0&0&32&0&9&6&0&47\\
\bottomrule
\end{tabular}
\end{center}
The coefficient $\beta_4$ is defined by a limiting optimization. The
bounds above do not identify it with an elementary constant.

\section{Formal statements and reproducibility}\label{app:certificates}

The software record is \cite{singletaps2026dmc}, DOI
\href{https://doi.org/10.5281/zenodo.25298406}{10.5281/zenodo.25298406}.
We identify the reviewed source by the checks below. The published
software reference and a local audit log serve different purposes.
The numerical counts in this appendix refer specifically to revision R1
of the audit. They need not apply to other releases.

\subsection{Where to check the hard steps}
The paths below are relative to \code{Lean/FeedbackDMC}.
The declarations in the right column are relative to their track
namespace. See also \appref{app:estimates} for the unified interface.
\begin{center}
\small
\begin{tabular}{@{}lll@{}}
\toprule
Text & Directory & Selected declaration\\
\midrule
\eqref{eq:CV} & TrackA & \texttt{achievability\_CV}\\
\eqref{eq:CW} & TrackA & \texttt{converse\_CW}\\
\eqref{eq:lowergame} & TrackA & \texttt{E\_game\_ge\_sub\_V\_KD\_CT}\\
\eqref{eq:uppergame} & TrackA & \texttt{E\_game\_le\_sub\_V\_KD\_CT}\\
\eqref{eq:grid} & TrackA & \texttt{grid\_approx\_error\_CX}\\
\eqref{eq:fixedreal} & TrackA & \texttt{fixed\_message\_error\_bound}\\
\eqref{eq:layerzero} & TrackA & \texttt{E\_layer\_zero\_eq\_B\_msg}\\
\thmref{thm:depth} & TrackA & \texttt{binary\_arbitrary\_depth\_CZ}\\
\eqref{eq:clocks} & TrackB & \texttt{dh\_dual\_clock\_comparison}\\
\eqref{eq:smootherror} & TrackB & \texttt{E\_smooth\_quantitative\_DD}\\
Corollary~\ref{cor:continuous} & TrackB & \texttt{E\_smooth\_continuous\_in\_channel\_DI5}\\
\lemref{lem:interior} & TrackC & \texttt{converse\_lemma\_R\_part2}\\
\eqref{eq:smoothdisjoint} & TrackC & \texttt{disjoint\_smoothing\_eq\_spherePacking}\\
Corollary~\ref{cor:delay} & TrackC & \texttt{delayed\_zero\_error\_rate\_limit}\\
\thmref{thm:odd} & TrackC & \texttt{oddCycleDMC\_critical\_jump}\\
\eqref{eq:multiple} & TrackD & \texttt{DM\_converse}\\
\secref{sec:parameters} & TrackD & \texttt{exists\_DQParams\_unconditional}\\
\secref{sec:extraction} & TrackD & \texttt{extract\_DR\_converse}\\
\lemref{lem:integer} & TrackD & \texttt{ds\_integer\_block}\\
\eqref{eq:badexit} & TrackD & \texttt{dt\_pathwise\_bound}\\
\secref{sec:recovery} & TrackD & \texttt{restore\_DU\_achievability}\\
\eqref{eq:sandwich} & TrackD & \texttt{critical\_sandwich\_sharp\_DP}\\
Rational feasibility & TrackD & \texttt{DQFeasible\_rat\_iff\_real}\\
\eqref{eq:universal} & TrackD & \texttt{commonCopyDMC\_criticalExp\_eq\_universalF}\\
\eqref{eq:saturation} & TrackD & \texttt{universalF\_eq\_one\_iff}\\
\propref{prop:gain} & TrackD & \texttt{commonCopyDMC\_strict\_gain\_DY}\\
Sharper gain & TrackD & \texttt{commonCopyDMC\_strict\_gain\_DX}\\
\thmref{thm:explicit} & TrackD & \texttt{asymmetric47DMC\_exact\_limits}\\
\bottomrule
\end{tabular}
\end{center}

The table locates proof components. Some displayed statements combine
several declarations, specialize a more general estimate, or follow by
a short argument in the text. In particular the opening table combines
a packing limit, an exact-count theorem and a growing-multiple theorem.

\subsection{Reproduction boundary}
In the reviewed source run \code{bash Lean/verify\_all.sh} from the
repository root using its toolchain and dependency lock. The recorded
run used Lean 4.36.0 and Mathlib revision
\code{fc4f59e577feb1a4956671bc04ac18aaaf8cd842}. Check the source
manifest before interpreting counts. The audit tested named roots,
replayed local declarations and checked an export using NanoDa and
Lean's default kernel.
\begin{center}
\begin{tabular}{@{}lr@{}}
\toprule
Recorded R1 check & Count\\
\midrule
FeedbackDMC modules & 40\\
FeedbackDMC source lines & 94,649\\
Named project axiom checks & 79\\
Separate review-client axiom checks & 21\\
Local replay declarations & 10,306\\
Local replay theorem entries & 7,740\\
Dependency closure for axiom inspection & 45,778\\
Exported declarations & 40,723\\
Theorem entries in the export & 31,404\\
Objects checked by NanoDa & 43,458\\
\bottomrule
\end{tabular}
\end{center}
The SHA-256 digest of the recorded FeedbackDMC export is
\begin{center}\small\ttfamily
e10838e22fb423268176d9ae5aa5e88c6a38ede72c538723a33601c422acaa56
\end{center}
Local replay excludes 22 generated auxiliary entries. The separate
\code{RateChecks} library has 75 modules and 513 named audit roots.
Its counts are excluded from the table. Export checking covers the
selected roots and their transitive dependencies. It does not imply
that every local theorem entry was checked by an independent kernel.

For a semantic audit, start with \code{IndependentReview.lean} and
compare its bare-function expression for the likelihood and decision
rule with \secref{sec:model}. Check the one-message case before
converting any real logarithm to an extended exponent. For the critical
branch, inspect the target test and both directions of
\eqref{eq:sandwich}. A declaration merely naming the operational
limsup cannot by itself identify the value with a rational optimization.

\subsection{An independent check of the terminal likelihood bound}
The constant $L+\log(2m)$ in \lemref{lem:padding} controls the
\emph{relative} loss of the entire tail in a single extra use. A separate
R2 client, \code{PaddingBoundR2.lean}, checks the \emph{absolute}
lower bound for any positive final tail. It imports the R1 coupling
and introduces three theorems in the namespace \code{Paper1R2}.
The first, \code{positive\_tail\_floor}, removes a maximizing index,
finds a positive summand in the rest and bounds it below by $w_*^n$.
The second, \code{positive\_tail\_log}, takes logarithms for $n>0$.
Finally \code{coupled\_tail\_log} applies this result to each path
of the coupled process, using positivity from the original library.

These three declarations are separate from the R1 counts above.
The original proof of the early branch uses only the weaker bound
$-L-\log(2m)$, which already suffices for the comparison. The R2
client verifies the sharper observation without changing the
classification or any approximation constant.

\fi
\bibliographystyle{IEEEtran}
\bibliography{references}
\end{document}